\documentclass[aps,prl,reprint,superscriptaddress,nofootinbib,longbibliography,floatfix]{revtex4-2}
\usepackage[T1]{fontenc}
\usepackage{lmodern}
\usepackage{amsmath,amssymb,mathtools,bm}
\usepackage{graphicx,booktabs}
\usepackage[expansion=false]{microtype}
\usepackage[colorlinks=true, citecolor=blue, linkcolor=blue, urlcolor=blue]{hyperref}
\graphicspath{{figures/}}
\newcommand{\Tr}{\operatorname{Tr}}
\newcommand{\E}{\mathbb E}

\newcommand{\cN}{\mathcal N}
\newcommand{\cD}{\mathcal D}

\newcommand{\poly}{\operatorname{poly}}
\newcommand{\TV}{\operatorname{TV}}
\newcommand{\ketbra}[2]{|#1\rangle\!\langle#2|}
\newtheorem{theorem}{Theorem}

\newtheorem{definition}{Definition}
\newtheorem{mkproposition}{Proposition}
\newtheorem{mklemma}{Lemma}

\newtheorem{restatedtheorem}{Theorem}
\newtheorem{restatedproposition}{Proposition}

\begin{document}
\title{Efficient Classical Algorithm for Non-Unital Noisy Quantum Circuit Sampling}
\author{Ling-Yun Pu}
\affiliation{Hefei National Laboratory, University of Science and Technology of China, Hefei 230088, China}
\affiliation{Hefei National Research Center for Physical Sciences at the Microscale and School of Physical Sciences,
University of Science and Technology of China, Hefei 230026, China}
\affiliation{FieldQuantum Research Institute, Beijing 100176, China}
\affiliation{FieldQuantum Frontier Research Institute, Beijing 100190, China}

\author{Chuan Wang}
\affiliation{School of Artificial Intelligence, Beijing Normal University, Beijing 100875, China}

\author{Xiao-Yu Dong}
\email[Corresponding author: ]{dongxyphys@ustc.edu.cn}
\affiliation{Hefei National Laboratory, University of Science and Technology of China, Hefei 230088, China}

\author{Yusen Wu}
\email[Corresponding author: ]{yusen.wu@bnu.edu.cn}
\affiliation{School of Artificial Intelligence, Beijing Normal University, Beijing 100875, China}

\author{Dingshun Lv}
\email[Corresponding author: ]{lvdingshun@fieldquanta.com}
\affiliation{FieldQuantum Research Institute, Beijing 100176, China}
\affiliation{FieldQuantum Frontier Research Institute, Beijing 100190, China}

\begin{abstract}
As quantum computers continue to grow in size while remaining subject to noise, a natural question is whether they can offer a computational advantage over classical computers. A fundamental approach to delineating the boundary of quantum computational advantage is to develop efficient classical algorithms for simulating noisy quantum circuits. However, existing promising approaches often fail under realistic nonunital noise models, particularly when simulating output distributions in the worst case over quantum circuits. In this work, we develop an efficient classical simulation algorithm that addresses this challenge. Our algorithm is based on a novel biased cluster expansion framework, which we use to rigorously establish approximate Markovianity in quantum circuits subject to nonunital noise with constant-level strength and thereby enable efficient classical sampling from their output distributions. Extensive numerical simulations further support our theoretical results. Taken together, our findings significantly expand the class of quantum circuits that can be efficiently simulated classically and highlight the limitations of practical quantum computation.

\end{abstract}
\maketitle

\section{Introduction}

Can noisy quantum circuits provide a computational advantage over classical computers? Understanding their classical simulation complexity is essential for delineating the boundary of quantum advantage~\cite{BernsteinVazirani1997,HarrowMontanaro2017,Bouland2019,Movassagh2023,Arute2019,Wu2021}. A central task in this context is sampling from the output distribution of a quantum circuit. Whereas estimating the expectation value of a local observable can often exploit an effective local light cone, sampling requires reproducing the joint probability distribution of measurement outcomes across the entire system. Tensor-network methods, such as matrix product states (MPS) and projected entangled-pair states (PEPS), can enable efficient classical simulation when the entanglement scaling and contraction structure are favorable~\cite{napp2022efficient}. In the worst case, however, these approaches can encounter computational bottlenecks~\cite{Eisert2006,Schuch2008MPS,Schuch2007PEPS}, even for states satisfying an entanglement area law.

Pauli-path propagation has been applied to both noisy random-circuit sampling under anticoncentration assumptions~\cite{Aharonov2023} and local observable estimation~\cite{shaoSimulatingNoisyVariational2024,Schuster2025,angrisani2025classically,Angrisani2026}. For unital noise, its classical efficiency relies on the stabilization of normalized Pauli operators, allowing noise attenuation to accumulate along paths and justify truncation. Nonunital channels instead couple identity and nonidentity Pauli components—generating local polarization even from the maximally mixed state—which introduces additional expansion branches and obstructs controlled truncation. Although Angrisani \emph{et al.}~\cite{Angrisani2026} extended local expectation-value estimation to nonunital noise by using circuit randomness to extract an effective depolarizing channel, combining this idea with the sampling algorithm of Aharonov \emph{et al.}~\cite{Aharonov2023} is not immediate. Specifically, the circuit under the residual noise channel—after isolating the depolarizing part—must still anticoncentrate, a condition that physically motivated nonunital noise can violate~\cite{Fefferman2024}. \emph{Efficient classical sampling under nonunital noise therefore remains open even in the average case.}

In this work, we overcome the limitations of both tensor-network and Pauli-path approaches by introducing a classical sampling framework tailored to local quantum circuits under nonunital noise. Rather than tracking global entanglement or truncating branching Pauli paths, our algorithm sequentially samples qubits within a sliding local conditioning window. A central question is how such localized conditioning controls the total variation (TV) distance between the joint output distributions of the sampler and the noisy circuit. We resolve this by proving that the output distribution of noisy circuits obeys an approximate Markov property: conditioned on a local buffer region, the conditional mutual information (CMI) between the target qubit and distant qubits decays exponentially with the buffer size, uniformly in circuit depth. While this spatial decay of CMI was conjectured and established for local depolarizing noise~\cite{napp2022efficient,Zhang2025Markov,Nelson2026}, we prove that it persists under nonunital noise. This demonstrates that even though nonunital channels fail to stabilize Pauli operators, they still induce an effective informational locality in the circuit output that enables efficient classical simulation.

Proving exponential decay of CMI under nonunital noise is challenging because guarantees must hold uniformly across arbitrary conditioning windows rather than merely as an asymptotic or global existence statement. To address this, we anchor the analysis to the single-site state induced by the noise on the maximally mixed input, decompose each noisy channel around the corresponding reset map, and treat the residual deviation as the expansion parameter through a novel biased cluster expansion method. Bounding CMI then reduces to controlling the convergence of connected-cluster contributions, establishing depth-uniform exponential CMI decay within a convergent noise regime. Combined with temporal forgetting—which restricts each marginal evaluation to a shallow circuit suffix—this framework yields polynomial-time sampling in one dimension and quasipolynomial-time sampling in any fixed higher dimension above an explicit noise threshold. In one dimension, incorporating local gate randomness substantially relaxes this threshold, extending typical-case polynomial-time guarantees into physically relevant nonunital regimes, such as amplitude damping.

Our results clarify the classical simulation boundary of noisy quantum circuits beyond the unital paradigm. By establishing exponential decay of CMI under nonunital dissipation, we show that physical relaxation can induce a local Markov structure in the output distribution that makes classical sampling tractable. More broadly, this framework offers a general approach for probing the information-theoretic structure and classical simulability of open quantum many-body systems.

\begin{figure*}[t]
  \centering
  \includegraphics[width=\textwidth]{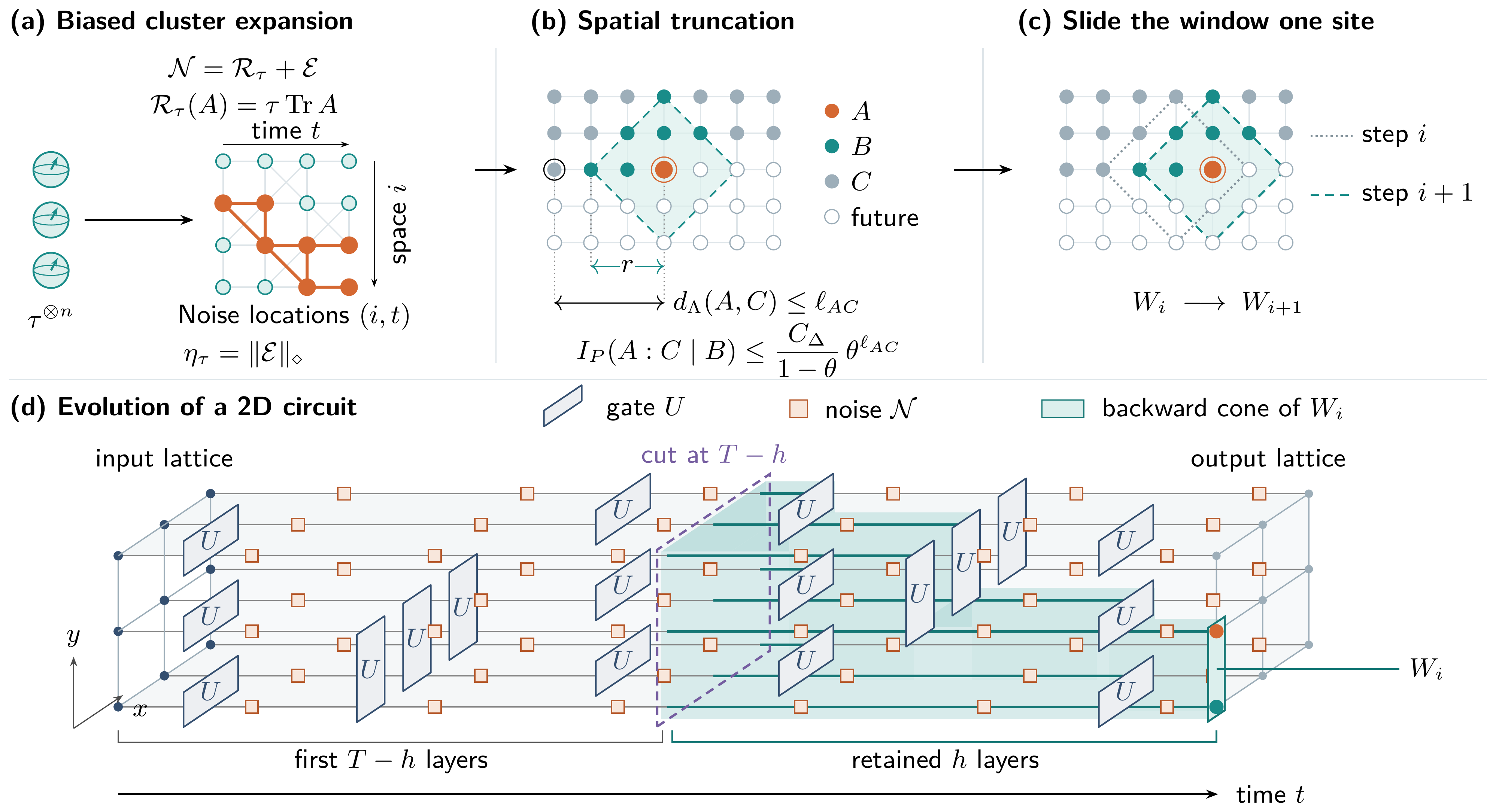}
  \caption{\textbf{Biased cluster expansion and sampling.}
    (a) Orange residual insertions form connected clusters of spacetime noise locations $(i,t)$.
    (b) Retain $B=B_i(r)$ (teal) around $A=\{v_i\}$ (orange), discard $C=C_i(r)$ (gray), and marginalize open sites. Arrows mark $r$ and the separation to the outlined discarded site; $\ell_{AC}\ge d_\Lambda(A,C)\ge r+1$, where $\ell_{AC}$ is spacetime graph distance.
    (c) After sampling $v_i$ in (b), move the center one lattice site to the right to sample $v_{i+1}$ with the same radius $r=2$. The dotted diamond marks the previous neighborhood and the teal dashed diamond the new one. The former target is now a retained outcome (teal).
    (d) A 2D lattice evolves through $T$ layers along the horizontal time axis. Blue rectangular gates couple spatial neighbors within a layer; orange squares apply local noise after each layer. The dashed plane separates the first $T-h$ layers from the retained $h=3$ layers. The teal volume follows the backward cone of the two-site output window $W_i$ to the cut, where each cone input is initialized in $\tau$. The truncated cone contains $V=O((r+h+1)^D)$ qubits. The schematics apply in any fixed spatial dimension $D$.}
    \label{fig:biased-cluster-overview}
\end{figure*}

\begin{table*}[t]
\caption{Classical simulation at fixed noise strength and spatial dimension $D$ for circuits of size polynomial in the qubit count $n$. Average-case bounds hold on average over the circuit ensemble, and worst-case bounds hold for every allowed circuit. The error exceeds $\varepsilon$ with probability at most $\delta$ over the circuit draw (over the algorithm's randomness in Ref.~\cite{Martinez2025}).}
\label{tab:related-work}
\begingroup
\small
\setlength{\tabcolsep}{2.5pt}
\renewcommand{\arraystretch}{1.12}
\begin{tabular*}{\textwidth}{@{\extracolsep{\fill}}llp{.25\textwidth}ll@{}}
\toprule
Reference & Noise & Conditions (Assumptions) & Task & Complexity\\
\midrule
Ref.~\cite{Aharonov2023} & Unital & \raggedright Average-Case & Sampling & $\poly(n/(\varepsilon\delta))$\\
Ref.~\cite{Martinez2025} & Non-unital & \raggedright Average-Case & Local observable & $\poly(n/\varepsilon)\log(2/\delta)$\\
Ref.~\cite{Angrisani2026} & Unital / non-unital & \raggedright Average-Case & Local observable & $\poly(n/(\varepsilon\delta))$\\
Ref.~\cite{Zhang2025Markov} & Unital & \raggedright Worst-Case & Sampling & $\exp[\mathcal O(\log^{D}(n/\varepsilon))]$\\
Ref.~\cite{Lee2025} & Unital / non-unital & \raggedright Average-case~(CMI decay) & Sampling & $\exp[\mathcal O(\log^{D^{2}}(n/(\varepsilon\delta)))]$\\
Ref.~\cite{Nelson2026} & Unital & \raggedright Worst-Case & Sampling & $\poly(n/\varepsilon)$\\
\midrule
Thm.~\ref{thm:mk-sampling} & Non-unital & \raggedright Worst-Case & Sampling & $\exp[\mathcal O(\log^{D}(n/\varepsilon))]$\\
Thm.~\ref{thm:haar-ad} & Non-unital & \raggedright 1D Average-Case & Sampling & $\poly(n/(\varepsilon\delta))$\\
\bottomrule
\end{tabular*}
\endgroup
\end{table*}

\section{Main results}

\begin{definition}[Noisy Quantum Circuit Sampling]
\label{def:general-model}
Let the $T$-layer noisy quantum circuit $\mathcal C$ act on $n$ qubits on a $D$-dimensional lattice, where the spatial dimension $D=\mathcal O(1)$. Here, each layer consists of arbitrary geometrically local two-qubit gates and one-qubit gates, followed by a single-qubit non-unital noise channel $\cN$ on every site. The noisy circuit can be written by
\begin{equation}
     \mathcal C
     = (\cN^{\otimes n}\circ\mathcal C_T)\circ\cdots\circ
       (\cN^{\otimes n}\circ\mathcal C_1),
     \label{eq:noisy-channel}
\end{equation}
where $\mathcal C_t(\cdot)=C_t(\cdot)C_t^\dagger$ with $t\in[T]$. Starting from $\rho_0=\ketbra{0}{0}^{\otimes n}$, we denote $p_{\mathcal C}(x)=\langle x|\mathcal C(\rho_0)|x\rangle$. The task is to reproduce a probability distribution sample $q_{\mathcal C}$ such that ${\rm TV}(p_{\mathcal C},q_{\mathcal C})\leq \varepsilon$.
\end{definition}

As we discussed above, the essential idea is to bound spatial correlations and justify the error induced by truncating previously measured qubits. Here, we isolate local reset behavior from channel deviations by decomposing each noisy channel $\mathcal{N}$ around a single-site reference state. Specifically, set $\tau=\mathcal{N}(I/2)$, define the reset map $\mathcal{R}_\tau(A)=\tau\operatorname{Tr}A$, and write the residual $\mathcal{E}=\mathcal{N}-\mathcal{R}_\tau$ with diamond-norm strength $\eta_\tau=\|\mathcal{E}\|_\diamond$. We assume $a_\tau=\min_x\langle x|\tau|x\rangle>0$ so that the reference measurement probabilities $\nu(x)=\langle x|\tau|x\rangle$ remain strictly positive. Treating each application of $\mathcal{N}$ as a noise location, two locations are neighbors if their wires connect to the same gate (on either side). With $\Delta\ge 2$ bounding the number of neighbors per location and $G_\Delta=2e(\Delta+1)[1+e(\Delta-1)]$ capturing the resulting interaction-graph factor, the condition $\theta:=\eta_\tau G_\Delta/(2a_\tau)<1$ ensures exponential decay of CMI and yields a classical simulation algorithm.

\begin{theorem}[Informal]
\label{thm:mk-sampling}
Given $D\ge1$ dimensional geometrically local noisy quantum circuit defined in Def.\ref{def:general-model} and parameters $\varepsilon,\theta\in(0,1)$, there exists a classical algorithm that outputs a classical distribution $q_{\mathcal C}$ such that $\TV(p_{\mathcal C},q_{\mathcal C})\le\varepsilon$. The classical algorithm takes running time
\begin{equation}
     \exp\left[\mathcal O\left(\left[\frac{\log ((n+T)\varepsilon^{-1})}{\log(1/\theta)}\right]^D\right)\right],
     \label{eq:hd-time-main}
\end{equation}
where $T$ represents the quantum circuit depth of $\mathcal C$.
\end{theorem}

A non-unital channel can polarize a qubit even when its input is maximally mixed. The reset map $\mathcal R_\tau$ is therefore a natural reference because it reproduces this polarization exactly, while the residual $\cN-\mathcal R_\tau$ carries all dependence on the input. Replacing every channel by its reset gives independent output bits, but a direct error bound of order $nT\eta_\tau$ counts even changes in single-bit probabilities. To retain the local deviations from the reset distribution, we compute the marginal on a window around the next bit and use it to condition the draw on the previously sampled bits in that window. The error from discarding the rest of the history is controlled by the CMI between the next bit and the distant outcomes given the window outcomes. Only connected residual clusters linking the next bit to those distant outcomes contribute to this CMI, and for $\theta<1$ their combined contribution decays exponentially with distance for every choice of gates. The same criterion controls the error in computing each window marginal from the final layers, so at fixed noise a radius and a retained depth of $\mathcal O(\log(n/\varepsilon))$ suffice for TV error $\varepsilon$ over all $n$ draws.

For one-dimensional circuits, averaging over the local gates allows us to establish efficient sampling at weaker damping than the strong-reset criterion requires. We consider an $n$-qubit chain initialized in a product state. In each layer, we draw independent Haar-random gates on prescribed nearest-neighbor pairs and on each unpaired site, then apply amplitude damping of fixed strength $\gamma$ about any fixed axis.

\begin{theorem}[Informal]
\label{thm:haar-ad}
For depth-$T$, one-dimensional Haar-random circuits with amplitude damping noise strength $0.60\le\gamma<1$, there exists a classical algorithm that outputs a distribution $q_{\mathcal C}$ such that $\TV(p_{\mathcal C},q_{\mathcal C})\le\varepsilon$ on at least a $1-\delta$ fraction of circuits in time $\bigl((n+T+2)/(\varepsilon\delta)\bigr)^{O(1/\gamma)}$.
\end{theorem}

An arbitrary sequence of gates can repeatedly steer local information into directions that are weakly damped. Independent Haar gates mix these directions from one layer to the next. This lets us bound how much information typically survives across a sampling window and prove efficient sampling at weaker damping than the worst-case criterion certifies.

\section{Classical Simulation Algorithm}
Local observables provide a starting point for classical simulation of noisy circuits~\cite{shaoSimulatingNoisyVariational2024,Schuster2025,Angrisani2026}. By locality, an expectation value supported on a region $W$ depends only on the gates and noise channels within its backward light cone~\cite{Zhang2025Markov,bravyi2021classical}---analogous to the effective light cone governed by Lieb--Robinson bounds in finite-range Hamiltonian dynamics~\cite{lieb1972finite}. Simulating this same backward cone also yields the output marginal on $W$, with a runtime exponential in the number of qubits contained in the cone.

By the chain rule, sampling from the full output distribution reduces to drawing outcomes sequentially one bit at a time, conditioning each step on all previously sampled outcomes. Because the conditioning history can span the entire system, access to small-region marginals alone does not yield an efficient sampler. Restricting conditioning to a local spatial window is controlled when distant outcomes have negligible effect on the next bit given the nearby ones; approximate Markovianity~(AM) formalizes this conditional independence.

For the output distribution $P=p_{\mathcal C}$, we say it satisfies the uniformly exponentially decaying AM property if and only if
\[
     \TV(P_{ABC},P_{AB}P_{C|B})\le K\exp(-r/\xi)
\]
for all disjoint regions $A,B,C$ whose spatial $A$--$C$ separation is at least $r$. Here $\TV(P,Q)=\tfrac12\|P-Q\|_1$, $K=\poly(n)$, and $\xi$ is a size-independent Markov length. A standard upper bound on $\TV(P_{ABC},P_{AB}P_{C|B})$ follows from the classical CMI
\[
     I_P(A:C\mid B)=H(AB)+H(BC)-H(ABC)-H(B),
\]
where $H$ denotes the Shannon entropy of the corresponding marginal of $P$. Pinsker's inequality gives $\TV(P_{ABC},P_{AB}P_{C|B})\le\sqrt{I_P(A:C\mid B)/2}$, so exponential decay of CMI implies exponential AM. Below, we first formulate the classical sampling algorithm assuming exponential decay of AM, and then establish this decay rigorously.

Given a noisy circuit $\mathcal C$ of depth $T$, fix a sampling order $v_1,\ldots,v_n$ and a window radius $r$. At step $i$, let $H_i=\{v_1,\ldots,v_{i-1}\}$ be the sites already sampled. We condition on the sites $B_i(r)=\{u\in H_i:\|u-v_i\|_1\le r\}$ and discard $C_i(r)=H_i\setminus B_i(r)$. This step requires the joint marginal on $W_i=B_i(r)\cup\{v_i\}$.

Even a small window can have a large backward light cone in a deep circuit. Under the strong-reset criterion, each noisy layer contracts the influence of earlier layers, so their effect on a fixed window decays exponentially in the number $h$ of retained layers (Lemma~\ref{det:temporal} of the SM). At constant-strength noise, retaining the last $h=\mathcal O(\log(n/\varepsilon))$ layers, keeps each window marginal within $\varepsilon/(4n)$ of its exact value in TV distance. Over $n$ draws, depth truncation then contributes at most $\varepsilon/2$ to the sampling error [see SM Eqs.~\eqref{eq:em-suffix-depth} and~\eqref{eq:em-total-error}].

In Fig.~\ref{fig:biased-cluster-overview}(b), the orange point marks $v_i$, the $i$th site in the sampling order, and $x_{v_i}$ denotes its output bit. The filled teal sites form $B_i(r)$, and $b=x_{B_i(r)}$ is the string of bits already measured at those sites. Together, the orange and teal sites form the window $W_i$. The gray sites lie in the discarded history $C_i(r)$, and the open circles mark sites still to be sampled.

To obtain the joint distribution $\widetilde p_{i,h}$ on the window $W_i$, we simulate the backward light cone (teal region in Fig.~\ref{fig:biased-cluster-overview}(d)) over the last $h$ layers. For $h<T$, qubits entering the cone at the dashed cut are initialized in $\tau=\cN(I/2)$; for $h=T$, we use the actual input state and recover the exact marginal $p_{{\mathcal C},W_i}$. Here $\widetilde p_{i,h}(b,0)$ and $\widetilde p_{i,h}(b,1)$ denote the joint probabilities that the buffer sites take the observed configuration $b$ while the target site (orange) is $0$ or $1$, respectively. Conditioning on $b$, we normalize these two entries to get the draw probability for $a\in\{0,1\}$ at $v_i$,
\[
 \widetilde p_{i,h}(a\mid b)
 =\frac{\widetilde p_{i,h}(b,a)}
 {\widetilde p_{i,h}(b,0)+\widetilde p_{i,h}(b,1)}.
\]
Advancing the window to the next site (Fig.~\ref{fig:biased-cluster-overview}(c)) and repeating over all $n$ sites defines the sampling distribution
\begin{equation}
 q_{{\mathcal C},r,h}(x)=\prod_{i=1}^n\widetilde p_{i,h}(x_{v_i}\mid x_{B_i(r)}).
 \label{eq:space-time-sampler}
\end{equation}
At step $i$, the CMI $I_{p_{\mathcal C}}(X_A:X_C\mid X_B)$ quantifies how much information the discarded history $C=C_i(r)$ carries about the target bit $A=\{v_i\}$ given the retained outcomes $B=B_i(r)$. Under non-unital noise satisfying our criterion, this CMI decays exponentially with $r$, so dropping $C$ alters the conditional draw only slightly. For fixed noise, choosing $r=\mathcal O(\log(n/\varepsilon))$ bounds the total spatial-truncation error across $n$ steps by $\varepsilon/2$; combining this with depth truncation yields $\TV(p_{\mathcal C},q_{{\mathcal C},r,h})\le\varepsilon$ [SM Eqs.~\eqref{eq:em-spatial-error} and~\eqref{eq:em-total-error}].

We now briefly analyze the runtime complexity of the sampling algorithm; SM Sec.~\ref{sm:proof-outline} gives the error and cost bounds. Bounding spatial correlations via CMI decay and truncating circuit depth via temporal forgetting allow the history window radius $r$ and retained depth $h = \min\{T, h_0\}$ to scale logarithmically as $\mathcal{O}(\log(n/\varepsilon))$ (with $\delta$-dependence in the Haar-averaged bound). Since each window's backward light cone contains $V = \mathcal{O}((r+h+1)^D)$ qubits, exact simulation takes $\exp(\mathcal{O}(V))$ runtime: polynomial in one dimension and quasipolynomial at fixed spatial dimension $D \ge 2$.

\begin{figure*}[t]
  \centering
  \includegraphics[width=\textwidth]{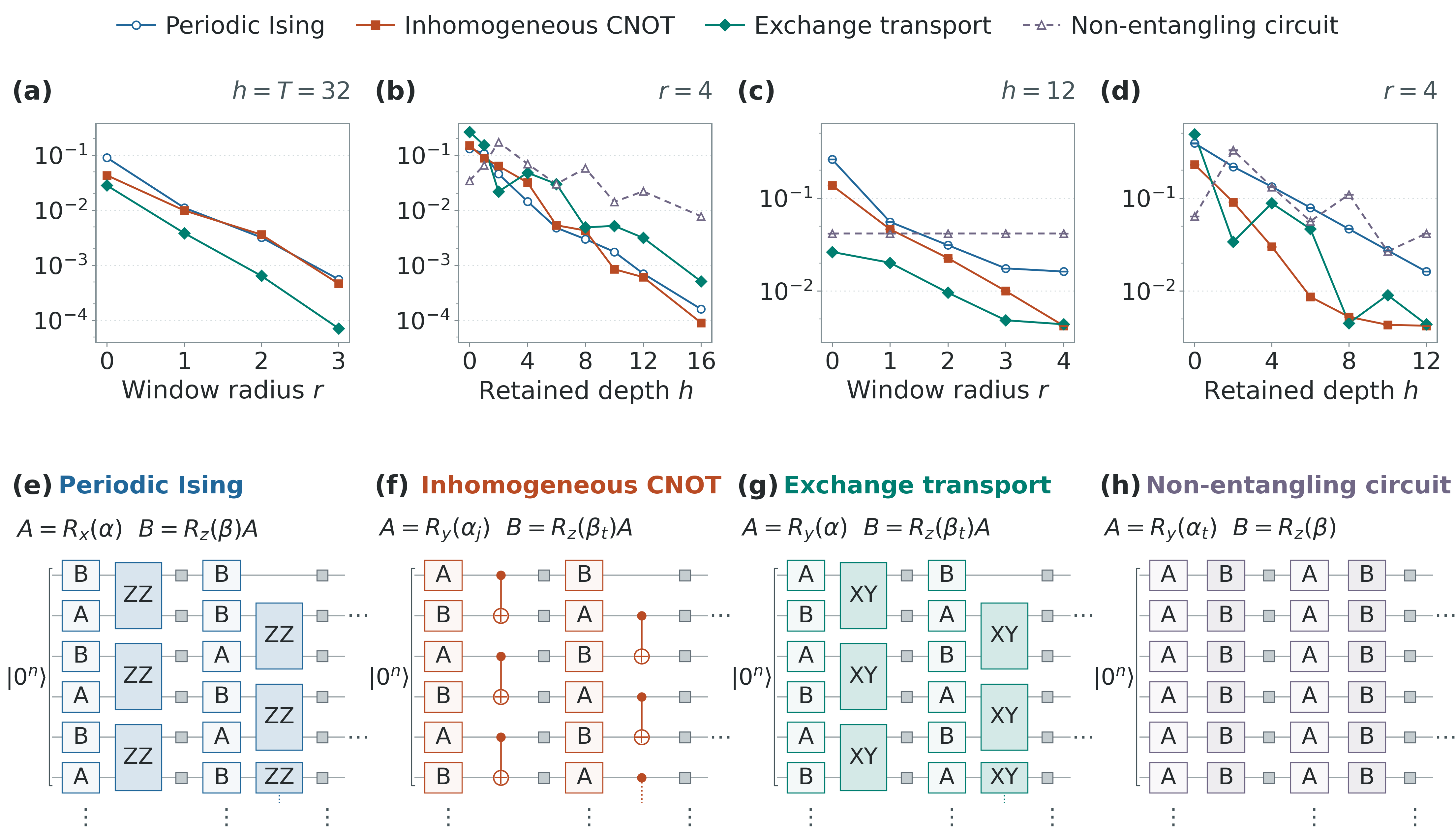}
  \caption{We compare the TV error of the classical sampler across circuit families at depth $T=32$ with amplitude damping noise channel.
    Panel (a) compares the exact TV errors on a $2\times4$ lattice as the window radius $r$ increases with all layers retained.
    Panel (b) shows how the exact TV errors on the same lattice change as more final layers are retained, with the window fixed at $r=4$ to include all previously sampled sites.
    Panel (c) compares the estimated TV errors on a 30-qubit chain as $r$ increases with the final $h=12$ layers retained.
    Panel (d) shows how the estimated TV errors on the same chain change with the number of retained layers $h$ at fixed radius $r=4$.
    Panels (e)--(h) show the periodic Ising, inhomogeneous CNOT, exchange, and product circuits, respectively.}
  \label{fig:nonhaar-numerics}
\end{figure*}

\section{Exponential decay of CMI}

We now establish that $I_P(A:C\mid B)$ decays exponentially with the separation between $A$ and $C$, uniformly in the circuit depth and the choice of $B$. Because conditioning on $B$ can induce correlations even between marginally independent regions $A$ and $C$, bounding $I_P(A:C\mid B)$ requires controlling the joint conditional structure rather than unconditional two-point correlations alone. To resolve which noise locations mediate correlations between $A$ and $C$, we weight the residual $\mathcal E=\cN-\mathcal R_\tau$ at each spacetime location $v$ by an independent parameter [Fig.~\ref{fig:biased-cluster-overview}(a)].

\begin{definition}[Reset interpolation]
\label{def:reset-reference}
For a fixed circuit architecture, gate set, and input state, assign an interpolation parameter $z_v \in [0,1]$ to each spacetime noise location $v=(i,t)$ and replace $\cN$ at $v$ with
\begin{equation}
 \mathcal N_v(z_v)=\mathcal R_\tau+z_v(\cN-\mathcal R_\tau).
\end{equation}
Setting $\boldsymbol{z}=\boldsymbol{0}$ replaces every noise location with the reset map $\mathcal R_\tau$ (yielding the product output $\tau^{\otimes n}$), whereas setting $\boldsymbol{z}=\boldsymbol{1}$ recovers the original noisy circuit.
\end{definition}

Setting $z_v=z$ assigns a factor $z^m$ to $m$-th-order terms, bounded at the level of $(z\theta)^m$ with $\theta=\eta_\tau G_\Delta/(2a_\tau)$; thus $\theta<1$ ensures convergence at the physical point $z=1$.

\begin{theorem}[Informal]
\label{thm:reset-cmi}
For the circuit of Definition~\ref{def:general-model} at depth $T \ge 1$ with a product input and arbitrary gates, whenever $\cN$ satisfies  $0 < \theta < 1$, any pairwise disjoint output regions $A, B, C$ satisfy
\begin{equation}
 I_P(A:C\mid B) \le C_\Delta \min\{|A|,|C|\}
 \frac{\theta^{\ell_{AC}}}{1-\theta}.
 \label{eq:reset-cmi}
\end{equation}
Here $C_\Delta > 0$ is a geometry-dependent constant, and $\ell_{AC}$ is the distance between regions $A$ and $C$.
\end{theorem}

The difficulty in proving Theorem~\ref{thm:reset-cmi} is that each of the four entropies in the CMI contains local contributions that can remain large however far apart $A$ and $C$ are. We use the reset interpolation to expand $H(AB)+H(BC)-H(B)-H(ABC)$ and track which contributions cancel. For example, a cluster confined to $B$ contributes equally to all four entropies and cancels in this sum. More generally, only connected clusters reaching both $A$ and $C$ survive. Such a cluster has order at least $\ell_{AC}$, so summing the order-$m$ bounds from $m=\ell_{AC}$ gives the factor $\theta^{\ell_{AC}}/(1-\theta)$.
SM Sec.~\ref{sm:proof-outline} combines this CMI bound with temporal forgetting to prove Theorem~\ref{thm:mk-sampling}; the full CMI proof is given in Sec.~\ref{sm:log-coefficients} of the SM.

We now relate a single-qubit channel $\cN$ to the parameters $\eta_\tau$ and $a_\tau$ governing CMI decay, where $\eta_\tau$ bounds the contraction of the residual map $\mathcal E=\cN-\mathcal R_\tau$ and $a_\tau$ lower-bounds the probability of either measurement outcome on the reset state $\tau$. Writing $\rho=(I+\boldsymbol w\cdot\boldsymbol\sigma)/2$ and $\cN(\rho)=\frac{I+(\boldsymbol t+M\boldsymbol w)\cdot\boldsymbol\sigma}{2}$ with $M\in\mathbb R^{3\times3}$, $\boldsymbol t\in\mathbb R^3$, and $\boldsymbol\sigma=(X,Y,Z)$, we set $\tau_0=\cN(I/2)=(I+\boldsymbol t\cdot\boldsymbol\sigma)/2$. In terms of the singular values $s_1\ge s_2\ge s_3$ of $M$, these parameters take the form
\begin{equation}
 \eta_{\tau_0}=\max\{s_1,(s_1+s_2+s_3)/2\},\qquad
 a_{\tau_0}=(1-|t_z|)/2.
 \label{eq:bloch-reset-parameters}
\end{equation}

To show that the regime $\theta < 1$ includes non-trivial channels beyond entanglement-breaking maps, consider a tilted amplitude-damping family. Let $\mathrm{AD}_\gamma$ be the zero-temperature amplitude-damping channel in the computational basis, where $|1\rangle$ decays to $|0\rangle$ with probability $\gamma \in [0,1]$. For an input density matrix $\rho$, the channel multiplies the off-diagonal element $\langle 0|\rho|1\rangle$ by $\sqrt{1-\gamma}$. Rotating its relaxation axis by an angle $\phi$ from the $Z$ axis yields $\cN_\phi = \operatorname{Ad}_{U_\phi} \circ \mathrm{AD}_\gamma \circ \operatorname{Ad}_{U_\phi^\dagger}$, with $U_\phi = e^{-i\phi Y/2}$ and $\operatorname{Ad}_U(A) = U A U^\dagger$; parameter relations are given in SM Sec.~\ref{em:ad-parameters}. For fixed $0 < |\cos\phi| < 1$, taking $\gamma \to 1$ shrinks the residual while keeping $a_{\tau_0}$ bounded away from zero. Even near this reset-like limit, these channels are not entanglement-breaking because the partial transpose of their Choi state has the negative eigenvalue $-(1-\gamma)/2 < 0$.

Finally, we explain how introducing randomness into the circuit improves the bound on CMI decay. Whereas worst-case cluster bounds rely on absolute counting factors such as $G_\Delta$, circuit randomness suppresses correlations on average and yields cleaner decay estimates. For Theorem~\ref{thm:haar-ad}, setting $\tau_0 = \cN(I/2)$ while keeping the final-layer noise uninterpolated, Haar fourth-moment bounds and the polynomial zeros of conditional-independence determinants give, for every $j < i$,
\begin{equation}
 \mathbb{E}_{\mathcal{C}} I_{p_{\mathcal C}}(X_j:X_i\mid X_{j+1:i-1})
 \le 2(49/50)^{(i-j-1)/4}.
 \label{eq:haar-cmi}
\end{equation}
For a window $W_i$, retaining the final $h$ layers gives $\mathbb{E}_{\mathcal{C}}\TV(p_{{\mathcal C},W_i},\widetilde p_{i,h})\le S^{|W_i|}R^{-h}$, where $R>1$ and $S$ are given in Eq.~\eqref{eq:em-haar-RS}. Together with Eq.~\eqref{eq:haar-cmi}, this bound allows us to choose $r,h=O(\log(n/(\varepsilon\delta)))$ at fixed damping, so that $\mathbb{E}_{\mathcal{C}}\TV(p_{\mathcal C},q_{{\mathcal C},r,h})\le\varepsilon\delta$. The sampling error thus exceeds $\varepsilon$ on at most a $\delta$ fraction of circuits.

\section{Numerical Simulation}
We test the sampler $q_{{\mathcal C},r,h}$ on four circuit families under amplitude damping [Fig.~\ref{fig:nonhaar-numerics}(e)--(h)]. In each layer, the periodic Ising circuit applies $R_z(\beta)R_x(\alpha)\otimes R_x(\alpha)$ followed by $e^{-i\vartheta Z\otimes Z}$. The inhomogeneous CNOT circuit applies $R_y(\alpha_j)\otimes R_z(\beta_t)R_y(\alpha_j)$ followed by a CNOT controlled by the first site, where $j$ is the index of the first qubit in the pair and $t$ is the layer index. The exchange circuit applies $R_y(\alpha)\otimes R_z(\beta_t)R_y(\alpha)$ followed by $e^{-i\vartheta(X\otimes X+Y\otimes Y)/2}$. The product circuit applies $R_z(\beta)R_y(\alpha_t)$ independently at each site. We compute marginal probabilities by exact backward-light-cone contraction. While our analytical CMI-decay guarantees require noise parameters within a specific threshold, these simulations test the algorithm beyond that regime—specifically at much weaker noise—and show that the classical simulation algorithm still achieves high accuracy.

For the interacting circuits in our spatial scans, increasing the window radius $r$ almost consistently reduces the TV error. As shown in Fig.~\ref{fig:nonhaar-numerics}(a,b), on the $2\times 4$ lattice, full-depth and full-history scans separate spatial and temporal effects. Specifically, for the three interacting circuit families shown at $\gamma=0.3$, increasing $r$ from $0$ to $3$ lowers the exact TV error from the $10^{-2}$--$10^{-1}$ range to below $10^{-3}$. By contrast, a non-interacting product control has almost no spatial error, but still retains temporal memory—including nonmonotonic transients.

At $n=30$ qubits and depth $T=32$, the same behavior appears in Fig.~\ref{fig:nonhaar-numerics}(c,d): with $r=4$ and $h=12$, the same three choices of interacting gates give estimated TV errors of order $10^{-2}$ against an independent matrix-product-operator (MPO) reference. We also run an $n=30$, $T=8$ check that computes full-circuit probabilities by exact tensor contraction and estimates the TV error via importance sampling, confirming low TV error without using an MPO reference. Overall, these tests show that the algorithm remains accurate beyond the sufficient reset bound without changing its analytical proof domain, demonstrating the universality of the proposed classical simulation method across the noise strength.

\section{Discussion}

In this paper, we introduce a classical sampling algorithm for the full output distribution of local quantum circuits affected by nonunital noise. Under an explicit nonunital noise condition obtained from spatial CMI decay, we prove a worst-case sampling guarantee for arbitrary local gates at arbitrary depth, running in polynomial time in one dimension and quasipolynomial time in higher fixed dimensions. Whereas previous work established efficient expectation-value estimation for typical noisy circuits~\cite{Angrisani2026,Mele2026Shallow}, our result applies to the joint output distribution of every circuit satisfying the condition. We show that output CMI decays exponentially with spatial separation, uniformly in circuit depth and conditioning region. Numerically, on the circuits examined, the algorithm maintains accuracy at considerably weaker noise, even when keeping only a local sampling window and the final layers. These findings clarify where classical sampling remains tractable under nonunital noise and provide a baseline for assessing near-term and early fault-tolerant quantum advantage claims. Two main questions remain open: whether two-dimensional sampling can be reduced from quasipolynomial to polynomial time, and whether the exponential CMI decay condition can be weakened to encompass lower noise rates. In one dimension, Haar-random gate averages already enable polynomial-time sampling at weaker damping, leaving open whether gate randomness offers a similar advantage in two or more dimensions.

\begin{acknowledgments}
\textbf{Acknowledgments:} L.-Y. Pu and X.-Y. D. are supported by the Innovation Program for Quantum Science and Technology (Grant No. 2021ZD0301900) and the National Natural Science Foundation of China (Grant No. 12504175).
Y.~Wu and C. Wang acknowledge support from NSFC Grants No.~62501060, No.~62461160263, and No.~62371050.
We acknowledge the use of ChatGPT (OpenAI) to help check intermediate derivations, write code for the numerical experiments, and edit the manuscript.
\end{acknowledgments}

\section*{References}
\bibliography{references}

\clearpage
\onecolumngrid
\setcounter{section}{0}
\setcounter{subsection}{0}
\setcounter{subsubsection}{0}
\setcounter{equation}{0}
\setcounter{figure}{0}
\setcounter{table}{0}
\setcounter{secnumdepth}{3}
\renewcommand{\theequation}{S\arabic{equation}}
\renewcommand{\thefigure}{S\arabic{figure}}
\renewcommand{\thetable}{S\arabic{table}}
\renewcommand{\theHsection}{sm.\arabic{section}}
\renewcommand{\theHsubsection}{\theHsection.\arabic{subsection}}
\renewcommand{\theHsubsubsection}{\theHsubsection.\arabic{subsubsection}}
\renewcommand{\theHequation}{sm.\arabic{equation}}
\renewcommand{\theHfigure}{sm.\arabic{figure}}
\renewcommand{\theHtable}{sm.\arabic{table}}
\pdfbookmark[0]{Supplemental Material}{supplemental-material}
\begin{center}
{\large\bfseries Supplemental Material\par}
\end{center}

\begin{figure}[!h]
\centering
\includegraphics[width=0.94\linewidth]{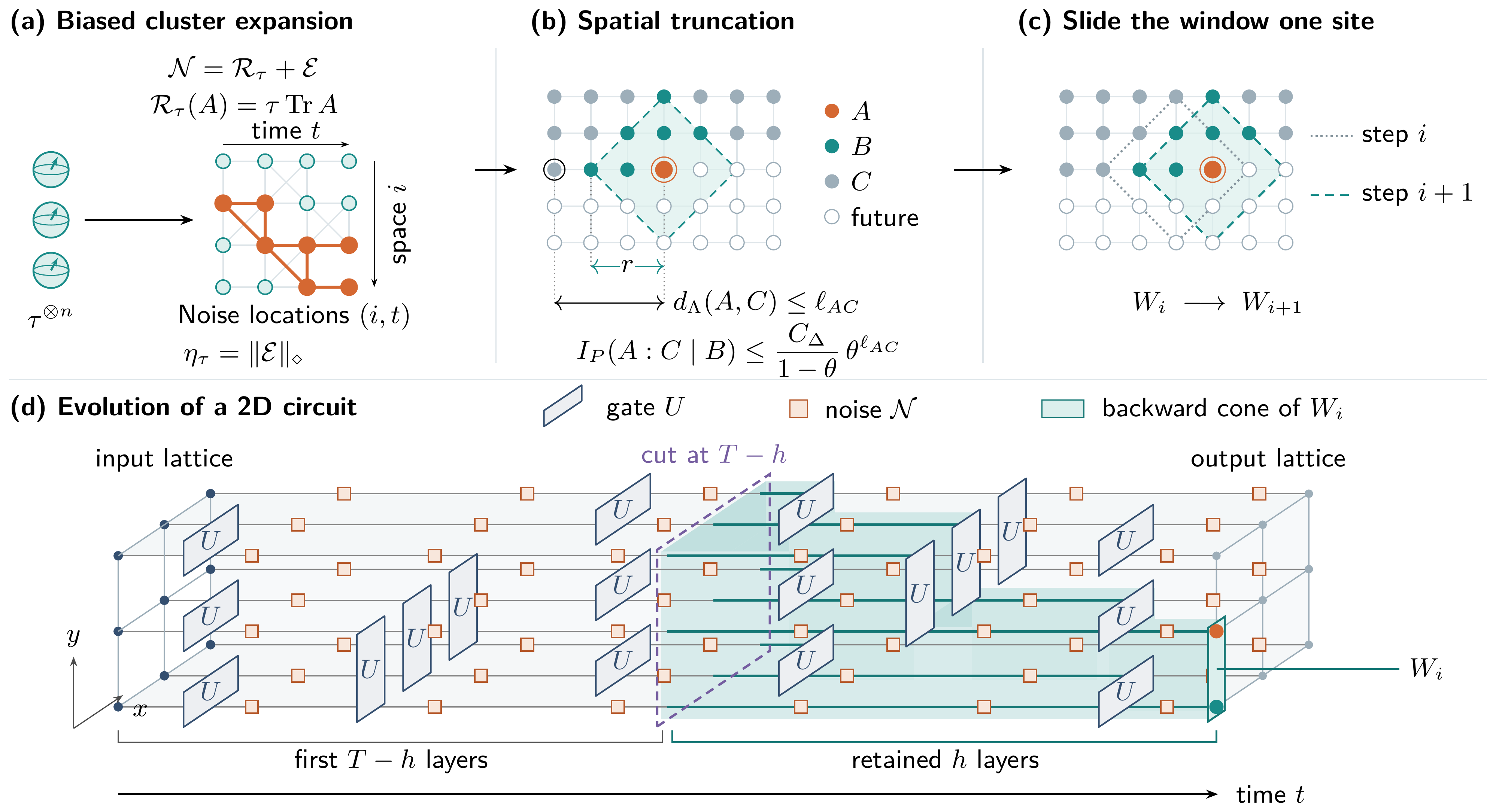}
\caption{\textbf{Biased cluster expansion and sampling.}
(a) Orange residual insertions form connected clusters of spacetime noise locations about the product reset background $\tau^{\otimes n}$.
(b) For the target $A=\{v_i\}$, the sampler conditions on previously sampled sites $B_i(r)$ within radius $r$. It discards the more distant history $C_i(r)$ and marginalizes the open sites.
(c) After sampling $v_i$, the window moves one site to the right. The dotted and dashed diamonds mark the previous and current neighborhoods.
(d) A 2D lattice evolves through $T$ layers along the horizontal time axis. Blue rectangular gates couple spatial neighbors within a layer; orange squares apply local noise after each layer. The dashed plane separates the first $T-h$ layers from the retained $h=3$ layers. The teal volume follows the backward cone of the two-site output window $W_i$ to the cut, where each cone input is initialized in $\tau$. The truncated cone contains $V=O((r+h+1)^D)$ qubits. The schematics apply in any fixed spatial dimension $D$.}
\label{fig:biased-cluster-overview-sm}
\end{figure}

\paragraph{Organization.}
Section~\ref{sec:comparison} compares Pauli-path observable estimators and classical sampling algorithms for noisy circuits. Section~\ref{em:deterministic-sampling} gives the amplitude-damping parameters for both sampling theorems and outlines the proof of Theorem~\ref{thm:mk-sampling}. Section~\ref{sec:fixed-circuit} gives the full strong-reset proof for every allowed circuit: biased cluster expansion yields spatial CMI decay, and temporal forgetting makes the window marginals computable, completing Theorem~\ref{det:sampling}, as illustrated in Fig.~\ref{fig:biased-cluster-overview-sm}. Section~\ref{sec:nonhaar-numerics} implements the construction on fixed non-Haar circuits and reports cutoff scans, TV errors, reference convergence, and measured costs. Section~\ref{sec:ensemble-sampling} proves average CMI decay and complete polynomial-time sampling for one-dimensional Haar circuits under amplitude damping with $\gamma\ge0.60$ (Theorem~\ref{g60:theorem}).

\begin{center}
\begin{tabular}{p{0.31\linewidth}p{0.60\linewidth}}
\toprule
Part & Contents and main results\\
\midrule
\hyperref[sec:comparison]{\ref*{sec:comparison}. Detailed comparison with prior work} &
Pauli-path observable estimators~\cite{Martinez2025,Angrisani2026} and classical samplers for noisy circuits~\cite{Aharonov2023,Zhang2025Markov,Lee2025,Nelson2026}.\\
\hyperref[em:deterministic-sampling]{\ref*{em:deterministic-sampling}. Noise parameters and proof outline} &
Amplitude-damping parameters for Theorems~\ref{thm:mk-sampling} and~\ref{thm:haar-ad}, and the error and time bounds for Theorem~\ref{thm:mk-sampling}.\\
\hyperref[sec:fixed-circuit]{\ref*{sec:fixed-circuit}. Fixed-circuit strong-reset proof} &
CMI decay (Theorem~\ref{rst:cmi}, Sec.~\ref{rst:scope}); qubit criterion (Proposition~\ref{rst:diamond}, Sec.~\ref{rst:qubit-section}); window-error reduction (Sec.~\ref{hd:section}); temporal forgetting and Theorem~\ref{det:sampling} (Sec.~\ref{det:section}).\\
\hyperref[sec:nonhaar-numerics]{\ref*{sec:nonhaar-numerics}. Fixed non-Haar numerical tests} &
Exact causal-cone window probabilities; spatial and temporal scans; exact-enumeration and Monte Carlo TV diagnostics; MPO reference checks and measured sampler costs.\\
\hyperref[sec:ensemble-sampling]{\ref*{sec:ensemble-sampling}. Haar-averaged sampling} &
Verified 1D amplitude-damping regime, average CMI and temporal bounds, and complete sampler (Sec.~\ref{sec:ensemble-sampling}, Theorem~\ref{g60:theorem}).\\
\bottomrule
\end{tabular}
\end{center}

All theoretical time bounds use a unit-cost model for access to gate and channel entries, scalar calculations, and draws from explicitly computed finite distributions.

The main-text theorems retain their numbers. Theorem~\ref{rst:cmi} is stated here for qudits and gates of bounded size. Propositions and lemmas are numbered separately.

\section{Detailed Comparison with Prior Work}\label{sec:comparison}

Table~\ref{tab:sm-simulation-comparison} expands Table~\ref{tab:related-work} of the main text. For our two samplers we retain the depth dependence through $R_0=(n+T+2)/\varepsilon$ and $R_{\rm AM}=R_0/\delta$. The following subsections discuss Pauli-path observable estimators~\cite{shaoSimulatingNoisyVariational2024,Schuster2025,Martinez2025,Angrisani2026} and compare the sampling guarantees~\cite{Aharonov2023,Zhang2025Markov,Lee2025,Nelson2026}.

\begin{table}[!htbp]
\caption{Classical simulation guarantees for noisy circuits. Noise parameters and the spatial dimension $D$, where applicable, are fixed, and the circuit size is polynomial in $n$. Write $u=n/\varepsilon$ and $u_\delta=n/(\varepsilon\delta)$. For sampling, $\varepsilon$ denotes TV error (up to a factor of two for results stated in $\ell_1$); $\delta$ is the allowed fraction of exceptional circuits. Observable errors and the separate Monte Carlo failure probability $\beta$ are specified below.}
\label{tab:sm-simulation-comparison}
\centering\footnotesize
\setlength{\tabcolsep}{3pt}\renewcommand{\arraystretch}{1.16}
\newcommand{\smcompcell}[1]{{\raggedright #1\par}}
\begin{tabular*}{\linewidth}{@{\extracolsep{\fill}}p{.138\linewidth}p{.283\linewidth}p{.203\linewidth}p{.154\linewidth}p{.151\linewidth}@{}}
\toprule
\smcompcell{Work} & \smcompcell{Noise and circuit regime} & \smcompcell{Task and guarantee} & \smcompcell{Main approach} & \smcompcell{Time cost}\\
\midrule
\smcompcell{Aharonov et al.~\cite{Aharonov2023}} & \smcompcell{Depolarizing; independent Pauli-invariant gates and anticoncentration of the ideal output ensemble.} & \smcompcell{Sampling for at least $1-\delta$ of circuits.} & \smcompcell{Truncated Pauli paths} & \smcompcell{$\poly(u_\delta)$}\\
\smcompcell{Martinez et al.~\cite{Martinez2025}} & \smcompcell{Amplitude damping on rotations; fixed Clifford gates and independent uniform rotation angles.} & \smcompcell{Pauli expectation; rms error $\varepsilon$ over angles, with algorithmic failure probability $\beta$.} & \smcompcell{Monte Carlo Pauli backpropagation} & \smcompcell{$\poly(u)\,\log(2/\beta)$}\\
\smcompcell{Angrisani et al.~\cite{Angrisani2026}} & \smcompcell{Local nonunitary noise, unital or nonunital; independent random layers with the local invariance required for the channel.} & \smcompcell{Expectation of an $M$-term Pauli sum; additive error $\varepsilon\|O\|$ for at least $1-\delta$ of circuits.} & \smcompcell{Truncated Pauli propagation} & \smcompcell{$M\,\poly(u_\delta)$}\\
\smcompcell{Zhang et al.~\cite{Zhang2025Markov}} & \smcompcell{Strong depolarizing noise; arbitrary geometrically local gates.} & \smcompcell{Sampling for every circuit.} & \smcompcell{Cluster expansion; window sampling} & \smcompcell{$\exp[O(\log^D u)]$}\\
\smcompcell{Lee et al.~\cite{Lee2025}} & \smcompcell{Local nonunitary noise; independent local $2$-design gates. Exponential decay of average CMI is assumed at all depths.} & \smcompcell{Under the stated assumption, sampling for at least $1-\delta$ of circuits.} & \smcompcell{Effective depth and patching} & \smcompcell{$\exp[O(\log^{D^2}u_\delta)]$}\\
\smcompcell{Nelson et al.~\cite{Nelson2026}} & \smcompcell{Depolarizing noise of rate $p$ after each layer of local unital operations; $T>T_{\rm crit}(p,D)$.} & \smcompcell{Sampling for every such circuit; also pointwise relative error.} & \smcompcell{Polymer cluster expansion} & \smcompcell{$\poly(u)$}\\
\midrule
\smcompcell{This work: Theorem~\ref{det:sampling}} & \smcompcell{Nonunital noise with $a_\tau>0$ and $0<\theta<1$; arbitrary allowed local gates and depth.} & \smcompcell{Sampling for every circuit in fixed dimension $D$.} & \smcompcell{Biased cluster expansion; temporal forgetting} & \smcompcell{$\exp[O(\log^D R_0)]$}\\
\smcompcell{This work: Theorem~\ref{g60:theorem}} & \smcompcell{1D Haar gates; amplitude damping about any fixed axis, $0.60\le\gamma<1$; arbitrary depth.} & \smcompcell{Sampling for at least $1-\delta$ of circuits; decay proved for this ensemble.} & \smcompcell{Determinant zeros; Haar fourth-moment bounds} & \smcompcell{$\poly(R_{\rm AM})$}\\
\bottomrule
\end{tabular*}
\end{table}

For Martinez et al., a Pauli string may have arbitrary support; their Supplemental Material also treats noise models beyond amplitude damping. For Zhang et al., the window sampler handles shallow circuits, while sufficiently deep depolarizing circuits can be sampled to the target accuracy by drawing uniformly. Both samplers in this work compute window marginals on truncated backward light cones; the last two rows distinguish the proofs that justify these cutoffs.

\subsection{Comparison with Pauli-path observable estimators}

A prominent approach to simulating noisy quantum circuits is truncated Pauli propagation in the Heisenberg picture, which estimates $\Tr[O\mathcal{C}(\rho)]$ by truncating the Pauli expansion, for example by discarding paths of large cumulative weight~\cite{shaoSimulatingNoisyVariational2024,Schuster2025,Martinez2025,Angrisani2026}. In particular, Angrisani \emph{et al.}~\cite{Angrisani2026} establish polynomial-time expectation-value estimation for arbitrary circuit topologies under constant-rate local noise, with independent random layers satisfying the invariance assumption for the noise model (including nonunital and dephasing cases), while Martinez \emph{et al.}~\cite{Martinez2025} treat Clifford circuits with independent uniform Pauli rotations under amplitude damping.

Although both Refs.~\cite{Martinez2025,Angrisani2026} and our work address nonunital noise, they differ fundamentally in task, circuit assumptions, and physical mechanism:

\paragraph{Task: observable estimation vs.\ full-distribution sampling.}
Angrisani \emph{et al.}~\cite{Angrisani2026} guarantee additive error $\varepsilon\|O\|_{\mathrm{F}}$ (or $\varepsilon\|O\|$) for observables $O$ that decompose into $M=\poly(n)$ Pauli operators, with runtime $Mn(\varepsilon\delta)^{-O(1/p_{\mathrm{eff}})}$. As explicitly noted in Sec.~II and Sec.~VI of Ref.~\cite{Angrisani2026}, this guarantee does not yield an efficient sampler for the full output distribution $p_{\mathcal C}(x)$. For a full output string $x$, the projector $|x\rangle\!\langle x|=2^{-n}\bigotimes_{j=1}^n(I+(-1)^{x_j}Z)$ contains $2^n$ Pauli terms. Ref.~\cite[Sec.~VI]{Angrisani2026} notes that its method would take quasipolynomial time at the logarithmic path-weight cutoff used for sampling in Ref.~\cite{Aharonov2023}. The sampler of Aharonov \emph{et al.}~\cite{Aharonov2023} assumes anticoncentration of the ideal circuit ensemble. Fefferman \emph{et al.}~\cite{Fefferman2024} show that the physical output distribution can lose anticoncentration for particular nonunital noise models. These statements concern different distributions. By contrast, Theorems~\ref{det:sampling} and~\ref{g60:theorem} give samplers whose output distributions satisfy $\TV(p_{\mathcal C},q_{\mathcal C})\le\varepsilon$ without assuming anticoncentration.

\paragraph{Circuit ensemble: average-case gate randomness vs.\ worst-case circuits.}
In Ref.~\cite{Angrisani2026}, each layer must be sampled independently from a distribution invariant under single-qubit unitary $1$-designs (locally unbiased layers) for nonunital or depolarizing-like noise, or approximately locally scrambling ensembles for dephasing-like noise. Indeed, Supplemental Theorem~G1 of Ref.~\cite{Angrisani2026} proves (assuming $\mathrm{BPP}\neq\mathrm{BQP}$) that randomness in the input state alone is insufficient for fixed circuits under nonunital noise, because carefully compiled circuits can exploit nonunital dissipation as a ``quantum refrigerator'' to sustain fault-tolerant quantum computation. Our deterministic result (Theorem~\ref{det:sampling}) avoids gate-randomness assumptions altogether by operating in the strong-reset regime $\theta<1$, where dissipation outpaces gate-induced correlation growth for \emph{every} geometrically local circuit. In one dimension, Theorem~\ref{g60:theorem} introduces Haar gate averaging specifically to relax the amplitude-damping threshold from the deterministic strong-reset regime down to $\gamma\ge 0.60$ for any fixed relaxation axis.

\paragraph{Noise reduction vs.\ biased cluster expansion, and geometric locality.}
Angrisani \emph{et al.}~\cite[Appendix~B]{Angrisani2026} factor a depolarizing map out of the local noise. They choose its rate $p_{\mathrm{eff}}=1-\chi_{\cD}(\cN)$ so that the adjoint of the remaining linear map does not increase the squared Frobenius norm on average over local random gates. This factorization controls the contribution of Pauli paths of large cumulative weight to the estimator; the output distribution is still that of the original noisy circuit. In our qubit construction, the reset $\mathcal R_\tau$ with $\tau=\cN(I/2)$ reproduces the polarization generated from a maximally mixed input. We expand in the residual $\mathcal E=\cN-\mathcal R_\tau$ to prove spatial CMI decay under the strong-reset criterion (Theorem~\ref{rst:cmi}); a separate contraction estimate gives temporal forgetting. Evaluating our window marginals uses geometric locality: a truncated backward light cone contains $V=O((r+h+1)^D)$ qubits. The observable estimator of Ref.~\cite{Angrisani2026} allows arbitrary circuit connectivity.

\subsection{Comparison with approximate-Markovian and cluster-expansion samplers}

Within the classical sampling literature, several recent works exploit spatial correlation decay or cluster expansions to bypass global tensor-network contraction:

\paragraph{Unital cluster and polymer expansions.}
Aharonov \emph{et al.}~\cite{Aharonov2023} obtain $\poly(R_{\rm AM})$ sampling for random circuits under depolarizing noise, relying on Pauli invariance and ideal anticoncentration. To remove gate-randomness assumptions, Zhang \emph{et al.}~\cite{Zhang2025Markov} apply a cluster expansion around the maximally mixed state $I/2$ for strong depolarizing noise, proving approximate Markovianity and $\exp[O((\log R_0)^D)]$ sampling for arbitrary local gates (using direct light-cone sampling at $T=O(\log n)$ and convergence to uniformity at larger depths). Similarly, Nelson \emph{et al.}~\cite{Nelson2026} use a polymer expansion to obtain a $\poly(n,\varepsilon^{-1})$ sampler with a pointwise relative-error guarantee for local unital operations followed by depolarizing noise, above a depth threshold $T>T_{\mathrm{crit}}$. For depolarizing noise, $I/2$ is a fixed point. For a nonunital qubit channel, an expansion about $\mathcal R_{I/2}$ puts the polarization $\cN(I/2)-I/2$ in the residual along with the dependence on the input. Choosing $\tau=\cN(I/2)$ absorbs this polarization at zeroth order, so $(\cN-\mathcal R_\tau)(I)=0$. When the strong-reset criterion holds, Theorem~\ref{det:sampling} gives $\exp[O((\log R_0)^D)]$ sampling to the target TV accuracy for any local gate list and any depth $T\ge1$.

\paragraph{Random-circuit patching under nonunital noise.}
Lee \emph{et al.}~\cite{Lee2025} study sampling from local $2$-design random circuits under general nonunital noise via a patching algorithm, achieving runtime $\exp[O((\log R_{\rm AM})^{D^2})]$. However, their guarantee \emph{assumes} exponential decay of ensemble-averaged CMI at all circuit depths. Our framework closes this gap in two ways: (i) in the strong-reset regime $\theta<1$, Theorem~\ref{rst:cmi} \emph{proves} depth-uniform exponential CMI decay deterministically in any fixed dimension $D$ and improves the scaling from $\exp[O((\log R_{\rm AM})^{D^2})]$ to $\exp[O((\log R_0)^D)]$; and (ii) for 1D Haar-random circuits under amplitude damping with $\gamma\ge 0.60$, Sec.~\ref{sec:ensemble-sampling} \emph{proves} averaged exponential CMI decay via fourth-moment bounds and conditional-independence determinants, yielding $\poly(R_{\rm AM})$ sampling without unproven Markovian assumptions.

Section~\ref{em:deterministic-sampling} gives the noise parameters and an outline of the strong-reset sampling proof. Section~\ref{sec:fixed-circuit} develops the biased cluster expansion and temporal-forgetting bounds for arbitrary local circuits in the strong-reset regime (Theorems~\ref{rst:cmi} and~\ref{det:sampling}), Sec.~\ref{sec:nonhaar-numerics} tests the resulting sampler on structured non-Haar circuits below the sufficient reset threshold, and Sec.~\ref{sec:ensemble-sampling} proves ensemble-averaged CMI decay and polynomial-time sampling for 1D Haar circuits with $\gamma \ge 0.60$ (Theorem~\ref{g60:theorem}).

\section{Noise parameters and proof outline for classical sampling}
\label{em:deterministic-sampling}

\subsection{Amplitude-damping parameters for Theorems~\ref{thm:mk-sampling} and~\ref{thm:haar-ad}}
\label{em:ad-parameters}
For amplitude damping of strength $\gamma$ about an axis making angle $\phi$ with the measurement axis, choose $\tau_0=\mathcal N(I/2)$.

\paragraph{Strong-reset parameter.}
It is shown that
\begin{equation}
     \eta_{\tau_0}=\sqrt{1-\gamma}+\frac{1-\gamma}{2},\qquad
     a_{\tau_0}=\frac{1-\gamma|\cos\phi|}{2},
     \label{eq:em-ad-reference}
\end{equation}
and therefore
\begin{equation}
     \theta=
     \frac{G_\Delta[\sqrt{1-\gamma}+(1-\gamma)/2]}
     {1-\gamma|\cos\phi|}.
     \label{eq:em-ad-theta}
\end{equation}
For any fixed $|\cos\phi|<1$, this tends to zero as $\gamma\uparrow1$, giving the strong-reset regime of Theorem~\ref{thm:mk-sampling}. The aligned case $|\cos\phi|=1$ does not satisfy this criterion for $\gamma<1$. The exact inverted inequality for $\gamma$ is given in Sec.~\ref{rst:rotated-ad}. At $\gamma=1$ and $T\ge1$, the final noise produces a known product state and sampling is immediate.

\paragraph{Haar-averaged decay parameters.}
For $0.60\le\gamma<1$, the Haar moment conditions hold with
\begin{equation}
     R^2=\frac{3(1+\gamma)}{3-\gamma},\qquad
     S=\sqrt{b_0}+\sqrt{b_1},
     \label{eq:em-haar-RS}
\end{equation}
where the physical terminal effects give
\begin{equation}
     b_{0,1}=\frac{(1\pm\gamma\cos\phi)^2+
     (1-\gamma)(1-\gamma\cos^2\phi)}{4}.
     \label{eq:em-haar-terminal}
\end{equation}
The spatial decay factor $q=S/\sqrt R$ satisfies
\begin{equation}
     q\le q_\gamma:=
     \left[\frac{(2-\gamma)^2(3-\gamma)}{3(1+\gamma)}\right]^{1/4}
     \le(49/50)^{1/4}<1.
     \label{eq:em-haar-q}
\end{equation}
For a simple bound uniform in the relaxation axis, Eq.~\eqref{eq:em-haar-q} gives $\log(1/q_\gamma)\ge\gamma/120$. This holds at the lower endpoint, and the derivative of the left-hand side is at least $1/2$ throughout the stated range. The same moments bound the window error by a term proportional to $R^{-h}S^{|W|}$. Writing $L=\log[(n+T+2)/(\varepsilon\delta)]$, we may therefore take $r=O(L/\log(1/q_\gamma))=O(L/\gamma)$. Since $R\ge\sqrt{2}$ and $S\le\sqrt R$, a depth $h=O(L+r)$ suffices for the window marginals. The one-dimensional backward cone has width $O(r+h+1)$, giving the time bound in Theorem~\ref{thm:haar-ad}. Section~\ref{sec:ensemble-sampling} gives the full proof.

\subsection{Proof outline of Theorem~\ref{thm:mk-sampling}}
\label{sm:proof-outline}
We prove Theorem~\ref{thm:mk-sampling} by combining spatial CMI decay, temporal forgetting, and stability of sequential sampling under marginal approximation. Fix an allowed circuit with $T\ge1$; for $T=0$, sample the product input directly.

\paragraph{Spatial truncation.}
Use the spatial windows defined above and apply Theorem~\ref{thm:reset-cmi} with $A=\{v_i\}$, $B=B_i(r)$, and $C=C_i(r)$, with all ungenerated outputs summed out. Since each step generates a single output bit, $\min\{|A|,|C|\}=1$ in every spatial dimension whenever $C_i$ is nonempty, and nearest-neighbor geometry gives $\ell_{AC}\ge r+1$. Pinsker's inequality and sequential replacement bound the ideal window sampler's error by
\begin{equation}
     \begin{aligned}
         E_{\rm sp}(r)&:=\TV(p_{\mathcal C},q_{{\mathcal C},r})\le B_{\rm sp}(r),\\
         B_{\rm sp}(r)&:=\sum_{i=1}^n
         \sqrt{\frac{I_{p_{\mathcal C}}(X_{v_i}:X_{C_i}\mid X_{B_i})}{2}}\\
         &\le n b_\theta\theta^{r/2},
     \end{aligned}
     \label{eq:em-spatial-error}
\end{equation}
where $b_\theta=\max\{1,\sqrt{C_\Delta/[2(1-\theta)]}\}$ and empty discarded regions contribute zero. Choose the integer radius $r=\lceil 2\log(2nb_\theta/\varepsilon)/\log(1/\theta)\rceil$. Then $B_{\rm sp}(r)\le\varepsilon/2$ and $r=O_{\cN,\tau,D}(\log(n/\varepsilon))$.

\paragraph{Window-marginal accuracy.}
Let $W_i=B_i(r)\cup\{v_i\}$ and $s=\max_i|W_i|=O((r+1)^D)$. The same reset criterion implies $\kappa:=8\eta_\tau<1$ for the one- and two-qubit gates considered here. Lemma~\ref{det:temporal} (temporal forgetting) shows that replacing the input to an $h$-layer suffix changes its measured $W_i$ marginal by at most $2|W_i|\kappa^h$ in TV. Set
\begin{equation}
     h_0=\left\lceil\frac{\log(8ns/\varepsilon)}
                             {\log(1/\kappa)}\right\rceil,
     \qquad h=\min\{T,h_0\}.
     \label{eq:em-suffix-depth}
\end{equation}
The truncated-circuit marginals $\widetilde p_{i,h}$ defined above then satisfy $\TV(p_{{\mathcal C},W_i},\widetilde p_{i,h})\le\varepsilon/(4n)$, with zero error when $h=T$.

\paragraph{Total error and time cost.}
For the implemented sampler $q_{{\mathcal C},r,h}$, Lemma~\ref{hd:error-lemma} (spatial-window and marginal error) gives
\begin{equation}
     \begin{aligned}
         \TV(p_{\mathcal C},q_{{\mathcal C},r,h})
         &\le B_{\rm sp}(r)
               +2\sum_{i=1}^n\TV(p_{{\mathcal C},W_i},\widetilde p_{i,h})\\
         &\le\varepsilon/2+2n\,\varepsilon/(4n)=\varepsilon.
     \end{aligned}
     \label{eq:em-total-error}
\end{equation}
The backward light cone is contained in a lattice ball of radius $r+h$, containing at most $V=O((r+h+1)^D)$ qubits. Dense density-matrix simulation computes each marginal in time $O((h+1)V4^V)$. Since $r,h=O_{\cN,\tau,D}(\log R_0)$, we have $V=O_{\cN,\tau,D}((\log R_0)^D)$. Summing over the $n$ marginals and including circuit input, conditional normalization, and sample generation gives the total cost in Eq.~\eqref{eq:hd-time-main}. This proves Theorem~\ref{thm:mk-sampling}. The detailed light-cone construction and cost accounting are given in the proof of Theorem~\ref{det:sampling} (SM, Sec.~\ref{sm:algorithm-cost}).

\clearpage
\section{Strong-reset sampling for every allowed circuit}
\label{sec:fixed-circuit}

\subsection{Reset backgrounds and deterministic CMI decay}
\label{rst:scope}

\paragraph{Physical picture and proof roadmap.}
Replacing every noise map by the reset $\mathcal R_\tau$ gives the product output $\tau^{\otimes n}$, whose measurement outcomes have zero CMI. The reference state need not be stationary for the physical channel. For qubits, choosing $\tau=\cN(I/2)$ accounts exactly for the polarization generated from a maximally mixed input. For the reset interpolation $\cN_v(z_v)$ of main-text Definition~\ref{def:reset-reference}, let $P_L(\boldsymbol z;x_L)$ denote the probability of observing $x_L$ on the output region $L$. The product reference probability and the normalized marginal are
\[
     \nu_L(x_L)=\prod_{j\in L}\langle x_j|\tau|x_j\rangle,\qquad
     F_L(\boldsymbol z;x_L)=\frac{P_L(\boldsymbol z;x_L)}{\nu_L(x_L)}.
\]
At the all-reset point, $P_L(\boldsymbol 0;x_L)=\nu_L(x_L)>0$, so $F_L(\boldsymbol 0;x_L)=1$. We expand $F_L$ about this point in insertions of the residual $\mathcal E=\cN-\mathcal R_\tau$.

Lemma~\ref{rst:derivative} bounds the contribution of each set of insertions: final sites left at the reset cancel against the normalization of $F_L$. By Lemma~\ref{rst:factor}, $F_L$ factorizes on disconnected supports, so mixed derivatives of $\log F_L$ on such supports vanish. In the four-logarithm combination for CMI, a connected cluster also cancels unless it meets both $A_T$ and $C_T$. Proposition~\ref{rst:coefficient} bounds the coefficient of each cluster by summing over its connected partitions. Counting clusters anchored at each site of the smaller endpoint region and summing from order $\ell_{AC}$ gives the depth-uniform decay in Theorem~\ref{rst:cmi}.

We extend the depolarizing cluster argument of Ref.~\cite{Zhang2025Markov} to a biased reset reference. Its connected-partition and graph-counting estimates provide the combinatorial input.

\subsubsection{Circuit geometry}
For this subsection, extend main-text Definition~1 to fixed local dimension $d_0\ge2$ and disjoint gates on at most $k$ sites, without requiring lattice locality. All other model assumptions are unchanged. Take $T\ge1$ and retain the reference condition $a_\tau>0$.

The main-text noise-location adjacency defines $G$ on vertices $v=(i,t)$. Each vertex is incident to at most two gates, each involving at most $2k$ noise locations, so $\deg G\le4k-2$ and $\Delta=\max\{2,4k-2\}$ is independent of $n,T$. For an output region $X$, write $X_T=\{(i,T):i\in X\}$; the main-text separation is $\ell_{AC}=d_G(A_T,C_T)$, taken to be infinite when the sets are disconnected.

\subsubsection{Cluster notation}
For products and logarithmic combinations of marginals on different regions, we restrict the same output string to each region.

A cluster $\mathbf W=(\mu_v)_{v\in V(G)}$ is a multiset of noise vertices, where $\mu_v$ counts occurrences of location $v$. Its total order, multiplicity factorial, and derivative are
\[
     m=|\mathbf W|=\sum_v\mu_v,\qquad
     \mathbf W!=\prod_v\mu_v!,\qquad
     D_{\mathbf W}=\left.\prod_v\partial_{z_v}^{\mu_v}\right|_{\boldsymbol z=0}.
\]
The coefficient of $\prod_v z_v^{\mu_v}$ in $\log F_L$ is $D_{\mathbf W}\log F_L/\mathbf W!$. Connectivity refers to the vertices with $\mu_v>0$ in $G$. For a set $S$ of distinct locations, $D_S$ takes one derivative at each location in $S$. Below, $\|\cdot\|_\infty$ means the maximum absolute value over output strings $x_L$. Derivatives of $F_L$ vanish if some $\mu_v>1$, but derivatives of $\log F_L$ need not vanish in that case.

\subsubsection{Dynamical estimate and factorization}
The diamond norm is the completely bounded induced trace norm; it controls a residual insertion even when its input is entangled with other wires.
\begin{mklemma}[Final-layer derivative bound]
    \label{rst:derivative}
    For a set $S$ of $s$ distinct noise locations, let
    $J=\{i\in L:(i,T)\in S\}$. Then
    \begin{equation}
         D_S P_L=(D_S P_J)\nu_{L\setminus J},\qquad
         \|D_S F_L\|_\infty\le (2a_\tau)^{-|J|}\eta_\tau^s
         \le\left(\frac{\eta_\tau}{2a_\tau}\right)^s.
         \label{rst:derivative-bound}
    \end{equation}
\end{mklemma}
\paragraph{Proof.}
To establish Eq.~\eqref{rst:derivative-bound}, we show that final-layer reset sites factor out of the normalization, while each final-layer residual $\mathcal E$ yields an extra factor of $1/2$ via trace annihilation ($\Tr\mathcal E = 0$).

\emph{Residual insertions.}
Differentiating the reset interpolation gives $\Omega_S:=D_S\rho_{\rm out}$ by placing $\mathcal E$ at the $s$ locations in $S$ and $\mathcal R_\tau$ everywhere else. It is Hermitian because all these maps preserve Hermiticity. Partial trace and measurement commute with differentiation, so measuring $J$ in $\Omega_S$ gives $D_SP_J$. Here $J$ specifies the observed outputs; $D_SP_J$ still differentiates at every location in $S$.

\emph{Cancellation of the final reset factors.}
Set the parameters outside $S$ to zero and write $K=L\setminus J$. Every final noise map on $K$ is then a reset, which discards its input and prepares $\tau$ independently of the remaining wires. Consequently,
\[
    P_L(\boldsymbol z_S,\boldsymbol0_{S^c};x_L)
    =P_J(\boldsymbol z_S,\boldsymbol0_{S^c};x_J)\nu_K(x_K).
\]
The factor $\nu_K$ is parameter-independent. Differentiating and dividing by $\nu_L=\nu_J\nu_K$ gives
\[
    D_SP_L=(D_SP_J)\nu_K,\qquad
    D_SF_L(x_L)=\frac{D_SP_J(x_J)}{\nu_J(x_J)}.
\]
This cancellation confines the normalization cost to the selected final sites $J$, rather than the whole measured region $L$.

\emph{Norm bound.}
Unitary gates, resets, and measurement are CPTP maps and contract the trace norm on Hermitian inputs. Each residual insertion, including its extension to the other wires, satisfies $\|(\mathcal E\otimes\mathrm{id})(A)\|_1 \le\eta_\tau\|A\|_1$ by the diamond-norm definition. Starting from $\|\rho_0\|_1=1$ and applying these bounds along the circuit therefore yields
\[
    \sum_{x_J}|D_SP_J(x_J)|\le\|\Omega_S\|_1\le\eta_\tau^s.
\]

\emph{A factor $1/2$ from each selected final site.}
Write $g(x_J)=D_SP_J(x_J)$. Both $\cN$ and $\mathcal R_\tau$ preserve trace, so $\Tr\mathcal E(A)=0$. Every $j\in J$ carries $\mathcal E$ in the final layer; tracing out that output therefore gives $\Tr_j\Omega_S=0$, including when its input is correlated with other wires. Equivalently, for every fixed string on the other sites,
\[
    \sum_{x_j}g(x_j,x_{J\setminus\{j\}})=0 \qquad (j\in J).
\]
For a target string $x_J$, expand the product in the following identity:
\[
     g(x_J)=\sum_{y_J}g(y_J)\prod_{j\in J}\left(\mathbf1_{\{y_j=x_j\}}-\tfrac12\right).
\]
The term selecting every indicator is $g(x_J)$; every other term omits at least one coordinate and vanishes by the zero-sum identity above. Each factor in the product has absolute value $1/2$, for any local dimension. Thus
\[
    \max_{x_J}|g(x_J)|
    \le 2^{-|J|}\sum_{y_J}|g(y_J)|
    \le 2^{-|J|}\eta_\tau^s.
\]
For qubits this first inequality is an equality: the zero-sum identity forces $g$ to change sign when any one bit is flipped, so $g(x_J)=\beta_S(-1)^{\sum_{j\in J}x_j}$ for a scalar $\beta_S$. The gain therefore comes from the trace-annihilating final residuals, not from averaging over gates or outcomes.

Finally, $\nu_J(x_J)\ge a_\tau^{|J|}$ gives
\[
    \|D_SF_L\|_\infty
    =\max_{x_J}\frac{|g(x_J)|}{\nu_J(x_J)}
    \le (2a_\tau)^{-|J|}\eta_\tau^s
    \le\left(\frac{\eta_\tau}{2a_\tau}\right)^s.
\]
The last step uses $|J|\le s$ and $0<2a_\tau\le2/d_0\le1$. If $J=\varnothing$ and $S\ne\varnothing$, the derivative of the normalized empty marginal is zero; for $S=\varnothing$, the claim is $F_L(\boldsymbol0)=1$.
\hfill$\square$

\begin{mklemma}[Reset factorization]
\label{rst:factor}
If $S_1,S_2$ are disjoint and have no edge between them in $G$, then
\begin{equation}
     F_L\big|_{z_{(S_1\cup S_2)^c}=0}
     =\left(F_L\big|_{z_{S_1^c}=0}\right)
      \left(F_L\big|_{z_{S_2^c}=0}\right).
     \label{rst:factor-eq}
\end{equation}
Consequently, a disconnected cluster has $D_{\mathbf W}\log F_L=0$. Moreover, for
\begin{equation}
 H=\log F_{AB}+\log F_{BC}-\log F_B-\log F_{ABC},
 \label{rst:H}
\end{equation}
$D_{\mathbf W}H=0$ unless the cluster is connected and meets both $A_T$ and $C_T$.
\end{mklemma}
\paragraph{Proof.}
Write $P_L^S=P_L(\boldsymbol z_S,\boldsymbol0_{S^c};x_L)$ and $F_L^S=P_L^S/\nu_L$. Thus the locations in $S$ remain variable, while all other locations carry reset maps. All identities hold for each fixed measured output string.

\emph{Reset maps separate the active components.}
A reset traces the incoming wire and supplies a fresh outgoing state:
\[
 (\mathcal R_{\tau,i}\otimes\mathrm{id})(Y)
 =\tau_i\otimes\operatorname{Tr}_iY.
\]
Cutting the circuit at every location outside $S$ therefore leaves independent tensor contractions associated with the connected components $S^{(1)},\ldots,S^{(q)}$ of $G[S]$. This is precisely the role of the graph adjacency: locations joined through one gate are adjacent, and a path through several gates must traverse the intervening active noise locations. The product input and product measurement do not connect distinct components.

Let $L_a=\{i\in L:(i,T)\in S^{(a)}\}$ and let $L_0$ contain the remaining measured sites. If $Z_a$ denotes the contraction for component $S^{(a)}$, the final resets on $L_0$ give
\[
 P_L^S=\nu_{L_0}\prod_a Z_a,\qquad
 F_L^S=\prod_a f_a,\qquad f_a:=Z_a/\nu_{L_a}.
\]
Each component has normalized incoming states and trace-preserving maps, so summing its measured outputs gives $\sum_{x_{L_a}}Z_a=1$; in particular, a component with no measured output contributes one. Setting all its active parameters to zero resets its measured final sites, giving $Z_a(\boldsymbol0)=\nu_{L_a}$ and $f_a(\boldsymbol0)=1$. Because $S_1$ and $S_2$ are disjoint and no edge connects them, each connected component of $G[S_1\cup S_2]$ lies entirely in one set. Setting the parameters in $S_2$ to zero replaces its component factors by $f_a(\boldsymbol0)=1$ and leaves those in $S_1$ unchanged, giving $F_L^{S_1}$; interchanging the sets gives $F_L^{S_2}$. Hence $F_L^{S_1\cup S_2}=F_L^{S_1}F_L^{S_2}$.

\emph{Only connected logarithmic coefficients survive.}
Let $U$ be the support of $\mathbf W$. Parameters outside $U$ may be set to zero before taking $D_{\mathbf W}$. If $U=U_1\cup U_2$ is a disconnected partition, the factorization just proved implies
\[
 \log F_L^U=\log F_L^{U_1}+\log F_L^{U_2}.
\]
These logarithms are well defined near the origin because each factor equals one there. Each summand omits all variables in the other component, so any derivative involving both components vanishes. This also covers repeated vertices, which only increase the derivative orders.

\emph{The CMI combination selects clusters meeting both endpoints.}
If $U\cap A_T=\varnothing$, the final sites of $A$ are reset throughout the restricted interpolation. Hence
\[
     P_{ABC}^U=\nu_A P_{BC}^U,\quad P_{AB}^U=\nu_A P_B^U,
     \qquad
     F_{ABC}^U=F_{BC}^U,\quad F_{AB}^U=F_B^U.
\]
The four terms of $H^U$ therefore cancel in pairs, giving $D_{\mathbf W}H=0$. The same argument applies if $U\cap C_T=\varnothing$. Together with the connectedness condition, this leaves only connected clusters meeting both $A_T$ and $C_T$.
\hfill$\square$

\subsubsection{Logarithmic coefficients: combinatorial input and dynamical bound}
\label{sm:log-coefficients}
The constants in the main-text CMI bound are specified by
\begin{equation}
     A_\Delta=2e(\Delta+1),
     \qquad
     b_\Delta=1+e(\Delta-1),
     \qquad
     G_\Delta=A_\Delta b_\Delta,
     \qquad
     C_\Delta=\frac{4A_\Delta e\Delta}{b_\Delta}.
     \label{rst:constants}
\end{equation}
We retain $\theta$ as defined in the main-text reset criterion.

\begin{mkproposition}[All-order coefficient estimate]
\label{rst:coefficient}
For every cluster of weight $m\ge1$,
\begin{equation}
     \frac1{\mathbf W!}\|D_{\mathbf W}\log F_L\|_\infty
     \le(\eta_\tau/(2a_\tau))^m A_\Delta^{m+1}.
     \label{rst:log-bound}
\end{equation}
\end{mkproposition}
\paragraph{Proof.}
Lemma~\ref{rst:derivative} gives $\|D_SF_L\|_\infty\le c^{|S|}$, with $c=\eta_\tau/(2a_\tau)$, and Lemma~\ref{rst:factor} gives factorization over disconnected supports. Together with $F_L(\boldsymbol0)=1$ and affine dependence on each noise parameter, these properties allow the connected-partition argument and coloring estimate of Ref.~\cite{Zhang2025Markov} (Appendix~A.4, Lemmas~5--6) to be applied to $F_L$.

To track repeated locations, replace a location $v$ of multiplicity $\mu_v$ in $\mathbf W$ by distinguishable copies $(v,1),\ldots,(v,\mu_v)$. Join two copies when their locations coincide or are adjacent in $G$. A connected partition $\pi$ of this labeled graph determines a multiset of connected blocks $\mathsf P$. Writing $\mathsf P!$ for the factorials of identical-block multiplicities, the number of labeled partitions representing $\mathsf P$ is $\frac{\mathbf W!}{\mathsf P!\prod_{V\in\mathsf P}V!}$. Only blocks $V$ with no repeated locations contribute, so $V!=1$ for every surviving term.

Expanding the formal series $\log F_L=\sum_{l\ge1}(-1)^{l-1}(F_L-1)^l/l$ and factorizing disconnected derivatives produces connected-partition coefficients $K(\pi)$. They are signed sums over proper colorings of the block-interaction graph: blocks in the same factor of $F_L-1$ receive the same color and must be mutually disconnected. Thus
\[
    D_{\mathbf W}\log F_L
    =\sum_{\pi}K(\pi)\prod_{V\in\pi}D_VF_L,
    \qquad
    \left\|\prod_{V\in\pi}D_VF_L\right\|_\infty
    \le c^{\sum_{V\in\pi}|V|}=c^m.
\]
The labeled-partition convention and the estimate $\sum_\pi|K(\pi)|\le\mathbf W! A_\Delta^{m+1}$ are those of Appendix~A.4, Lemmas~5--6, of Ref.~\cite{Zhang2025Markov}. Taking norms and dividing by this Taylor factorial proves Eq.~\eqref{rst:log-bound}.
\hfill$\square$

\setcounter{restatedtheorem}{2}
\begin{restatedtheorem}[CMI decay near a reset channel; general form of the main-text theorem]
\label{rst:cmi}
Suppose $0<\theta<1$. For the qudit architecture above and pairwise disjoint output regions $A,B,C$ with $A,C$ nonempty, the main-text bound remains valid: $I_P(A:C\mid B)\le C_\Delta\min\{|A|,|C|\}\theta^{\ell_{AC}}/(1-\theta)$. It is zero for disconnected endpoints. If $\eta_\tau=0$, the output is the product distribution $\nu^{\otimes n}$ and its CMI vanishes.
\end{restatedtheorem}
\paragraph{Proof: convergence at the original noise channel.}
The number of connected weight-$m$ multisets containing a specified vertex is at most $e\Delta b_\Delta^{m-1}$, as in Lemma 3 of Appendix A of Ref.~\cite{Zhang2025Markov}. Hence Proposition~\ref{rst:coefficient}, summed over all anchors, proves absolute convergence of each logarithmic series on $\max_v|z_v|<1/\theta$. The sum agrees near the origin with $\log F_L$. Exponentiating that sum gives $F_L$ throughout this polydisc by analytic continuation, so there are no zeros there. For the real CPTP interpolation, the continued logarithm is consequently the ordinary real logarithm of the positive probability ratio. Since $\theta<1$, the convergence domain includes $\boldsymbol z=\boldsymbol1$. At this endpoint, every $\cN_v(1)=\mathcal R_\tau+\mathcal E=\cN$, so the convergent expansion describes the original noisy circuit.

\paragraph{Proof: cancellation and cluster tail.}
For a fixed circuit, CMI is the average of the log ratio over joint measurement outcomes, weighted by $P_{ABC}$:
\begin{equation}
     \begin{aligned}
     I_P(A:C\mid B)
     &=\sum_{x_{ABC}}P_{ABC}(x_{ABC})
     \log\frac{P_{ABC}(x_{ABC})P_B(x_B)}{P_{AB}(x_{AB})P_{BC}(x_{BC})}\\
     &=-\sum_{x_{ABC}}P_{ABC}(x_{ABC})H(x_{ABC})
     \le\|H\|_\infty.
     \end{aligned}
     \label{rst:cmi-H}
\end{equation}
The second line uses Eq.~\eqref{rst:H}, in which the product-reference factors cancel. By Lemma~\ref{rst:factor}, every surviving cluster is connected and meets both final regions. Its order is therefore at least $\ell_{AC}$.

Let $X$ be the smaller of $A$ and $C$. Every surviving cluster contains a vertex in $X_T$. For each fixed vertex in $X_T$, the number of connected order-$m$ clusters containing it is at most $e\Delta b_\Delta^{m-1}$. Summing over the $|X_T|=\min\{|A|,|C|\}$ vertices counts every contributing cluster at least once, so it gives an upper bound despite possible repetitions. This produces the region-size factor in Theorem~\ref{rst:cmi}. Applying Eq.~\eqref{rst:log-bound} to the four terms of $H$ then gives
\begin{equation}
     \|H\|_\infty
     \le4\min\{|A|,|C|\}\sum_{m\ge\ell_{AC}}
     e\Delta b_\Delta^{m-1}(\eta_\tau/(2a_\tau))^m A_\Delta^{m+1}
     =C_\Delta\min\{|A|,|C|\}
     \frac{\theta^{\ell_{AC}}}{1-\theta}.
\end{equation}
The number of possible anchors is exactly the size of a final output region, independent of $T$. Together with the size- and depth-independent degree bound, this yields the depth-uniform constants in Theorem~\ref{rst:cmi}. The argument is uniform over the conditioning region $B$, including marginalizing any other output sites.\hfill$\square$

\subsection{Exact qubit criterion and noise examples}
\label{rst:qubit-section}
\label{rst:qubit}

We derive the Bloch formulas for the qubit reset parameters in Eq.~\eqref{eq:bloch-reset-parameters} of the main text and show that a Bell state attains the diamond norm of $\mathcal E=\cN-\mathcal R_{\tau_0}$.

\setcounter{restatedproposition}{0}
\begin{restatedproposition}[Exact qubit residual]
\label{rst:diamond}
With Bloch data $(M,\boldsymbol t)$, reference $\tau_0=\cN(I/2)$, and singular values $s_1\ge s_2\ge s_3$ of $M$ as in the main text, $\eta_{\tau_0}=\max\{s_1,(s_1+s_2+s_3)/2\}$ and $a_{\tau_0}=(1-|t_z|)/2$.
\end{restatedproposition}
\paragraph{Proof.}
The difference $\mathcal E=\cN-\mathcal R_{\tau_0}$ sends $I$ to zero and has Bloch matrix $M$ on traceless operators. Input and output unitary conjugations leave its diamond norm unchanged. A signed singular value decomposition using proper rotations reduces $M$ to $\operatorname{diag}(\lambda_1,\lambda_2,\lambda_3)$, with $|\lambda_j|=s_j$. In that basis $\mathcal E=\sum_{\alpha=0}^3 c_\alpha\operatorname{Ad}_{\sigma_\alpha}$, where $\operatorname{Ad}_U(A)=UAU^\dagger$, $\sigma_0=I$, and
\begin{equation}
     (c_0,c_1,c_2,c_3)=\tfrac14(
     \lambda_1+\lambda_2+\lambda_3,
     \lambda_1-\lambda_2-\lambda_3,
     -\lambda_1+\lambda_2-\lambda_3,
     -\lambda_1-\lambda_2+\lambda_3).
\end{equation}
The triangle inequality and $\|\operatorname{Ad}_{\sigma_\alpha}\|_\diamond=1$ give $\|\mathcal E\|_\diamond\le\sum_\alpha|c_\alpha|$. For the normalized Bell state $|\Phi^+\rangle=(|00\rangle+|11\rangle)/\sqrt2$, the four vectors $(\sigma_\alpha\otimes I)|\Phi^+\rangle$ are orthonormal. Thus $(\mathcal E\otimes\mathrm{id})(|\Phi^+\rangle\langle\Phi^+|)$ has eigenvalues $c_\alpha$ and trace norm $\sum_\alpha|c_\alpha|$, matching the upper bound. This proves that the Bell-state input is optimal.

The identity $(U\otimes I)|\Phi^+\rangle=(I\otimes U^{\mathsf T})|\Phi^+\rangle$ transfers an input unitary to the reference qubit. Since the trace norm is invariant under unitary conjugation, the Bell-state value is unchanged by the input and output rotations used above, so it also attains the norm in the original basis. The sum $\sum_\alpha|c_\alpha|$ equals $\max\{s_1,(s_1+s_2+s_3)/2\}$ for either sign of $\det M$. Finally, the measured diagonal of $\tau_0$ is $(1+t_z,1-t_z)/2$.\hfill$\square$

\subsubsection{Finite-temperature amplitude damping}
For generalized amplitude damping (GAD) along the measurement $z$ axis, let $\gamma\in(0,1)$ be the relaxation strength and $r_{\rm th}\in(0,1)$ the excited-state population of its thermal stationary state. Set $q=1-\gamma$. The Bloch data are\cite{Khatri2020}
\begin{equation}
     M=\operatorname{diag}(\sqrt q,\sqrt q,q),\qquad
     t_z=\gamma(1-2r_{\rm th}).
     \label{rst:gad}
\end{equation}
One Kraus convention is $K_0=\sqrt{1-r_{\rm th}}\operatorname{diag}(1,\sqrt q)$, $K_1=\sqrt{1-r_{\rm th}}\sqrt\gamma\,|0\rangle\langle1|$, $K_2=\sqrt{r_{\rm th}}\operatorname{diag}(\sqrt q,1)$ and $K_3=\sqrt{r_{\rm th}}\sqrt\gamma\,|1\rangle\langle0|$.

\paragraph{Cluster convergence and CMI decay.}
Applying Proposition~\ref{rst:diamond} to Eq.~\eqref{rst:gad}, the reset criterion becomes
\begin{equation}
     \theta=G_\Delta\,
     \frac{\sqrt{1-\gamma}+(1-\gamma)/2}
          {1-\gamma|1-2r_{\rm th}|}<1.
     \label{rst:gad-criterion}
\end{equation}
For every fixed $r_{\rm th}\in(0,1)$, the numerator tends to zero and the denominator to $2\min(r_{\rm th},1-r_{\rm th})>0$ as $\gamma\uparrow1$. Thus the condition holds on an open interval with strictly $\gamma<1$. At zero temperature with the relaxation axis aligned with the measurement axis, $r_{\rm th}=0$, the denominator instead equals $1-\gamma$, and $\eta_{\tau_0}/(2a_{\tau_0})$ diverges as $\gamma\uparrow1$.

\paragraph{Relation to entanglement breaking.}
A channel is entanglement breaking (EB) if its action on one part of any joint state produces a separable state; equivalently, it admits a measure-and-prepare representation\cite{Horodecki2003EB}. GAD is EB exactly when\cite[Sec.~IV]{Khatri2020}
\begin{equation}
     1-\gamma\le\gamma^2r_{\rm th}(1-r_{\rm th}).
     \label{rst:gad-eb}
\end{equation}
To compare with Eq.~\eqref{rst:gad-criterion}, set $r=\min\{r_{\rm th},1-r_{\rm th}\}\le1/2$ and $s=\sqrt{1-\gamma}$, so $\eta_{\tau_0}=s+s^2/2$ and $a_{\tau_0}=r+(1-2r)s^2/2$. Since $G_\Delta>2$, the reset criterion implies $\eta_{\tau_0}<a_{\tau_0}$, hence $s<r\gamma$ and
\[
     1-\gamma=s^2<r^2\gamma^2
     \le r(1-r)\gamma^2
     =r_{\rm th}(1-r_{\rm th})\gamma^2.
\]
Thus the GAD interval certified by this reference lies inside the EB region.

In the present circuit architecture, a fixed finite measure-and-prepare representation of EB noise permits exact trajectory sampling from a product input: sample the measurement outcomes within each gate block and retain the resulting product of prepared states after each layer. For fixed local dimension and gate size, this takes $O(nT)$ time.

\subsubsection{A non-entanglement-breaking example: a rotated relaxation axis}
\label{rst:rotated-ad}
For the rotated amplitude-damping channel $\cN_\phi$ defined in the main text, set $s=\sqrt{1-\gamma}$. Its Bloch data are
\[
     M_\phi=R_y(\phi)\operatorname{diag}(s,s,s^2)R_y(\phi)^{\mathsf T},
     \qquad \boldsymbol t_\phi=\gamma(\sin\phi,0,\cos\phi),
\]
where $R_y(\phi)$ is the three-dimensional rotation about the $y$ axis. The singular values $s,s,s^2$ and $t_z=\gamma\cos\phi$ give the residual and reference-probability formulas in the main text. Hence $\theta=G_\Delta(s+s^2/2)/(1-\gamma|\cos\phi|)$. For fixed $0<|\cos\phi|<1$, this tends to zero as $\gamma\uparrow1$, establishing the claimed open interval with $\gamma<1$. The reference probabilities $(1\pm\gamma\cos\phi)/2$ remain biased there.

For an explicit noise threshold, write $c=|\cos\phi|<1$ and $u=G_\Delta^{-1}$. For $s>0$, the reset criterion becomes
\begin{equation}
     \theta<1
     \quad\Longleftrightarrow\quad
     (1-2cu)s^2+2s-2u(1-c)<0.
     \label{rst:ad-reset-quadratic}
\end{equation}
This follows by substituting $\theta=G_\Delta(s+s^2/2)/(1-c+cs^2)$. Since $G_\Delta>2$, we have $1-2cu>0$, so the quadratic is strictly increasing for $s\ge0$. Its unique positive root is
\begin{equation}
     s_{\rm crit}=\frac{2u(1-c)}{1+\sqrt{1+2u(1-c)(1-2cu)}}.
     \label{rst:ad-reset-inverse}
\end{equation}
Hence the strong-reset interval is
\begin{equation}
     0<1-\gamma<s_{\rm crit}^2,
     \label{rst:ad-reset-interval}
\end{equation}
which specializes the general strong-reset criterion of Theorem~1 of the main text to the rotated amplitude-damping channel. This interval is sufficient for sampling. Here $u=G_\Delta^{-1}$ fixes the threshold, while the actual residual parameter $\theta$ varies with $\gamma$ and satisfies $0<\theta<1$ throughout this interval. The denominator in Eq.~\eqref{rst:ad-reset-inverse} exceeds $2$, giving $1-\gamma<u^2(1-c)^2\le G_\Delta^{-2}$.

To verify non-EB behavior, consider the normalized Choi state $J_\gamma=(\mathrm{id}\otimes\mathrm{AD}_\gamma)(|\Phi^+\rangle\langle\Phi^+|)$. Its partial transpose contains the principal block\cite[Sec.~IV]{Khatri2020}
\[
 \frac12\begin{pmatrix}0&s\\s&\gamma\end{pmatrix},
\]
whose smaller eigenvalue is
\[
 \frac{\gamma-\sqrt{\gamma^2+4(1-\gamma)}}4
 =-\frac{1-\gamma}{2}<0\qquad(\gamma<1).
\]
Thus the amplitude-damping Choi state is entangled for every $\gamma<1$. Input and output unitary conjugations act as local unitaries on the Choi state and preserve separability, so $\cN_\phi$ is non-EB as well.

\subsection{Spatial-window sampling in fixed dimension}
\label{hd:section}

We first bound the sampling error in terms of spatial CMI and window-marginal accuracy. This bound is valid for each fixed circuit and will be used in Sec.~\ref{det:section} to prove Theorem~\ref{det:sampling}.

\subsubsection{Geometry and sampling order}
\label{hd:geometry}

We use the circuit model of main-text Definition~1 and the ordering, histories $H_i,B_i(r),C_i(r)$, and windows $W_i(r)$ defined under \emph{Classical Simulation Algorithm}. Write $d_1(u,v)=\|u-v\|_1$ and $s(r)=\max_i|W_i(r)|\le\min\{n,(2r+1)^D\}$. Ungenerated outputs are summed out, and we suppress $r$ when fixed.

Each interaction-graph edge changes the spatial coordinate by at most one lattice step. Projecting a graph path onto the lattice therefore gives $d_G(\{(v_i,T)\},C_{i,T})\ge\min_{u\in C_i}d_1(v_i,u)\ge r+1$ whenever $C_i\ne\varnothing$. The degree bound $\Delta=6$ is independent of $D$, which enters through the window volume.

\subsubsection{Spatial and temporal contributions to sampling error}
\label{hd:conditional-kernels}

For a fixed circuit, write $p=p_{\mathcal C}$ and $q_r=q_{{\mathcal C},r}$. The implemented sampler makes two approximations: it discards the earlier outputs outside $B_i(r)$ when conditioning the next bit, and it replaces the early circuit evolution by a known product reset state when computing the joint marginal on $W_i$. The first causes spatial truncation error; the second causes temporal truncation error.

To separate these contributions, let $\widetilde p_i$ be any normalized nonnegative approximation to $p_{W_i}$. In the temporal construction of the main text, $\widetilde p_i=\widetilde p_{i,h}$ is the window marginal obtained from the final $h$ noisy layers. The following bound also applies to other approximations of the window marginals.
For a retained string $b$ and next bit $x$, define the conditional probability
\[
     \widehat k_i(x\mid b)=
     \frac{\widetilde p_i(b,x)}{\widetilde p_{i,B_i}(b)},
     \qquad
     \widetilde p_{i,B_i}(b)=\sum_{x=0}^1\widetilde p_i(b,x).
\]
If the denominator vanishes, set $\widehat k_i(0\mid b)=\widehat k_i(1\mid b)=1/2$, and use the same convention for exact conditionals on zero-mass events. Successive sampling gives $\widehat q_r(x)=\prod_i\widehat k_i(x_{v_i}\mid x_{B_i})$. Here the circuit label is suppressed; when $\widetilde p_i=\widetilde p_{i,h}$, this is exactly the main-text sampler $\widehat q_r=q_{{\mathcal C},r,h}$.

\begin{mklemma}[Spatial-window and marginal error]
\label{hd:error-lemma}
Let
\[
     e_i(r):=\mathbb E_{x_{H_i}\sim p_{H_i}}
     \TV\!\left(p(\cdot\mid x_{H_i}),p(\cdot\mid x_{B_i})\right)
\]
be the mean change in the next-bit conditional caused by discarding $C_i$. Then
\[
     \TV(p,\widehat q_r)
     \le\underbrace{\sum_i e_i(r)}_{\text{spatial truncation}}
           +\underbrace{2\sum_i\TV(p_{W_i},\widetilde p_i)}_{\text{window-marginal approximation}}
     \le B_{\rm sp}(r)+2\sum_i\TV(p_{W_i},\widetilde p_i),
\]
where $B_{\rm sp}(r)$ is the sum of square-root CMI terms defined in Eq.~\eqref{eq:em-spatial-error}. For $\widetilde p_i=\widetilde p_{i,h}$, the second term bounds the temporal truncation error. If $C_i=\varnothing$, then $e_i(r)=0$.

On a chain sampled from left to right with the preceding $w$ sites retained ($r=w$), the spatial terms also satisfy
\[
     e_i(w)\le\sum_{1\le j<i-w}\Delta_{j,i},\qquad
     \Delta_{j,i}:=\TV\!\left(p_{X_jBX_i},p_Bp_{X_j\mid B}p_{X_i\mid B}\right),
     \quad B=X_{j+1:i-1}.
\]
\end{mklemma}
\paragraph{Proof.}
Let $p_i(\cdot\mid h)$ be the exact full-history conditional at step $i$. For any normalized sequential kernels $\widehat k_i$, the product telescoping identity can be ordered so that every differing factor has the exact prefix before it and approximate kernels after it:
\[
    p(x)-\widehat q_r(x)=\sum_{i=1}^n
    \left[\prod_{j<i}p_j\right](p_i-\widehat k_i)
    \left[\prod_{j>i}\widehat k_j\right].
\]
Every factor is evaluated on the corresponding components of the same output string $x$. Take absolute values, apply the triangle inequality, and sum the future bits in reverse sampling order. Each approximate kernel sums to one, so the entire suffix disappears. The exact prefix product equals $p_{H_i}(h)$. Including the factor $1/2$ in TV gives
\[
    \TV(p,\widehat q_r)\le
    \sum_i\E_{h\sim p_{H_i}}
    \TV\bigl(p_i(\cdot\mid h),\widehat k_i(\cdot\mid h_{B_i})\bigr).
\]
Insert the exact window conditional $k_i=p(X_{v_i}\mid X_{B_i})$ and apply the triangle inequality to each summand. The first contribution is $e_i(r)$, and expanding TV gives
\[
 e_i(r)=\TV\bigl(p_{v_iB_iC_i},p_{B_iC_i}p_{v_i\mid B_i}\bigr)
 \le\sqrt{I_p(X_{v_i}:X_{C_i}\mid X_{B_i})/2}.
\]
The last step is Pinsker's inequality, since the KL divergence of these two distributions is the displayed CMI. The other discrepancy depends on $h$ only through $b=h_{B_i}$, so its true-history average is $\sum_b p_{B_i}(b)\TV(k_i(\cdot\mid b),\widehat k_i(\cdot\mid b))$. We bound it using
\begin{equation}
    \sum_b p_B(b)\TV\bigl(p(\cdot\mid b),t(\cdot\mid b)\bigr)
    \le2\TV(p_{BX},t_{BX})
    \label{hd:conditional-stability}
\end{equation}
for any two joint probability distributions. To prove this inequality, write $p_{BX}(b,x)=p_B(b)p(x\mid b)$ and $t_{BX}(b,x)=t_B(b)t(x\mid b)$, including zero-mass rows under the above convention. Then
\[
\begin{aligned}
    \sum_b p_B(b)\TV\bigl(p(\cdot\mid b),t(\cdot\mid b)\bigr)
    &=\frac12\sum_{b,x}|p_{BX}(b,x)-p_B(b)t(x\mid b)|\\
    &\le\frac12\sum_{b,x}|p_{BX}(b,x)-t_{BX}(b,x)|
    +\frac12\sum_{b,x}|t_B(b)-p_B(b)|t(x\mid b)\\
    &=\TV(p_{BX},t_{BX})+\TV(p_B,t_B)
    \le2\TV(p_{BX},t_{BX}).
\end{aligned}
\]
The last inequality uses contraction of TV under marginalization, obtained by summing $|\sum_x[p_{BX}(b,x)-t_{BX}(b,x)]| \le\sum_x|p_{BX}(b,x)-t_{BX}(b,x)|$ over $b$. If $t_B(b)=0$, then $t_{BX}(b,x)=0$ for both $x$, so every equality above remains valid for the chosen normalized kernel. Applying this estimate with $t=\widetilde p_i$ gives the first error bound; Pinsker's inequality bounds $\sum_i e_i(r)$ by $B_{\rm sp}(r)$.

For the chain specialization, remove discarded conditioning sites in the order $j=1,\ldots,i-w-1$. The triangle inequality gives
\[
 e_i(w)\le\sum_{1\le j<i-w}\mathbb E_{x_{j:i-1}\sim p}
 \TV\!\left(p(\cdot\mid x_{j:i-1}),p(\cdot\mid x_{j+1:i-1})\right)
 =\sum_{1\le j<i-w}\Delta_{j,i}.
\]
For each $j$, put $b=x_{j+1:i-1}$. The equality follows by expanding the conditional TV and averaging over $(x_j,b)$:
\[
\begin{aligned}
     \mathbb E_{x_j,b\sim p}\TV\!\left(p(\cdot\mid x_j,b),p(\cdot\mid b)\right)
     &=\frac12\sum_{x_j,b,x_i}p(x_j,b)
           |p(x_i\mid x_j,b)-p(x_i\mid b)|\\
     &=\frac12\sum_b p_B(b)\sum_{x_j,x_i}
           |p(x_j,x_i\mid b)-p(x_j\mid b)p(x_i\mid b)|
     =\Delta_{j,i}.
\end{aligned}
\]
For $i\le w+1$, the full history is retained and the sum is empty.\hfill$\square$

\subsubsection{A global KL bound for spatial truncation}
\label{hd:global-kl}
For the reference distribution $q_r$, defined using exact window conditionals, we can sharpen the spatial-truncation bound in Lemma~\ref{hd:error-lemma}. We use $q_r$ only for comparison; the sampler $\widehat q_r$ uses approximate marginals, whose contribution is treated below. Put $I_i=I_p(X_{v_i}:X_{C_i}\mid X_{B_i})$. On the support of $p$, all full-history and retained-history conditionals below are positive. Taking the logarithm of their product ratio and averaging under $p$ gives
\begin{equation}
         D_{\rm KL}(p\Vert q_r)
         =\sum_x p(x)\sum_i
           \log\frac{p(x_{v_i}\mid x_{H_i})}
                         {p(x_{v_i}\mid x_{B_i})}
         =\sum_i\sum_{a,b,c}p_{v_iB_iC_i}(a,b,c)
           \log\frac{p(a\mid b,c)}{p(a\mid b)}
         =\sum_i I_i.
     \label{hd:kl-chain}
\end{equation}
Applying Pinsker to the full distributions, rather than separately at each step, yields
\begin{equation}
     \TV(p,q_r)\le B_{\rm KL}:=\sqrt{\frac12\sum_i I_i}
     \le\sum_i\sqrt{I_i/2}=B_{\rm sp}(r).
     \label{hd:global-pinsker}
\end{equation}
The last inequality follows by squaring the nonnegative right-hand sum. The triangle inequality then separates the spatial-truncation error from the additional marginal-approximation error of $\widehat q_r$:
\begin{equation}
     \TV(p,\widehat q_r)\le B_{\rm KL}+\TV(q_r,\widehat q_r).
     \label{hd:kl-triangle}
\end{equation}
This is useful for the enumerated numerical diagnostics, where the second TV distance is directly available.

To express that second term through local kernels, telescoping with $q_r$ as the prefix distribution gives
\begin{equation}
    \TV(p,\widehat q_r)
    \le B_{\rm KL}+\sum_i\sum_b q_{r,B_i}(b)
           \TV(k_i(\cdot\mid b),\widehat k_i(\cdot\mid b))
    \le B_{\rm KL}+2\sum_i
           \TV\bigl(q_{r,B_i}k_i,\widetilde p_i\bigr).
    \label{hd:kl-weighted-marginals}
\end{equation}
The last step is Eq.~\eqref{hd:conditional-stability} applied to the joint distribution $q_{r,B_i}(b)k_i(x\mid b)$. These weights are the retained-history marginals of $q_r$, whereas Lemma~\ref{hd:error-lemma} uses those of $p$.

On a chain sampled left to right with the preceding $r$ sites retained, $q_{r,B_i}=p_{B_i}$. Indeed, the initial block uses the full chain rule; if a retained block has its exact marginal, multiplying by the exact next-site conditional gives the exact enlarged block, and marginalizing its oldest site gives the next retained block. Induction proves the claim. In this case Eq.~\eqref{hd:kl-weighted-marginals} reduces to
\begin{equation}
    \TV(p,\widehat q_r)\le B_{\rm KL}
           +2\sum_i\TV(p_{W_i},\widetilde p_i).
    \label{hd:kl-line}
\end{equation}
For general spatial windows, $q_{r,B_i}$ need not equal $p_{B_i}$, so the sharper bound retains the weights in Eq.~\eqref{hd:kl-weighted-marginals}. Lemma~\ref{hd:error-lemma}, by contrast, applies in any dimension directly in terms of the errors $\TV(p_{W_i},\widetilde p_i)$.

\subsection{Temporal forgetting and proof of the sampling theorem}
\label{det:section}

We prove main-text Theorem~1 using the arbitrary-gate model and spatial windows of Sec.~\ref{hd:section}. Fix $\Delta=6$ and a reference state with $a_\tau>0$ and $0<\theta<1$. The constants $G_\Delta,C_\Delta$ are those of Eq.~\eqref{rst:constants}; Theorem~\ref{rst:cmi} supplies the spatial CMI bound. Window marginals will be computed by exact simulation of short backward light cones.

\subsubsection{A deterministic temporal forgetting bound}

\paragraph{Sensitivity of backward-evolved observables.}
Temporal forgetting means that after propagating backward through $h$ noisy layers in the Heisenberg picture, any observable $O$ supported on the window $W$ approaches a multiple of the identity, losing sensitivity to the distant initial state. To quantify how much $O$ still depends nontrivially on site $i$, we introduce the single-site averaging map $\Pi_i$ (which replaces site $i$ with the maximally mixed state) and its complement $Q_i$:
\[
     \Pi_i(O)=\frac{I_i}{2}\otimes\operatorname{Tr}_i O,
     \qquad Q_i=\operatorname{id}-\Pi_i,
     \qquad \mathcal V(O)=\sum_{i=1}^n\|Q_iO\|_\infty.
\]
Here $\|Q_iO\|_\infty$ measures the local oscillation (sensitivity) of $O$ at site $i$, and $\mathcal V(O)$ bounds the total sensitivity across all sites. The adjoint reset returns an operator of the form $I_i\otimes B$, so $Q_i\mathcal R_{\tau,i}^\dagger=0$. Since $\mathcal E^\dagger(I)=0$, only the residual transmits sensitivity to the earlier input: $Q_i\mathcal N_i^\dagger=Q_i\mathcal E_i^\dagger Q_i$. A gate can spread that sensitivity over at most $k$ sites. When $\kappa=4k\eta_\tau<1$, the bound on $\mathcal V$ therefore decays as $\kappa^h$ over $h$ layers.

\begin{mklemma}[Temporal forgetting for arbitrary local gates]
\label{det:temporal}
More generally, suppose each gate acts on at most $k$ sites and gates within a layer are disjoint. Set $\kappa=4k\eta_\tau$. For any segment $\Phi_h$ consisting of $h$ noisy layers, any input states $\rho,\sigma$ (possibly entangled), and any output set $W$,
\begin{equation}
     \left\|\operatorname{Tr}_{W^c}
           [\Phi_h(\rho)-\Phi_h(\sigma)]\right\|_1
     \le 4|W|\kappa^h.
     \label{det:trace-forgetting}
\end{equation}
Consequently their measured joint marginals obey
\begin{equation}
     \operatorname{TV}(p_W,\widetilde p_W)\le2|W|\kappa^h.
     \label{det:marginal-forgetting}
\end{equation}
In particular, $\kappa<1$ gives exponential loss of dependence on the earlier input, uniformly over the gates and the total circuit size.
\end{mklemma}

\paragraph{Proof.}
First consider the adjoint of a single-site noise map, with all other sites retained as spectators. The adjoint reset map has output equal to the identity on site $i$, so $Q_i\mathcal R_{\tau,i}^\dagger=0$. Since $\mathcal E^\dagger(I)=0$, also $\mathcal E_i^\dagger\Pi_i=0$. Hence
\begin{equation}
    Q_i\mathcal N_i^\dagger
      =Q_i\mathcal E_i^\dagger Q_i,
    \qquad
    \|Q_i\mathcal N_i^\dagger(O)\|_\infty
      \le2\eta_\tau\|Q_iO\|_\infty.
    \label{det:noise-step}
\end{equation}
Here we used duality of the diamond norm and the completely bounded operator norm, which gives $\|\mathcal E_i^\dagger\|_{\infty\to\infty}\le\eta_\tau$ even with all the spectator qubits. Noise adjoints on other sites commute with $Q_i$ and contract the operator norm, because they are unital CP maps. Summing over $i$ gives
\begin{equation}
     \mathcal V((\mathcal N^\dagger)^{\otimes n}(O))
     \le2\eta_\tau\mathcal V(O).
     \label{det:noise-V}
\end{equation}

For a gate $U_B$ on a block $B$, put $\Pi_B=\prod_{j\in B}\Pi_j$. The operator $\Pi_BO$ is the identity on $B$ and commutes with $U_B$. For $i\in B$, telescoping the commuting contractions $\Pi_j$ yields
\begin{equation}
     \|Q_i(U_B^\dagger O U_B)\|_\infty
     \le2\|O-\Pi_BO\|_\infty
     \le2\sum_{j\in B}\|Q_jO\|_\infty.
     \label{det:gate-step}
\end{equation}
For $i\notin B$, $\|Q_i(U_B^\dagger O U_B)\|_\infty =\|Q_iO\|_\infty$. Summing over a partition into disjoint gate blocks of size at most $k$ therefore proves $\mathcal V(U_t^\dagger O U_t)\le2k\mathcal V(O)$. Together with Eq.~\eqref{det:noise-V}, in the physical layer ordering,
\begin{equation}
     \mathcal V(\mathcal L_t^\dagger(O))
     =\mathcal V(U_t^\dagger(\mathcal N^\dagger)^{\otimes n}(O)U_t)
     \le\kappa\mathcal V(O).
     \label{det:layer-V}
\end{equation}
Iteration gives $\mathcal V(\Phi_h^\dagger(O))\le\kappa^h\mathcal V(O)$.

A second telescoping identity gives
\[
     \left\|O-\frac{\operatorname{Tr}O}{2^n}I\right\|_\infty
     \le\sum_i\|Q_iO\|_\infty=\mathcal V(O).
\]
Since $\operatorname{Tr}(\rho-\sigma)=0$ and $\|\rho-\sigma\|_1\le2$, it follows that $|\operatorname{Tr}[(\rho-\sigma)O]|\le2\mathcal V(O)$. If $O$ is supported on $W$ and $\|O\|_\infty\le1$, then $\mathcal V(O)\le2|W|$. Thus
\[
     |\operatorname{Tr}[(\rho-\sigma)\Phi_h^\dagger(O)]|
     \le4|W|\kappa^h.
\]
Taking the supremum over Hermitian $W$-supported observables of norm at most one proves Eq.~\eqref{det:trace-forgetting}. Measurement contracts trace distance and $\operatorname{TV}=\frac12\|p-q\|_1$, giving Eq.~\eqref{det:marginal-forgetting}.
\hfill$\square$

\paragraph{Temporal contraction in the strong-reset regime.}
For one- and two-qubit gates, $k=2$ and $\kappa=8\eta_\tau$. Since $a_\tau\le1/2$ and $G_6=14e(1+5e)>8$, the reset criterion gives
\begin{equation}
     0<\kappa=8\eta_\tau<\frac{16a_\tau}{G_6}\le\frac8{G_6}<1.
     \label{det:automatic-threshold}
\end{equation}
Thus the same strong-reset condition supplies both spatial CMI decay and temporal forgetting. The proof uses only $\mathcal N-\mathcal R_\tau$; $\tau$ need not be stationary.

\subsubsection{Algorithm, accuracy, and total time cost}
\label{sm:algorithm-cost}

Specialize $\widetilde p_i$ in Lemma~\ref{hd:error-lemma} to the truncated-circuit marginal $\widetilde p_{i,h}$ defined in the main text. Conditional normalization, with the zero-row convention of Sec.~\ref{hd:conditional-kernels}, gives the implemented sampler $q_{{\mathcal C},r,h}$. The lemma then bounds its error by $B_{\rm sp}(r)+2\sum_i\TV(p_{{\mathcal C},W_i},\widetilde p_{i,h})$. We next choose the cutoffs and account for the cost of computing these marginals.

\renewcommand{\theHrestatedtheorem}{det.\arabic{restatedtheorem}}
\setcounter{restatedtheorem}{0}
\begin{restatedtheorem}[Classical sampling for arbitrary local circuits; restated]
\label{det:sampling}
\label{hd:strongthm}
Fix $D$, $\mathcal N$, and $\tau$ satisfying $0<\theta<1$ with $\Delta=6$. In the circuit model above, for every supplied circuit of any depth $T\ge0$ and every $0<\varepsilon<1$, there is a classical sampler with output law $q_{{\mathcal C},r,h}$ satisfying $\operatorname{TV}(p_{\mathcal C},q_{{\mathcal C},r,h})\le\varepsilon$ for suitable cutoffs $r,h$. The total time cost, including all marginals and one output sample, is $\exp[O_{\mathcal N,\tau,D}((\log R_0)^D)]$, where $R_0=(n+T+2)/\varepsilon$, as in main-text Theorem~1. Table construction is deterministic; generating the sample uses ordinary classical sampling randomness.
\end{restatedtheorem}

\paragraph{Proof.}
For $T=0$, sample the product input directly. For $T\ge1$, use the cutoffs of Sec.~\ref{sm:proof-outline}. Set $b_\theta=\max\{1,\sqrt{C_\Delta/[2(1-\theta)]}\}$ and $r=\lceil2\log(2nb_\theta/\varepsilon)/\log(1/\theta)\rceil$. For each nonempty $C_i$, Sec.~\ref{hd:geometry} gives separation at least $r+1$. Applying Theorem~\ref{rst:cmi} with the singleton endpoint $\{v_i\}$ gives $B_{\rm sp}(r)\le nb_\theta\theta^{r/2}\le\varepsilon/2$.

With $s=\max_i|W_i|$ and $\kappa=8\eta_\tau$, take $h_0=\lceil\log(8ns/\varepsilon)/\log(1/\kappa)\rceil$ and $h=\min\{T,h_0\}$. If $h<T$, replace the actual state at time $T-h$ by the product state $\tau^{\otimes n}$ and keep precisely the original last $h$ noisy layers. Let $\widetilde p_{i,h}$ be the exact $W_i$ marginal of this modified circuit. Lemma~\ref{det:temporal} gives $\TV(p_{W_i},\widetilde p_{i,h})\le2|W_i|\kappa^{h_0}\le\varepsilon/(4n)$, uniformly over the possibly entangled earlier state. If $h=T$, the actual product input is retained and the error is zero. This controls the complete joint marginal at once.

To compute $\widetilde p_{i,h}$, simulate the last $h$ layers on the backward light cone of $W_i$. Its spatial support is contained in the lattice ball of radius $r+h$ about $v_i$ and has at most
\begin{equation}
     V=\min\{n,[2(r+h)+1]^D\}
     \label{det:cone-volume}
\end{equation}
qubits. One can simulate the entire containing ball, omitting gates crossing its outer boundary. This gives the exact $W_i$ marginal of the modified circuit: in the Heisenberg picture its support grows by at most one lattice step per gate layer, and noise adjoints cannot expand support because $\mathcal N^\dagger(I)=I$. An omitted gate therefore cannot enter the $h$-layer backward cone. The chosen initial state is a product, so its restriction to that ball is known exactly. No assumption about the state on an artificial spatial boundary is made for the original circuit; replacement of the earlier state has already been controlled by Lemma~\ref{det:temporal}.

Dense density-matrix evolution on these at most $V$ qubits computes the entire table at once. Every table is nonnegative and normalized under exact calculation, since it comes from a physical CPTP circuit. Conditional normalization gives the main-text sampler $q_{{\mathcal C},r,h}$. Combining the spatial and temporal budgets with Lemma~\ref{hd:error-lemma} gives $\TV(p_{\mathcal C},q_{{\mathcal C},r,h})\le\varepsilon/2+2n\,\varepsilon/(4n)=\varepsilon$.

For completeness, local one- and two-site channel updates of a dense $V$-qubit density matrix take $O(4^V)$ time per update. There are $O(V)$ updates per layer and $h$ layers per marginal. Initialization and reduction to the marginal cost $O(V4^V)$ or less. Reading the circuit and constructing geometric windows by a simple pairwise procedure contribute $O(nT+n^2D)$. Constructing all conditional tables costs $O(n2^s)$, and drawing a string costs $O(ns)$ after preprocessing. Thus a sufficient total upper bound is
\begin{equation}
     O\!\left(nT+n^2D+n(h+1)V4^V+n2^s+ns\right).
     \label{det:explicit-cost}
\end{equation}
For fixed noise and fixed $D$, the chosen cutoffs give $r,h=O(\log R_0)$ and $s,V=O((\log R_0)^D)$. Substitution into Eq.~\eqref{det:explicit-cost} proves the stated time cost. The number of stored real entries is $O(4^V+n2^s)$, apart from the input circuit and geometric data.
\hfill$\square$

The case $T=0$ is sampled directly from the product input. If $\eta_\tau=0$ and $T\ge1$, the final noise layer outputs $\tau^{\otimes n}$ exactly, and direct product sampling suffices. These cases require no logarithms of zero.

\label{det:proof-end}

\clearpage
\section{Numerical tests on fixed non-Haar circuits}
\label{sec:nonhaar-numerics}
\subsection{Implementation of the spatial--temporal window sampler}
\label{sec:numerics-implementation}

We use two fixed sets of gate angles for each of three circuit families (periodic Ising, inhomogeneous CNOT, and exchange), together with a benchmark built entirely from single-qubit gates. Across these seven gate rules, we test 140 combinations of circuit parameters, noise strength, and geometry, for a total of 6524 distinct $(\mathcal{C},r,h)$ settings.

We implement the main-text sampler $q_{{\mathcal C},r,h}$ with the spatial windows of Sec.~\ref{hd:geometry}, sampling from left to right on chains and in row-major order on the $2\times4$ lattice. For $h<T$, we initialize the retained layers in $\tau^{\otimes n}$, with $\tau=\mathcal N(I/2)$. At full depth ($h=T$), we use the circuit input $|0\rangle^{\otimes n}$. We compute the joint marginal on each window $W_i$ by contracting its backward causal cone in floating-point arithmetic, retaining the full bond dimensions and tracing out unobserved outputs. We vary the window radius $r$ and the number of retained layers $h$ to measure how spatial and temporal truncation affect the sampling error.

For each retained depth, the implementation builds all windows at the largest requested radius. Smaller-radius joint tables are obtained by marginalization of those same tables. The normalized binary conditional tables then define $q_{{\mathcal C},r,h}$.

\subsection{Circuits and noise}
\label{sec:numerics-circuits}
All circuits start in $|0\rangle^{\otimes n}$ and end with computational-basis measurements. A layer consists of disjoint nearest-neighbor gates, followed by noise on every site, including idle sites. In one dimension the matchings alternate even and odd bonds. In two dimensions they cycle through horizontal even, horizontal odd, vertical even, and vertical odd bonds. We index layers $t$ and sites $j$ from zero, with sites numbered left to right on a chain and in row-major order on a lattice. Matrix products act from right to left. Write $R_a(\xi)=\exp(-i\xi\sigma_a/2)$.

We consider four circuit families. For the three interacting families, $v$ labels a fixed choice of angles. The rotation angles $\alpha$ and $\beta$ are specific to each family, and $\vartheta_v$ sets the strength of the Ising or exchange gate. Section~\ref{sec:numerics-coverage} gives the values used in the tests.

\noindent\textbf{Periodic Ising.} Repeating local rotations and conditional $ZZ$ phases allows correlations to build up across successive matchings. This circuit tests the spatial and temporal cutoffs under a regular entangling drive. Let
\begin{align}
     A_v&=R_x(\alpha_v),\\
     B_v&=R_z(\beta_v)A_v.
\end{align}
The two-site gate is $e^{-i\vartheta_v Z\otimes Z}(B_v\otimes A_v)$, and the idle-site gate is $B_v$.

\noindent\textbf{Inhomogeneous CNOT.} Site-dependent rotations and controlled flips give a test of spatial truncation when the correlations can vary across the lattice. A gate block beginning at site $j$ in layer $t$ uses
\begin{align}
     A_{jv}&=R_y(\alpha_{jv}),\\
     B_{jtv}&=R_z(\beta_{tv})A_{jv}.
\end{align}
The two-site gate is $\mathrm{CNOT}(A_{jv}\otimes B_{jtv})$, with the first site as control. On an idle site $j$, apply $B_{jtv}$.

\noindent\textbf{Exchange transport.} The exchange gate mixes $|01\rangle$ and $|10\rangle$, so successive matchings can move a local excitation across sites. This circuit tests truncation in the presence of transport. Define
\begin{align}
     A_v&=R_y(\alpha_v),\\
     B_{tv}&=R_z(\beta_t)A_v,\\
     E_v&=\exp[-i\vartheta_v(X\otimes X+Y\otimes Y)/2].
\end{align}
The two-site gate is $E_v(A_v\otimes B_{tv})$, and the idle-site gate is $B_{tv}$.

\noindent\textbf{Benchmark circuit.} Single-qubit gates and local noise keep the output in product form, so the spatial error vanishes. The single-site states can still depend on the early layers, which lets the benchmark isolate temporal truncation error. Apply $R_z(\beta)R_y(\alpha_t)$ independently at each site.

The noise is amplitude damping of strength $\gamma$ about an axis rotated by $\phi$ from the measurement axis around $y$. Its Kraus operators are
\begin{equation}
     K_0=R_y(\phi)\begin{pmatrix}1&0\\0&\sqrt{1-\gamma}\end{pmatrix}R_y(\phi)^\dagger,
     \quad
     K_1=R_y(\phi)\begin{pmatrix}0&\sqrt\gamma\\0&0\end{pmatrix}R_y(\phi)^\dagger.
\end{equation}

\subsection{Parameter coverage and data selection}
\label{sec:numerics-coverage}

\paragraph{Gate angles and noise settings.}
We use $v=0,1$ for each interacting family and one gate rule for the benchmark circuit. The single-site angles in Sec.~\ref{sec:numerics-circuits}, in units of $\pi$, are
\begin{center}
\begin{tabular}{@{}lll@{}}
\toprule
Circuit family & $\alpha/\pi$ & $\beta/\pi$\\
\midrule
Periodic Ising & $0.37+0.06v$ & $0.19+0.03v$\\
Inhomogeneous CNOT & $0.21+0.11\sin[(j+1)\sqrt2+v]$ & $0.27+0.05(t\bmod2)+0.02v$\\
Exchange transport & $0.29+0.05v$ & $0.17+0.02(t\bmod2)$\\
Benchmark circuit & $0.23+0.04(t\bmod2)$ & $0.31$\\
\bottomrule
\end{tabular}
\end{center}
For the Ising and exchange gates, $\vartheta_v=\pi(0.25+0.07v)$.

For $\phi=\pi/3$ and $\Delta=6$, the strong-reset parameter is given by
\begin{equation}
     \eta=\sqrt{1-\gamma}+\frac{1-\gamma}{2},\qquad
     a_\tau=\frac{1-\gamma/2}{2},\qquad
     \theta=555.2898725\,\eta/(2a_\tau).
\end{equation}
At $\gamma=0.1,0.3,0.6,0.9$, we obtain $\theta\simeq817.55,775.22,660.36,369.75$, respectively. All four noise strengths lie outside the sufficient regime $\theta<1$.

\paragraph{Scan settings.}
For each of the seven rules, both an eight-qubit chain and a $2\times4$ lattice are simulated at $T=32$ and the four displayed noise strengths. The chain uses $r\in\{0,1,2,3,4,6,7\}$ and the lattice uses $r\in\{0,1,2,3,4\}$. The retained depths for both geometries are $h\in\{0,1,2,4,6,8,10,12,16,32\}$. These 56 configurations give 3360 exact-enumeration settings. Thirty-qubit chains at $T=8$ cover the same four strengths with $h\in\{0,2,4,6,8\}$ and $r\in\{0,1,2,3,4,6\}$; $h=8$ additionally includes $r=8$ (28 configurations, 868 settings). The $T=32$ chains cover the same four strengths, with $h\in\{0,2,4,6,8,10\}$ at $r\in\{0,1,2,3,4,6\}$ and $h=12$ at $r\in\{0,1,2,3,4\}$ (28 configurations, 1148 settings). Additional $T=16,64$ chains at $\gamma=0.3,0.6$ use the same cutoff grid (28 configurations, 1148 settings).

\begin{figure*}[p]
\centering
\includegraphics[width=\textwidth,height=0.84\textheight,keepaspectratio]{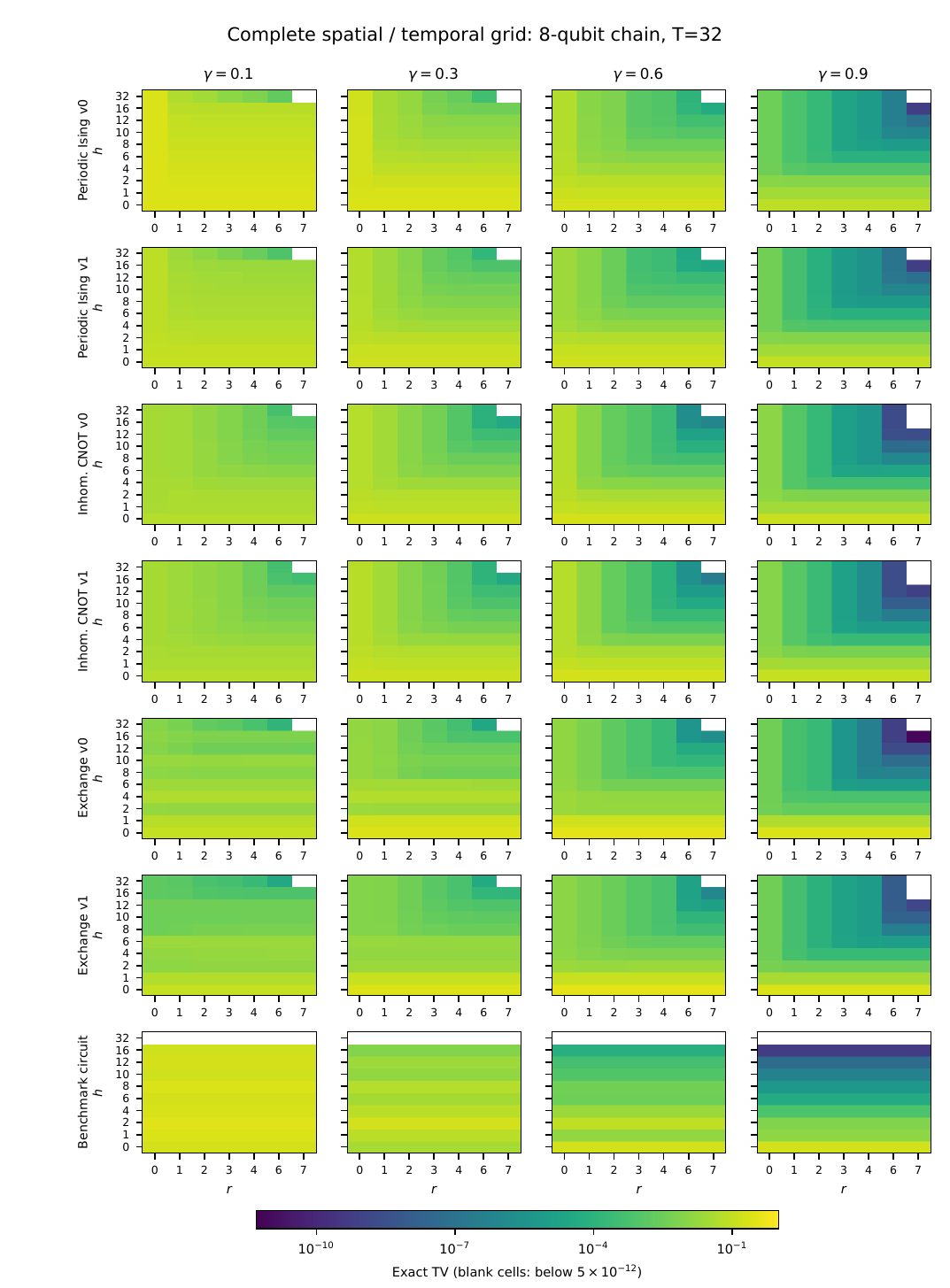}
\caption{Exact TV on the eight-qubit chain at $T=32$ across the $(r,h)$ grid. Rows are deterministic gate rules; columns are noise strengths $\gamma=0.1,0.3,0.6,0.9$. Plotting conventions are given in Sec.~\ref{sec:numerics-coverage}.}
\label{fig:Fig_S1_grid_1d}
\end{figure*}

\begin{figure*}[p]
\centering
\includegraphics[width=\textwidth,height=0.84\textheight,keepaspectratio]{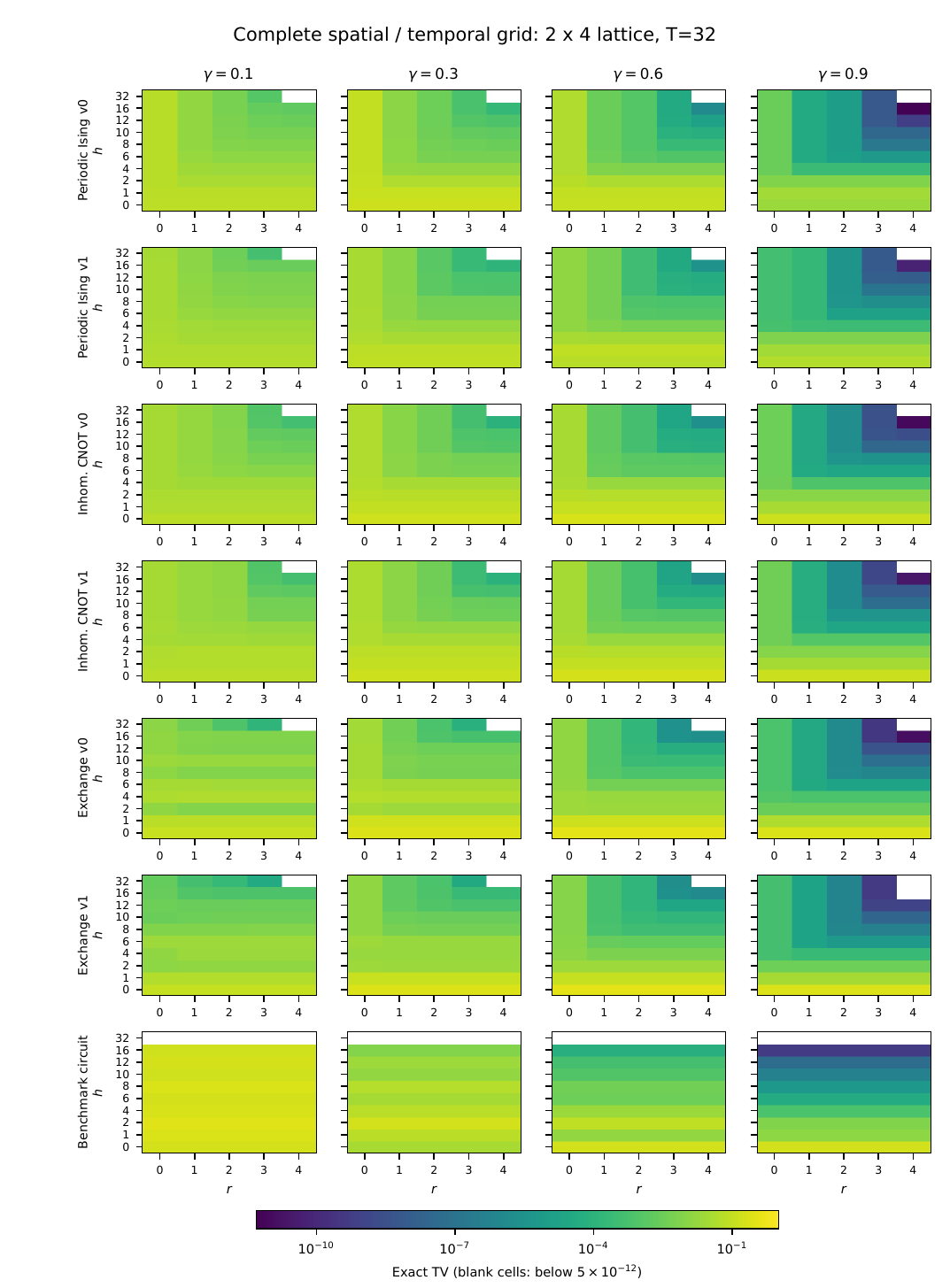}
\caption{Exact TV on the $2\times4$ lattice at $T=32$, with the same row and column layout as Fig.~\ref{fig:Fig_S1_grid_1d}.}
\label{fig:Fig_S1_grid_2d}
\end{figure*}

The main-text figure uses $\gamma=0.3$ and the $v=0$ angles for each interacting family. Figures~\ref{fig:Fig_S1_grid_1d} and~\ref{fig:Fig_S1_grid_2d} show the eight-qubit grids for all seven gate rules. On the $2\times4$ lattice, $r=4$ retains the full history, so $q_{{\mathcal C},4,T}=p_{\mathcal C}$ by the chain rule. The supplemental grid includes this endpoint, and the main-text spatial scan runs through $r=3$. Figures~\ref{fig:Fig_S2_bounds_1d_g1}--\ref{fig:Fig_S2_bounds_2d_g4} show the error bounds at all four noise strengths, including the global KL bound of Sec.~\ref{hd:global-kl}.

\paragraph{Plotting conventions.}
Within each heatmap, the rows and columns are equally spaced and labeled by the sampled values of $h$ and $r$. Values below $5\times10^{-12}$ appear as blank cells or gaps in the curves. The spatial errors for the product benchmark and the full-history, full-depth errors fall below this threshold. Error bars show one empirical standard error, as defined in Sec.~\ref{sec:numerics-errors}.

\subsection{Error evaluation and statistical interpretation}
\label{sec:numerics-errors}
\subsubsection{Exact small-system comparisons}
\label{sec:numerics-exact-small}
\begin{figure*}[p]
\centering
\includegraphics[width=\textwidth,height=0.42\textheight,keepaspectratio]{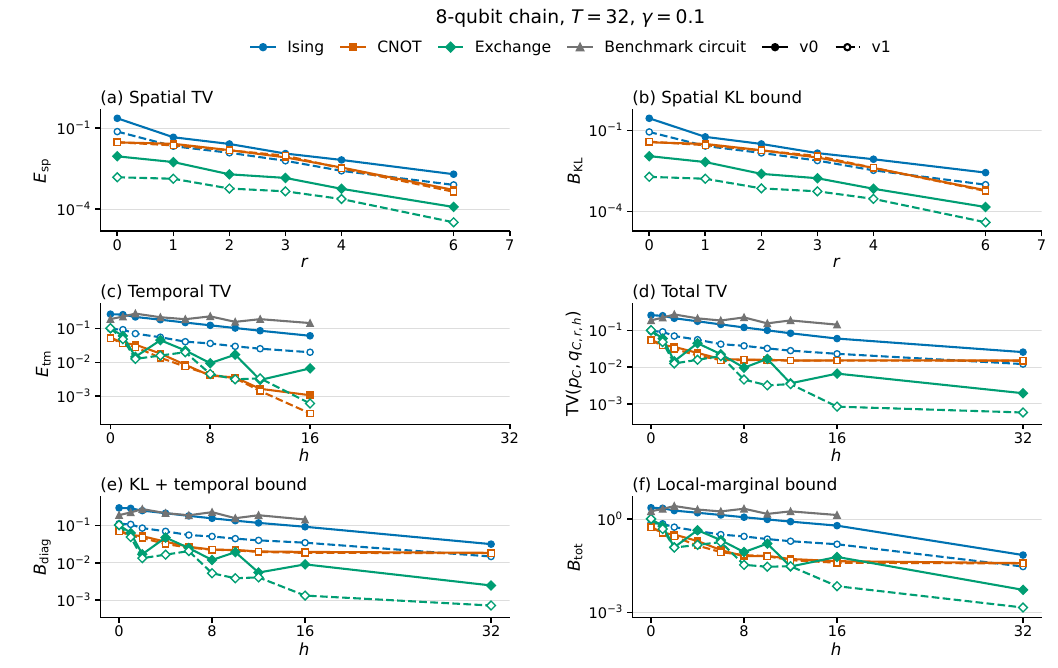}
\caption{Error decomposition for all seven gate rules on the eight-qubit chain at $T=32$ and $\gamma=0.1$. Quantities and panel definitions are given in Sec.~\ref{sec:numerics-exact-small}.}
\label{fig:Fig_S2_bounds_1d_g1}
\par\vspace{0.6em}
\includegraphics[width=\textwidth,height=0.42\textheight,keepaspectratio]{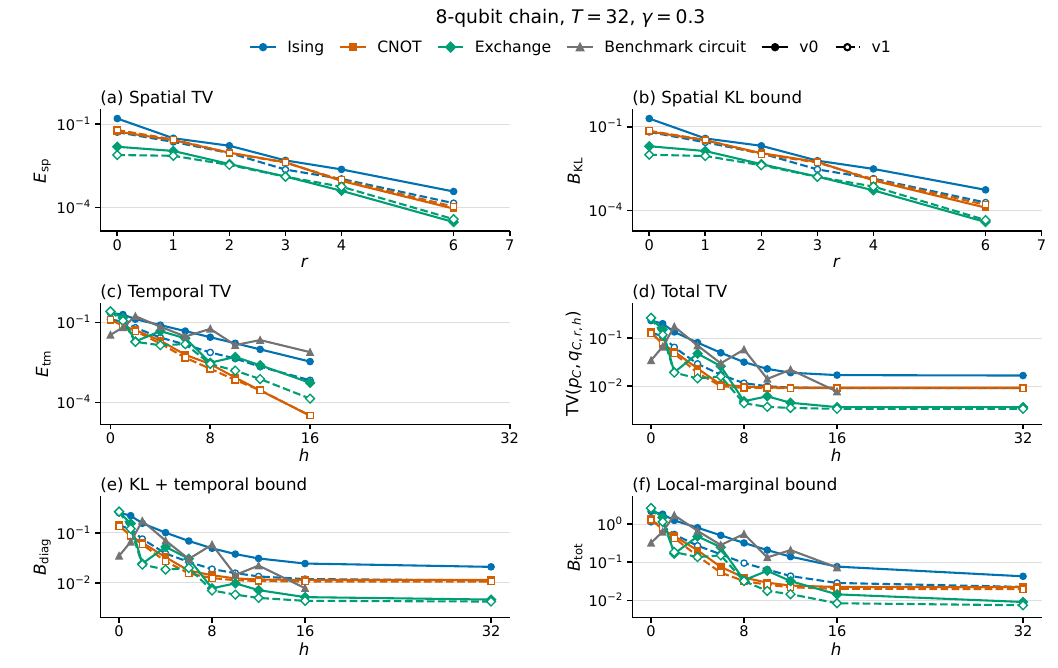}
\caption{Error decomposition for all seven gate rules on the eight-qubit chain at $T=32$ and $\gamma=0.3$.}
\label{fig:Fig_S2_bounds_1d_g2}
\end{figure*}

\begin{figure*}[p]
\centering
\includegraphics[width=\textwidth,height=0.42\textheight,keepaspectratio]{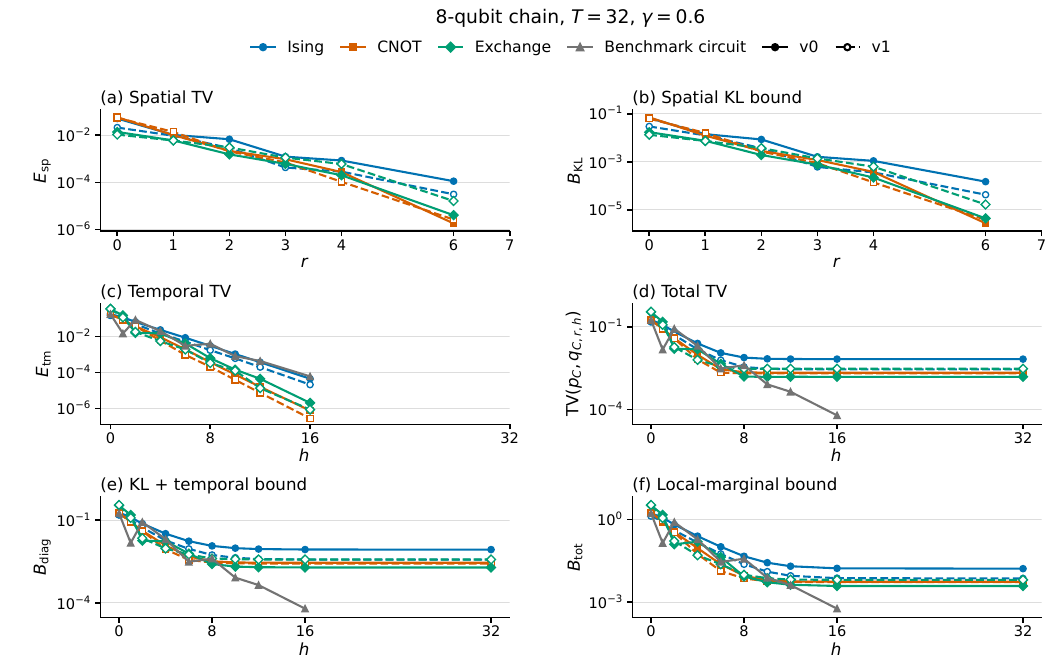}
\caption{Error decomposition for all seven gate rules on the eight-qubit chain at $T=32$ and $\gamma=0.6$.}
\label{fig:Fig_S2_bounds_1d_g3}
\par\vspace{0.6em}
\includegraphics[width=\textwidth,height=0.42\textheight,keepaspectratio]{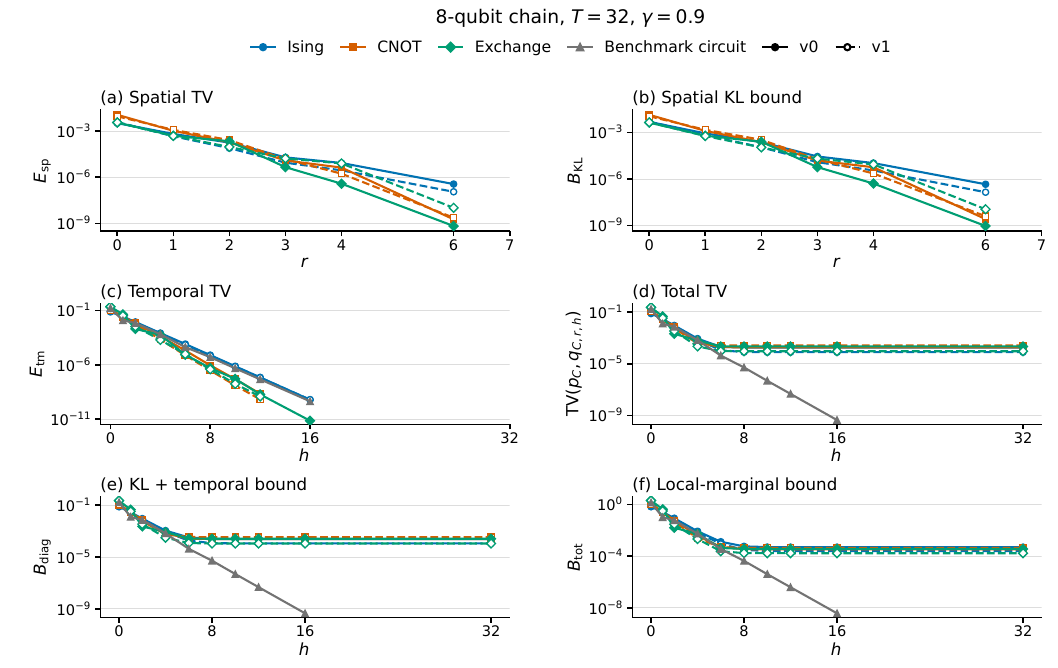}
\caption{Error decomposition for all seven gate rules on the eight-qubit chain at $T=32$ and $\gamma=0.9$.}
\label{fig:Fig_S2_bounds_1d_g4}
\end{figure*}

\begin{figure*}[p]
\centering
\includegraphics[width=\textwidth,height=0.42\textheight,keepaspectratio]{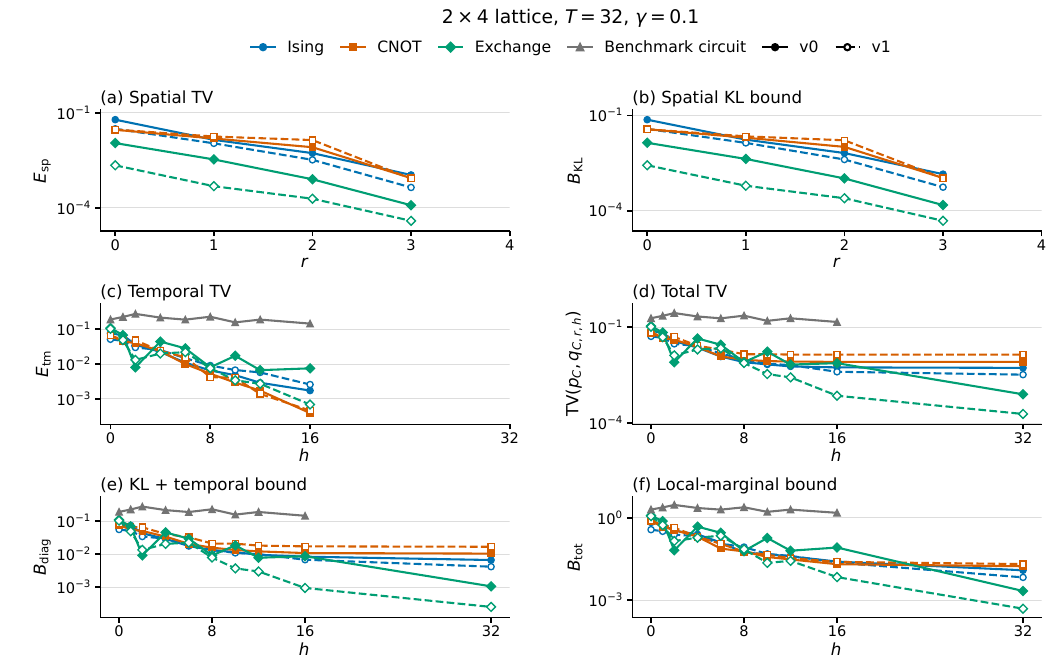}
\caption{Error decomposition for all seven gate rules on the $2\times4$ lattice at $T=32$ and $\gamma=0.1$.}
\label{fig:Fig_S2_bounds_2d_g1}
\par\vspace{0.6em}
\includegraphics[width=\textwidth,height=0.42\textheight,keepaspectratio]{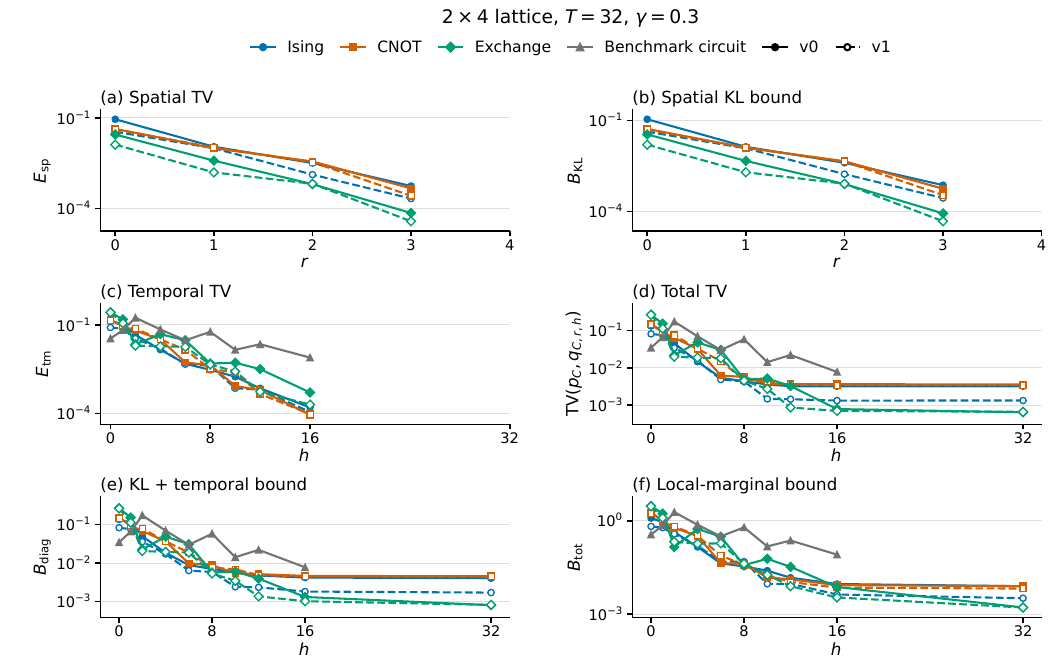}
\caption{Error decomposition for all seven gate rules on the $2\times4$ lattice at $T=32$ and $\gamma=0.3$.}
\label{fig:Fig_S2_bounds_2d_g2}
\end{figure*}

\begin{figure*}[p]
\centering
\includegraphics[width=\textwidth,height=0.42\textheight,keepaspectratio]{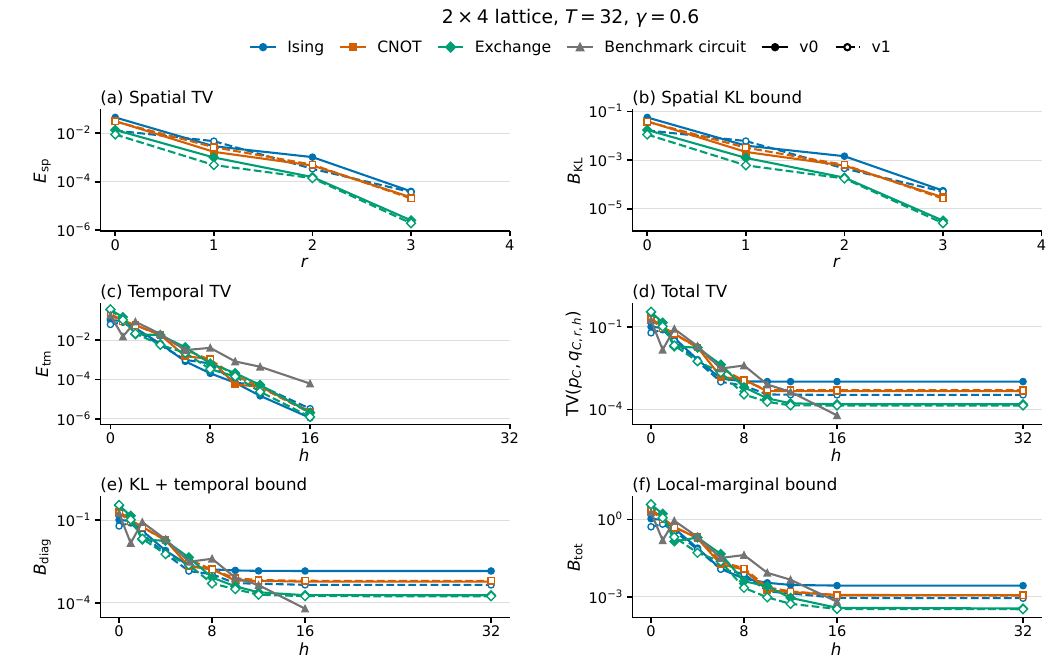}
\caption{Error decomposition for all seven gate rules on the $2\times4$ lattice at $T=32$ and $\gamma=0.6$.}
\label{fig:Fig_S2_bounds_2d_g3}
\par\vspace{0.6em}
\includegraphics[width=\textwidth,height=0.42\textheight,keepaspectratio]{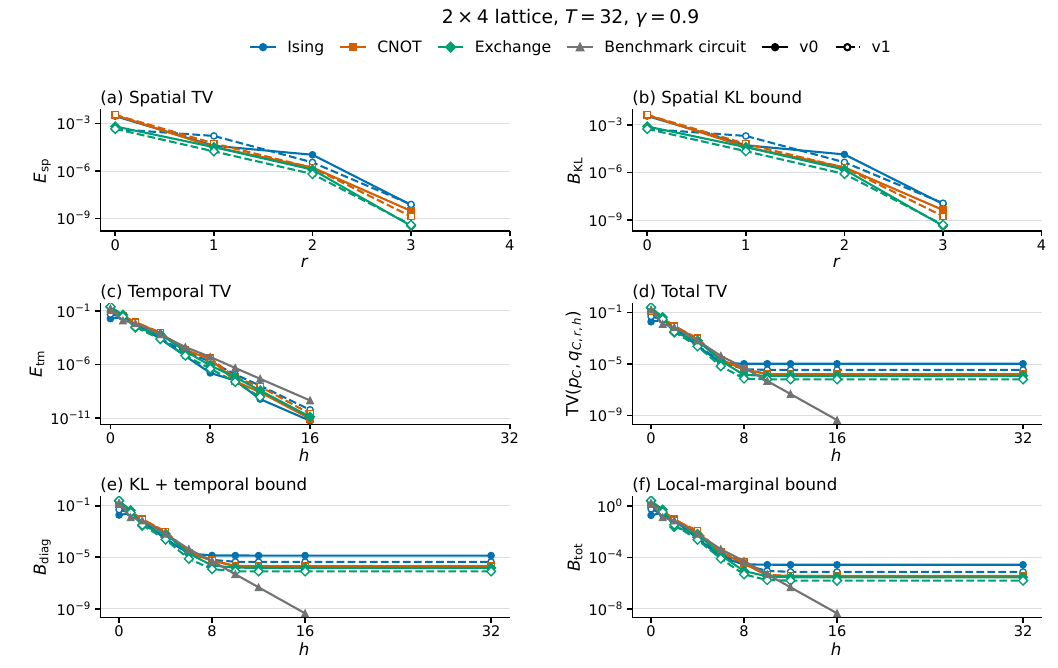}
\caption{Error decomposition for all seven gate rules on the $2\times4$ lattice at $T=32$ and $\gamma=0.9$.}
\label{fig:Fig_S2_bounds_2d_g4}
\end{figure*}

For $n=8$, full Kraus evolution gives $p_{\mathcal C}$. We enumerate all $2^8$ outputs to compute $\mathrm{TV}(p_{\mathcal C},q_{{\mathcal C},r,h})$. With $q_{{\mathcal C},r}=q_{{\mathcal C},r,T}$ and $e_i^{\rm marg}=\mathrm{TV}(p_{{\mathcal C},W_i},\widetilde p_{i,h})$, we suppress the cutoff arguments and evaluate
\begin{align}
     E_{\rm sp}&=\mathrm{TV}(p_{\mathcal C},q_{{\mathcal C},r}),\\
     E_{\rm tm}&=\mathrm{TV}(q_{{\mathcal C},r},q_{{\mathcal C},r,h}),\\
     B_{\rm sp}&=\sum_i\sqrt{I_i/2},\qquad
     B_{\rm tot}=B_{\rm sp}+2\sum_i e_i^{\rm marg},\\
     B_{\rm KL}&=\sqrt{\tfrac12\sum_i I_i},\qquad
     B_{\rm diag}=B_{\rm KL}+E_{\rm tm},
\end{align}
where $I_i=I_{p_{\mathcal C}}(X_{v_i}:X_{H_i\setminus B_i}\mid X_{B_i})$ uses natural logarithms. The checks are
\begin{equation}
     \mathrm{TV}(p_{\mathcal C},q_{{\mathcal C},r,h})\le E_{\rm sp}+E_{\rm tm},\qquad
     E_{\rm sp}\le B_{\rm KL}\le B_{\rm sp},\qquad
     \mathrm{TV}(p_{\mathcal C},q_{{\mathcal C},r,h})\le B_{\rm tot}.
\end{equation}
The triangle inequality and Eqs.~\eqref{hd:kl-chain}--\eqref{hd:kl-triangle} give $\mathrm{TV}(p_{\mathcal C},q_{{\mathcal C},r,h})\le B_{\rm diag}$, with $E_{\rm tm}$ obtained by enumerating the two sampler distributions. For the left-to-right chain we also check the local-marginal bound $\mathrm{TV}(p_{\mathcal C},q_{{\mathcal C},r,h})\le B_{\rm KL}+2\sum_i e_i^{\rm marg}$ from Eq.~\eqref{hd:kl-line}. In Figs.~\ref{fig:Fig_S2_bounds_1d_g1}--\ref{fig:Fig_S2_bounds_2d_g4}, spatial scans use $h=T$, and temporal and total-error scans use $r=2$. Panels (b), (e), and (f) show $B_{\rm KL}$, $B_{\rm diag}$, and $B_{\rm tot}$, respectively.

All applicable bounds hold to numerical precision across the 3360 settings. The largest normalization and KL-chain residuals are $6.66\times10^{-16}$ and $1.39\times10^{-17}$, respectively. The largest spatial TV error for the product benchmark is $4.59\times10^{-16}$.

\subsubsection{Thirty-qubit exact-likelihood control}
\begin{figure*}[p]
\centering
\includegraphics[width=\textwidth,height=0.42\textheight,keepaspectratio]{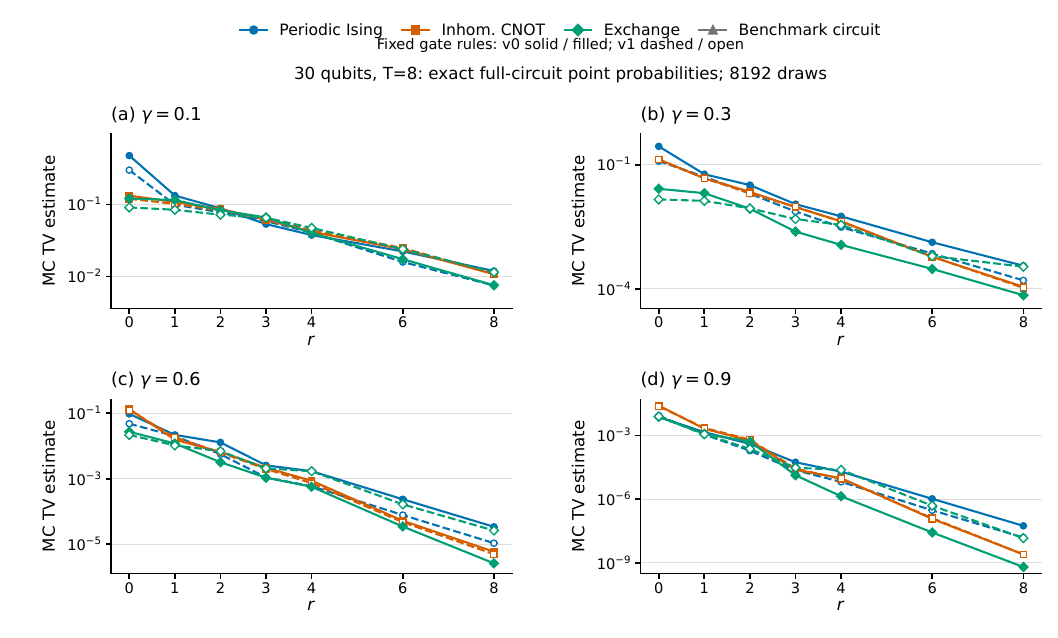}
\caption{Thirty-qubit exact-likelihood control at $T=8$: spatial scans with $h=T$ for all seven rules and four noise strengths. TV is estimated by importance sampling using exact full-circuit probabilities [Eq.~\eqref{eq:numerics-is-tv}]; proposal diagnostics are in Table~\ref{tab:nonhaar-importance}.}
\label{fig:Fig_S3_exact_likelihood_spatial}
\par\vspace{1em}
\includegraphics[width=\textwidth,height=0.42\textheight,keepaspectratio]{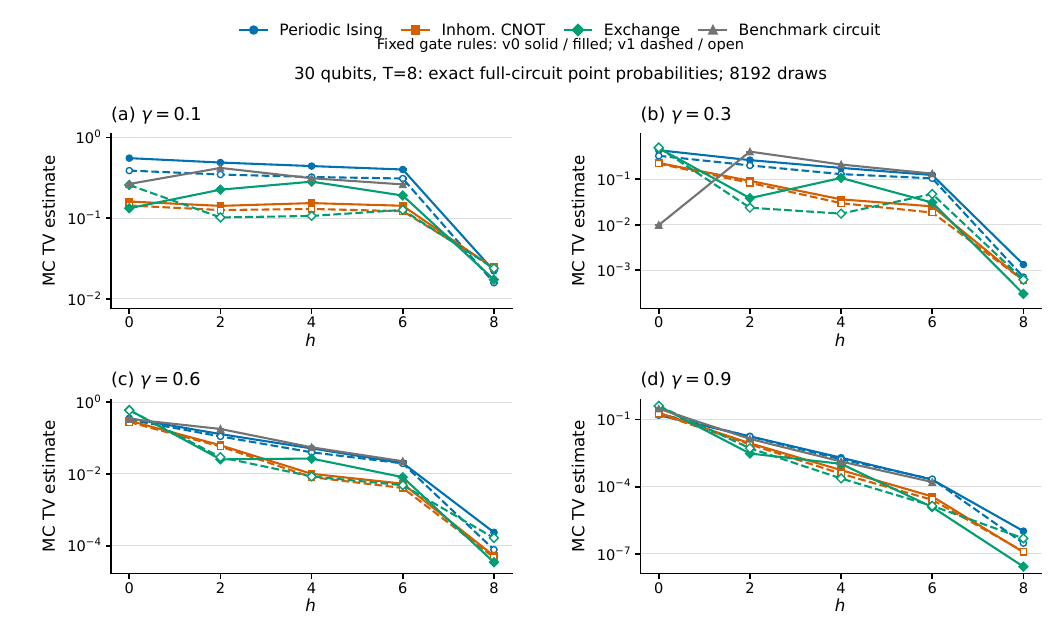}
\caption{Temporal scans at fixed $r=6$ for the thirty-qubit exact-likelihood control of Fig.~\ref{fig:Fig_S3_exact_likelihood_spatial}, with $T=8$.}
\label{fig:Fig_S3_exact_likelihood_temporal}
\end{figure*}

For $n=30$ and $T=8$, we compute each queried full-circuit probability $p_{\mathcal C}(x)$ by exact tensor contraction. We draw $M=8192$ strings from the full-support proposal $R=q_{{\mathcal C},6,8}$ and estimate the TV distance by
\begin{equation}
     \widehat{\mathrm{TV}}=\frac1M\sum_{k=1}^M Y_k,\qquad
     Y_k=\frac12\left|\frac{p_{\mathcal C}(X_k)}{R(X_k)}
                      -\frac{q_{{\mathcal C},r,h}(X_k)}{R(X_k)}\right|,
     \quad X_k\sim R.
     \label{eq:numerics-is-tv}
\end{equation}
Since $R$ has full support, $\mathbb{E}_R[Y_k]=\mathrm{TV}(p_{\mathcal C},q_{{\mathcal C},r,h})$. The error bar is $s_Y/\sqrt{M}$, where $s_Y$ is the sample standard deviation of $Y_k$. For weights $w_k=p_{\mathcal C}(X_k)/R(X_k)$, the effective sample size $(\sum_k w_k)^2/\sum_k w_k^2$ is at least $8159.67$ out of $8192$ across the 28 configurations. The sample mean of $w$ ranges from $0.99867$ to $1.00054$, and the largest observed weight is $1.32439$. Table~\ref{tab:nonhaar-importance} gives the diagnostics for each configuration. Figures~\ref{fig:Fig_S3_exact_likelihood_spatial} and~\ref{fig:Fig_S3_exact_likelihood_temporal} show the spatial and temporal scans.

\begin{table}[htbp]
\caption{Importance-sampling diagnostics for the exact-likelihood control.}
\label{tab:nonhaar-importance}
\noindent Each row uses 8192 draws from $R=q_{{\mathcal C},6,8}$ at $n=30$ and $T=8$. The weights are $w=p_{\mathcal C}/R$. SE is the empirical standard error of the mean weight, and ESS is the effective sample size.
\begin{center}\small
\begin{tabular}{llrrrrr}
\toprule
$\gamma$ & Rule & Mean $w$ & SE(mean $w$) & Max. $w$ & ESS & Min. proposal cond. \\
\midrule
0.1 & Exchange v0 & 0.999452 & $4.97\times10^{-4}$ & 1.204739 & 8175.46 & 0.35730 \\
0.1 & Exchange v1 & 1.000218 & $6.71\times10^{-4}$ & 1.269453 & 8161.94 & 0.37645 \\
0.1 & CNOT v0 & 0.998671 & $6.70\times10^{-4}$ & 1.320706 & 8161.92 & 0.37393 \\
0.1 & CNOT v1 & 1.000543 & $6.96\times10^{-4}$ & 1.324389 & 8159.67 & 0.38681 \\
0.1 & Ising v0 & 1.000323 & $6.30\times10^{-4}$ & 1.279712 & 8165.48 & 0.17067 \\
0.1 & Ising v1 & 0.999657 & $4.49\times10^{-4}$ & 1.177737 & 8178.49 & 0.19591 \\
0.1 & Benchmark circuit & 1.000000 & $3.19\times10^{-17}$ & 1.000000 & 8192.00 & 0.41446 \\
0.3 & Exchange v0 & 1.000004 & $8.59\times10^{-6}$ & 1.003747 & 8192.00 & 0.44597 \\
0.3 & Exchange v1 & 0.999997 & $1.73\times10^{-5}$ & 1.006372 & 8191.98 & 0.43772 \\
0.3 & CNOT v0 & 0.999947 & $1.66\times10^{-5}$ & 1.006023 & 8191.98 & 0.32090 \\
0.3 & CNOT v1 & 1.000043 & $1.69\times10^{-5}$ & 1.006859 & 8191.98 & 0.32536 \\
0.3 & Ising v0 & 1.000019 & $3.81\times10^{-5}$ & 1.016420 & 8191.90 & 0.24597 \\
0.3 & Ising v1 & 1.000006 & $2.02\times10^{-5}$ & 1.007956 & 8191.97 & 0.27833 \\
0.3 & Benchmark circuit & 1.000000 & $5.03\times10^{-17}$ & 1.000000 & 8192.00 & 0.42283 \\
0.6 & Exchange v0 & 0.999999 & $9.53\times10^{-7}$ & 1.000321 & 8192.00 & 0.46716 \\
0.6 & Exchange v1 & 1.000003 & $4.53\times10^{-6}$ & 1.001500 & 8192.00 & 0.47904 \\
0.6 & CNOT v0 & 0.999999 & $1.50\times10^{-6}$ & 1.000880 & 8192.00 & 0.23840 \\
0.6 & CNOT v1 & 1.000000 & $1.37\times10^{-6}$ & 1.000578 & 8192.00 & 0.23871 \\
0.6 & Ising v0 & 1.000007 & $6.73\times10^{-6}$ & 1.002917 & 8192.00 & 0.24842 \\
0.6 & Ising v1 & 1.000003 & $2.21\times10^{-6}$ & 1.001025 & 8192.00 & 0.25633 \\
0.6 & Benchmark circuit & 1.000000 & $3.55\times10^{-17}$ & 1.000000 & 8192.00 & 0.42370 \\
0.9 & Exchange v0 & 1.000000 & $7.60\times10^{-10}$ & 1.000000 & 8192.00 & 0.33632 \\
0.9 & Exchange v1 & 1.000000 & $1.36\times10^{-8}$ & 1.000004 & 8192.00 & 0.34608 \\
0.9 & CNOT v0 & 1.000000 & $3.56\times10^{-9}$ & 1.000002 & 8192.00 & 0.24298 \\
0.9 & CNOT v1 & 1.000000 & $3.82\times10^{-9}$ & 1.000002 & 8192.00 & 0.24148 \\
0.9 & Ising v0 & 1.000000 & $2.92\times10^{-8}$ & 1.000011 & 8192.00 & 0.23903 \\
0.9 & Ising v1 & 1.000000 & $8.52\times10^{-9}$ & 1.000004 & 8192.00 & 0.22766 \\
0.9 & Benchmark circuit & 1.000000 & $2.77\times10^{-17}$ & 1.000000 & 8192.00 & 0.34019 \\
\bottomrule
\end{tabular}
\end{center}

\end{table}

\subsubsection{Deep-circuit MPO reference and convergence checks}
For $T=16,32,64$, a separate full-depth matrix-product-operator (MPO) evolution with bond dimension $\chi$ supplies the reference $p_\chi$. We draw strings from this reference and evaluate their probabilities from sequential conditionals to obtain
\begin{equation}
     \widehat{\mathrm{TV}}_\chi=\frac1M\sum_{k=1}^M
     \frac12\left|1-\frac{q_{{\mathcal C},r,h}(X_k)}{p_\chi(X_k)}\right|,
     \qquad X_k\sim p_\chi,\quad M=8192.
     \label{eq:numerics-mpo-tv}
\end{equation}
For a normalized reference with full support, the expectation of Eq.~\eqref{eq:numerics-mpo-tv} is $\mathrm{TV}(p_\chi,q_{{\mathcal C},r,h})$. The empirical standard error measures Monte Carlo uncertainty at fixed $\chi$. We check the queried MPO marginals and the conditionals along sampled prefixes for negativity. The smallest sampled conditional probability was approximately $0.228$, and the largest sampled-prefix normalization residual was $9.11\times10^{-15}$.

\begin{figure*}[p]
\centering
\includegraphics[width=\textwidth,height=0.84\textheight,keepaspectratio]{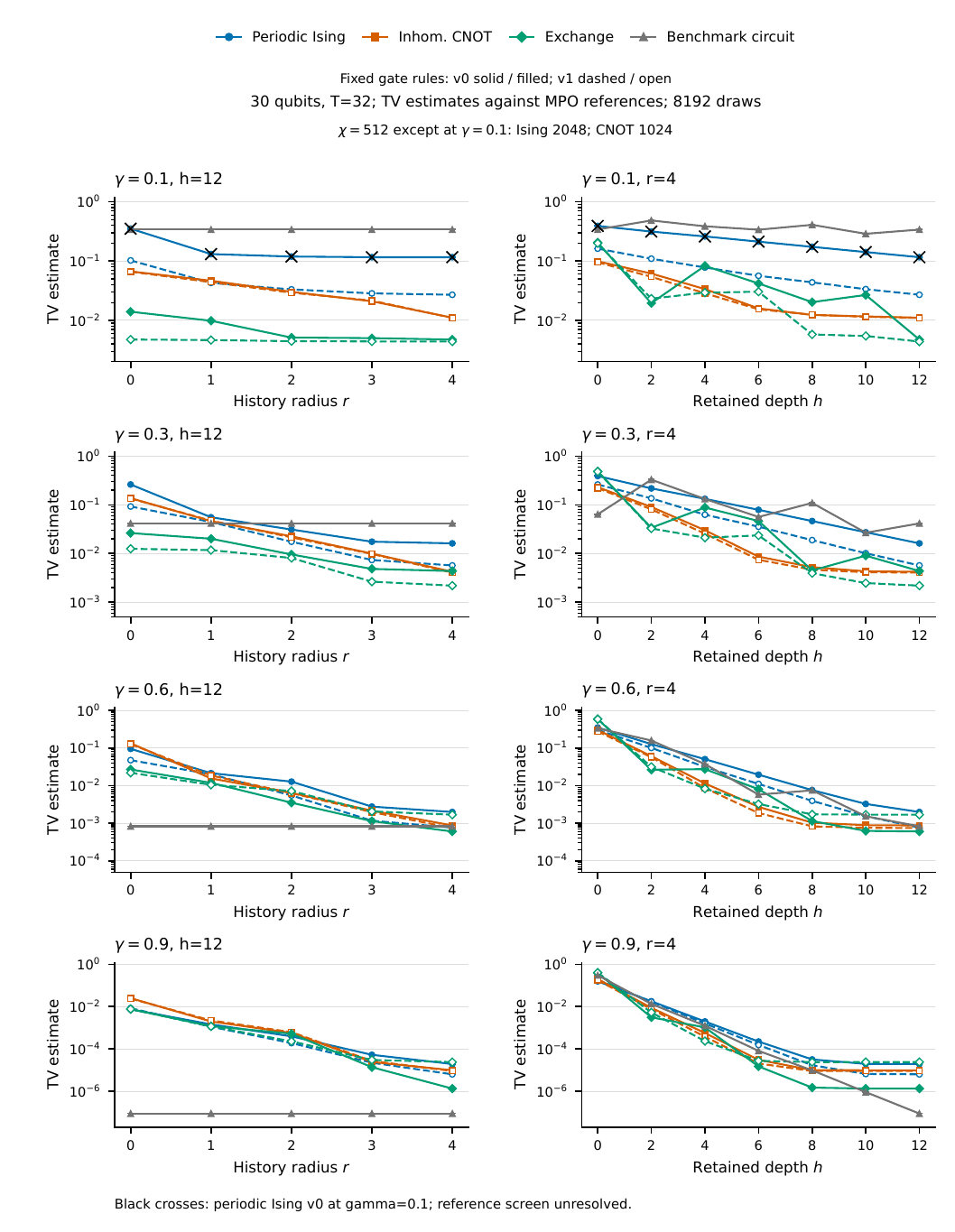}
\caption{Thirty-qubit $T=32$ scans for all seven gate rules at $\gamma=0.1,0.3,0.6,0.9$. The left panels fix $h=12$ and the right panels fix $r=4$. At $\gamma=0.1$, the MPO reference uses $\chi=2048$ for periodic Ising, $1024$ for CNOT, and $512$ for exchange and the single-qubit benchmark. All other panels use $\chi=512$. Black crosses mark the Ising $v=0$ case whose maximum window discrepancy exceeds $10^{-6}$. Error bars show one Monte Carlo standard error at fixed $\chi$.}
\label{fig:Fig_S4_deep_all_rules}
\end{figure*}

\begin{figure*}[p]
\centering
\includegraphics[width=\textwidth,height=0.42\textheight,keepaspectratio]{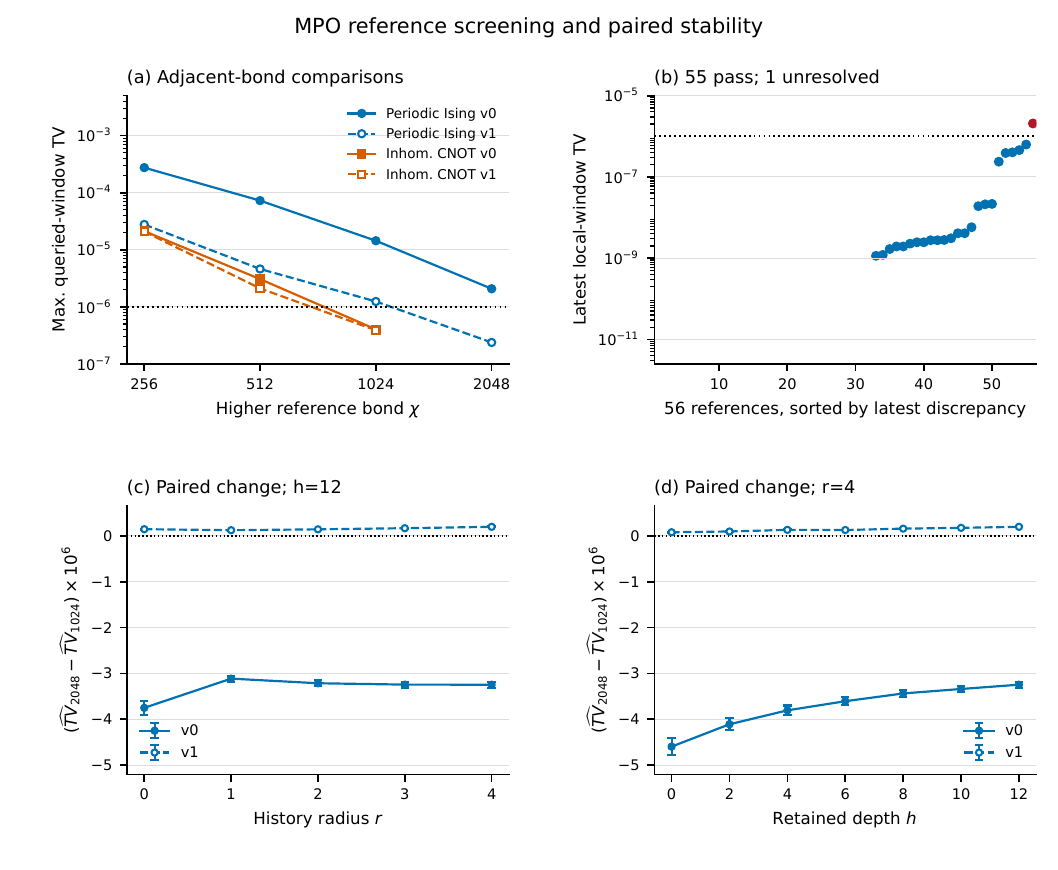}
\caption{MPO-reference convergence checks. (a) Maximum window-TV discrepancies between adjacent bond dimensions for four weak-noise cases. The dotted line marks $10^{-6}$. (b) Discrepancies at the two largest bond dimensions tested for each of the 56 configurations. Red marks periodic Ising $v=0$ at $T=32$ and $\gamma=0.1$. (c,d) Signed changes in the Ising TV estimates from $\chi=1024$ to 2048 at fixed $h=12$ and fixed $r=4$, respectively. Error bars show one paired standard error.}
\label{fig:Fig_S5_reference_checks}
\end{figure*}

For each deep-circuit configuration, we compare window marginals at adjacent bond dimensions. At the two largest bond dimensions tested, the maximum TV discrepancy over queried windows is below $10^{-6}$ in 55 of 56 configurations. For periodic Ising at $n=30$, $T=32$, and $\gamma=0.1$, increasing $\chi$ from 1024 to 2048 gives a maximum window discrepancy of $2.073974\times10^{-6}$ for $v=0$ and $2.378772\times10^{-7}$ for $v=1$. Across the 41 cutoff settings for each variant, the estimated TV changes by at most $4.596200\times10^{-6}$ and $1.974656\times10^{-7}$, respectively. The largest relative changes are $0.002794\%$ and $0.0007313\%$. Figure~\ref{fig:Fig_S4_deep_all_rules} marks the $v=0$ case, and Fig.~\ref{fig:Fig_S5_reference_checks} shows the window discrepancies and signed changes in the TV estimates.

We use common random numbers at $\chi=1024$ and 2048 and compute the standard error of each change from paired sample differences. For both Ising variants, the absolute change at each of the 41 cutoff settings exceeds twice its paired standard error. Different cutoffs for the same circuit share samples, so the error bars apply to individual points.

\subsection{Observed behavior, timing, and scope}
\label{sec:numerics-scope}
For the interacting circuits, the spatial scans generally show smaller TV errors at larger window radii. On the $2\times4$ lattice at $\gamma=0.3$ and $h=T=32$, the exact TV error is below $6\times10^{-4}$ at $r=3$ for all three interacting $v=0$ circuits. For the single-qubit benchmark, the output remains a product distribution, so its error comes from truncating the early layers.

\begin{figure*}[p]
\centering
\includegraphics[width=\textwidth,height=0.42\textheight,keepaspectratio]{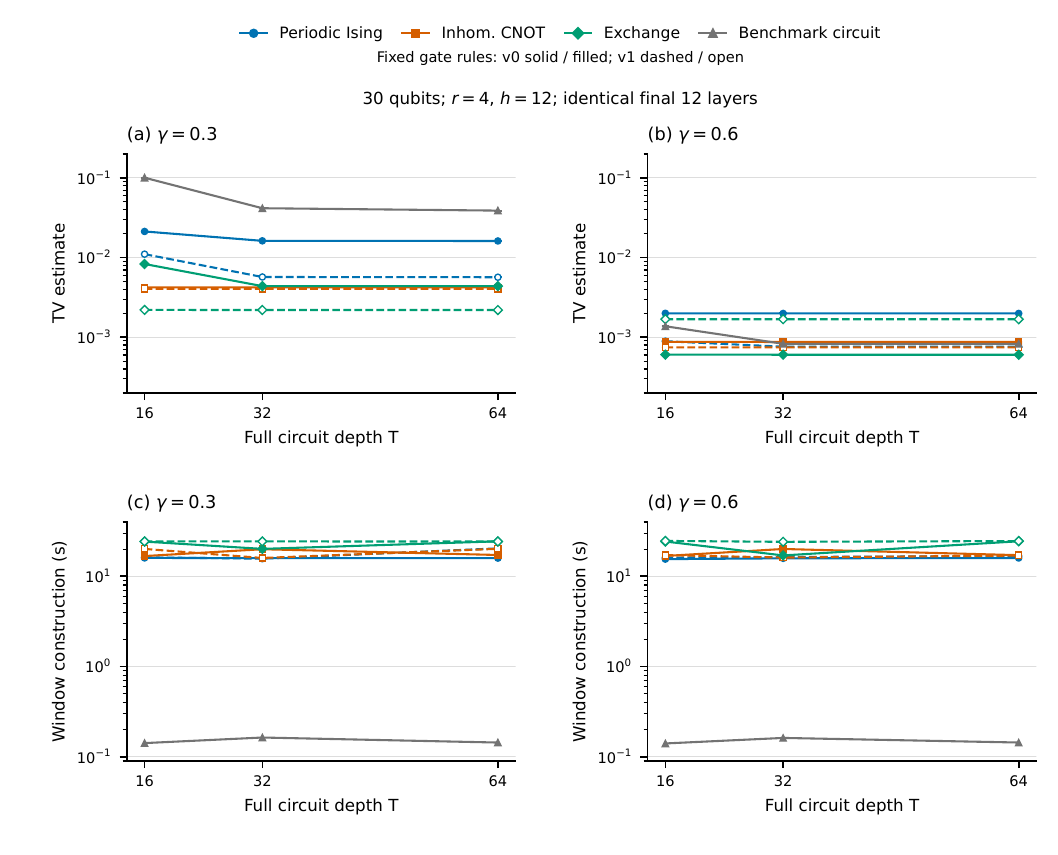}
\caption{Depth scans and sampler cost for thirty-qubit chains at $r=4$ and $h=12$ for $\gamma=0.3$ (left) and $0.6$ (right). Depths $T=16,32,64$ share the same final 12 layers. The upper panels show TV estimates relative to the MPO reference. All references shown pass the $10^{-6}$ window check. The lower panels show the time to construct the window tables.}
\label{fig:Fig_S6_depth_and_cost}
\end{figure*}

For the thirty-qubit depth scans at $\gamma=0.3,0.6$, the circuits of depths $T=16,32,64$ share the same final 12 layers for each gate rule. At $r=4$ and $h=12$, window-table construction takes $0.141$--$24.65$ seconds across the 42 runs (Fig.~\ref{fig:Fig_S6_depth_and_cost}). Once the tables are available, drawing 8192 outputs takes $0.00384$--$0.00544$ seconds. Smaller radii reuse tables constructed at the largest radius. The timings cover these two sampler stages only. We used NumPy 2.4.3 with the OpenBLAS, OpenMP, and MKL thread counts set to one. Peak process memory at the window stage ranges from 45.0 to 415.9 MiB and can include earlier cutoff settings in the same process.

\clearpage

\clearpage

\clearpage

\clearpage

\clearpage

\clearpage

\clearpage

\clearpage

\clearpage

\section{Haar-averaged sampling}\label{sec:ensemble-sampling}
This section proves ensemble-averaged spatial decay and temporal forgetting for one-dimensional Haar circuits under amplitude damping. Combining these estimates yields the polynomial-time sampling guarantee of Theorem~\ref{g60:theorem}.

We use the circuit model of main-text Definition~1 on a one-dimensional open chain with a known product input and prescribed nearest-neighbor matchings. All two-qubit gates and one-qubit gates on unmatched sites are drawn independently from the Haar measures on $U(4)$ and $U(2)$, respectively, and $\mathbb{E}_{\mathcal{C}}$ denotes averaging over these draws.

\setcounter{restatedtheorem}{1}
\begin{restatedtheorem}[Haar-circuit sampling, restated]
\label{g60:theorem}
Let $\mathcal N=\operatorname{Ad}_{U}\circ\mathrm{AD}_{\gamma}
\circ\operatorname{Ad}_{U^\dagger}$,
where $U$ is an arbitrary fixed qubit unitary specifying the relaxation axis, $\operatorname{Ad}_{U}(A)=UAU^\dagger$, and $\mathrm{AD}_{\gamma}$ denotes amplitude damping with strength $3/5\le\gamma<1$. For any system size $n$, depth $T\ge0$, and pair of sites $1\le j<i\le n$, set $B=X_{j+1:i-1}$ and $r=i-j-1$. The ensemble-averaged CMI satisfies
\begin{equation}
     \mathbb{E}_{\mathcal{C}} I_{p_{\mathcal C}}(X_j:X_i\mid B)
     \le 2(49/50)^{r/4}.
     \label{g60:cmi}
\end{equation}
For every fixed channel of this form and $0<\varepsilon,\delta<1$, a classical sampler produces a sample with distribution $q_{\mathcal C}$ satisfying
\begin{equation}
     \Pr_{\mathcal{C}}\!\left[\operatorname{TV}(p_{\mathcal C},q_{\mathcal C})\le\varepsilon\right]
     \ge1-\delta
     \label{g60:sampling}
\end{equation}
in time
\begin{equation}
     \exp\!\left[\mathcal O\!\left(
     \frac{\log[(n+T+2)/(\varepsilon\delta)]}
     {\log(1/q_\gamma)}
     \right)\right].
     \label{g60:runtime}
\end{equation}
Here $q_\gamma=f(\gamma)^{1/4}<1$, with $f$ given in Eq.~\eqref{g60:threshold}. At $\gamma=1$ the final noise produces a known product state and sampling is immediate; at $T=0$ the known product input is sampled directly.
\end{restatedtheorem}

\paragraph{Proof strategy: from Haar scrambling to complex-analytic decay.}
For one-dimensional Haar-random circuits under amplitude damping, gate averaging gives spatial decay even outside the deterministic strong-reset criterion. We interpolate the internal noise maps with a complex parameter $z$, keeping the final noise physical. Section~\ref{g60:moment-section} gives a local Haar fourth-moment estimate, which Sec.~\ref{g60:spatial-section} uses to bound marginal probabilities on $|z|=R>1$. A separate geometric argument holds for each fixed gate list: for endpoints separated by $r=i-j-1\ge1$ intervening sites, every surviving monomial in the endpoint determinant must connect their terminal blocks through at least $r$ active internal noise locations. Hence $z^r$ divides $d_b(z)$ before any gate average is taken. In Sec.~\ref{g60:born-section}, dividing by $z^r$ and applying the maximum-modulus principle yields a factor $R^{-r}$ in the ensemble $L^2$ bound on $d_b(1)$. Weighting the conditional dependence by the physical probabilities of the intervening outcomes gives averaged AM and CMI bounds proportional to $q^r$, where $q=S/\sqrt R<1$.

\subsection{Complete fourth-moment contraction}
\label{g60:moment-section}
To bound output-probability moments uniformly in depth, we propagate measurement observables backwards through the circuit in the Heisenberg picture. We seek a local estimate ensuring that a Haar rotation followed by the noise dual does not increase the fourth power of the normalized Frobenius norm on average; this estimate can then be iterated through the circuit. For operators in dimension $d$, use $\langle A,B\rangle_{\mathrm F}=\operatorname{Tr}(A^\dagger B)/d$ and $\|A\|_{\mathrm F}^2=\langle A,A\rangle_{\mathrm F}$.

Write the channel in real Bloch coordinates as $\mathcal N(I)=I+t\cdot\sigma$ and $\mathcal N(v\cdot\sigma)=(Mv)\cdot\sigma$. Choose
\begin{equation}
     \tau_0=\mathcal N(I/2),\qquad
     \mathcal R_0(A)=\tau_0\operatorname{Tr}A,\qquad
     \mathcal N_z=\mathcal R_0+z(\mathcal N-\mathcal R_0).
     \label{g60:interpolation}
\end{equation}
At $z=0$, the reset outputs the possibly biased state $\tau_0$ independently of the input; $z=1$ recovers $\mathcal N$. This choice ensures $(\mathcal N-\mathcal R_0)(I)=0$. The interpolation remains trace preserving for complex $z$. To retain polynomial dependence on $z$ under backward propagation, we use the linear trace dual $\operatorname{Tr}[O\mathcal N_z(A)]=\operatorname{Tr}[\mathcal N_z^*(O)A]$. This gives
\begin{equation}
     \mathcal N_z^*(I)=I,\qquad
     \mathcal N_z^*(v\cdot\sigma)
     =(t\cdot v)I+z(M^{\mathsf T}v)\cdot\sigma.
     \label{g60:dual}
\end{equation}
On one qubit, $I,\sigma_1,\sigma_2,\sigma_3$ are orthonormal under this inner product, so the identity and Pauli components in Eq.~\eqref{g60:dual} contribute no cross term to the squared norm. Thus, for $v\in\mathbb R^3$,
\[
     \bigl\|\mathcal N_z^*(v\cdot\sigma)\bigr\|_{\mathrm F}^{2}
     =(t\cdot v)^2+|z|^2\|M^{\mathsf T}v\|_2^2
     =v^{\mathsf T}\bigl(tt^{\mathsf T}+|z|^2MM^{\mathsf T}\bigr)v.
\]
Motivated by this quadratic form, for $R>1$ define
\begin{equation}
     K_R=tt^{\mathsf T}+R^2MM^{\mathsf T},\qquad
     \mu_4(K)=\frac{(\operatorname{Tr
}K)^2+
                        2\operatorname{Tr}(K^2)}{15}.
     \label{g60:K}
\end{equation}
Take a real orthonormal eigenbasis $K_R=\sum_{a=1}^3 k_a e_ae_a^{\mathsf T}$ and write $x_a=e_a^{\mathsf T}v$ for $v\in\mathbb R^3$ with $\|v\|_2=1$. Then
\[
     v^{\mathsf T}K_Rv=\sum_a k_ax_a^2,
     \qquad
     (v^{\mathsf T}K_Rv)^2
     =\sum_a k_a^2x_a^4+2\sum_{a<b}k_ak_bx_a^2x_b^2.
\]
A Haar single-qubit rotation makes $v$ uniform on $S^2$, and rotational invariance gives the same distribution for its coordinate vector $x$. Using $\mathbb E x_a^4=1/5$ and $\mathbb E x_a^2x_b^2=1/15$ for $a\ne b$ therefore gives
\[
     \mathbb E_{v\sim\mathrm{Unif}(S^2)}(v^{\mathsf T}K_Rv)^2
     =\frac15\sum_a k_a^2+\frac{2}{15}\sum_{a<b}k_ak_b
     =\frac{(\operatorname{Tr}K_R)^2+2\operatorname{Tr}(K_R^2)}{15}
     =\mu_4(K_R).
\]
For the observable $O_v=v\cdot\sigma$, with $\|O_v\|_{\mathrm F}=1$, the norm identity above gives $\mathbb E_v\|\mathcal N_z^*(O_v)\|_{\mathrm F}^4=\mu_4(K_R)$ when $|z|=R$. For $|z|\le R$, we have $0\preceq tt^{\mathsf T}+|z|^2MM^{\mathsf T}\preceq K_R$, hence $\mathbb E_v\|\mathcal N_z^*(O_v)\|_{\mathrm F}^4\le\mu_4(K_R)$.

Real unit vectors isolate the direction of a traceless Hermitian qubit observable for this sphere average. An overall scale $\ell\ge0$ is restored by homogeneity: replacing $O_v$ by $\ell O_v$ multiplies the fourth moment by $\ell^4$. Lemma~\ref{g60:local-moment} applies to arbitrary complex operators on a qubit and an auxiliary system.

Thus $\mu_4(K_R)\le1$ prevents fourth-moment growth for these unit Pauli observables. General observables also contain an identity component, which produces mixed terms under the nonunital noise dual. The lemma below controls these mixed terms and the purely Pauli contribution, respectively, through the sufficient moment criterion
\begin{equation}
     \operatorname{Tr}K_R+2\|t\|_2^2\le3,
     \qquad \mu_4(K_R)\le1.
          \label{g60:moment-criterion}
\end{equation}
Both conditions constrain the noise parameters $M,t$ and the chosen radius $R>1$. For amplitude damping, Sec.~\ref{g60:ad-section} chooses $R$ to saturate the first inequality and verifies the second for $1/3\le\gamma<1$.

\begin{mklemma}[Fourth moment with arbitrary spectators]
\label{g60:local-moment}
If Eq.~\eqref{g60:moment-criterion} holds, then for an arbitrary complex operator $O$ on one qubit and an auxiliary space, and Haar $V\in U(2)$,
\begin{equation}
     \mathbb E_V\left\|
     (\mathcal N_z^*\otimes\mathrm{id})
     \bigl((V^\dagger\otimes I)O(V\otimes I)\bigr)
     \right\|_{\mathrm F}^{4}
     \le\|O\|_{\mathrm F}^{4},\qquad |z|\le R.
     \label{g60:local-bound}
\end{equation}

\end{mklemma}
\paragraph*{Proof.}
Expand $O=I\otimes A_0+\sum_{a=1}^3\sigma_a\otimes A_a$, where the $A_a$ act on the auxiliary space and collect its Pauli components when it consists of qubits. Put
\begin{align}
     a_0=\|A_0\|_{\mathrm F}^2,
     \qquad
     h_a=\operatorname{Re}\langle A_0,A_a\rangle_{\mathrm F},
     \qquad
     G_{ab}=\operatorname{Re}\langle A_a,A_b\rangle_{\mathrm F},
     \qquad
     g=\operatorname{Tr}G.
\end{align}
Pauli orthogonality on the selected qubit, together with the normalized trace on the auxiliary space, gives
\[
     \|O\|_{\mathrm F}^2
     =\sum_{a,b=0}^3\delta_{ab}\langle A_a,A_b\rangle_{\mathrm F}
     =\sum_{a=0}^3\|A_a\|_{\mathrm F}^2=a_0+g.
\]
The real Gram matrix satisfies $G\succeq0$. Applying Cauchy--Schwarz separately to each auxiliary inner product gives
\[
     \|h\|^2
     =\sum_{a=1}^3(\operatorname{Re}\langle A_0,A_a\rangle_{\mathrm F})^2
     \le\sum_{a=1}^3|\langle A_0,A_a\rangle_{\mathrm F}|^2
     \le\|A_0\|_{\mathrm F}^2\sum_{a=1}^3\|A_a\|_{\mathrm F}^2=a_0g.
\]

Write $V^\dagger\sigma_aV=\sum_bQ_{ba}\sigma_b$, where Haar $V$ induces a uniform $Q\in SO(3)$, and set $\widetilde A_b=\sum_aQ_{ba}A_a$. The rotated real Gram matrix and mixed inner products are $QGQ^{\mathsf T}$ and $Qh$, respectively. For the output operator $O_{\rm out}$ inside the norm in Eq.~\eqref{g60:local-bound}, Eq.~\eqref{g60:dual} and Pauli orthogonality give
\[
\begin{aligned}
     \|O_{\rm out}\|_{\mathrm F}^2
     &=\left\|A_0+\sum_b t_b\widetilde A_b\right\|_{\mathrm F}^2
     +|z|^2\sum_c\left\|\sum_b M_{bc}\widetilde A_b\right\|_{\mathrm F}^2\\
     &=a_0+2t^{\mathsf T}Qh
     +\operatorname{Tr}\!\left[(tt^{\mathsf T}+|z|^2MM^{\mathsf T})QGQ^{\mathsf T}\right]
     =a_0+L+H,
\end{aligned}
\]
where
\begin{equation}
     L=2t^{\mathsf T}Qh,\qquad
     H=\operatorname{Tr}(KQGQ^{\mathsf T}),\qquad
     K=tt^{\mathsf T}+|z|^2MM^{\mathsf T}.
\end{equation}
Rotational invariance gives $\mathbb E(Qh)=0$, $\mathbb E[(Qh)(Qh)^{\mathsf T}]=\|h\|^2I/3$, and $\mathbb E(QGQ^{\mathsf T})=gI/3$. Hence
$\mathbb EL=0$, $\mathbb EL^2=4\|t\|^2\|h\|^2/3$, and $\mathbb EH=g\operatorname{Tr}K/3$.
To show $\mathbb E(LH)=0$, work in a real eigenbasis of $G$ and use
\[
 \mathcal D=\{I,\operatorname{diag}(1,-1,-1),
 \operatorname{diag}(-1,1,-1),\operatorname{diag}(-1,-1,1)\}.
\]
Each $D\in\mathcal D$ lies in $SO(3)$, satisfies $DGD^{\mathsf T}=G$, and the four matrices sum to zero. Thus $H(QD)=H(Q)$ while $\tfrac14\sum_{D\in\mathcal D}L(QD)=2t^{\mathsf T}Q(\tfrac14\sum_{D\in\mathcal D}D)h=0$. Haar right invariance therefore yields
\[
 \mathbb E_Q[L(Q)H(Q)]
 =\mathbb E_Q\!\left[H(Q)\frac14\sum_{D\in\mathcal D}L(QD)\right]=0.
\]

Diagonalizing $G=\sum_a\lambda_a e_ae_a^{\mathsf T}$ and applying weighted Cauchy--Schwarz gives $H^2\le g\sum_a\lambda_a[(Qe_a)^{\mathsf T}K(Qe_a)]^2$. Applying the sphere-average identity above to each $Qe_a$ gives $\mathbb EH^2\le g^2\mu_4(K)$. Expanding the square yields
\begin{equation}
     \mathbb E(a_0+L+H)^2
     \le a_0^2+\frac{2\operatorname{Tr}K+4\|t\|^2}{3}a_0g
           +\mu_4(K)g^2
     \le(a_0+g)^2.
\end{equation}
Since $0\preceq K\preceq K_R$, the two conditions in Eq.~\eqref{g60:moment-criterion} bound the coefficients of $a_0g$ and $g^2$ by $2$ and $1$, respectively. Monotonicity of $\mu_4$ follows from its sphere-average representation.
\hfill$\square$\par

\subsection{Physical terminal effects and connected polynomial support}
\label{g60:spatial-section}
For $T\ge1$, we first apply the local fourth-moment bound to measurement probabilities. Absorbing the final physical noise into the readout gives the starting observable for backward propagation, with a norm independent of $R$.

For a fixed circuit $\mathcal{C}$, let $\omega_T(z)$ be the output operator obtained from the circuit input by using $\mathcal N_z$ in noise layers $1,\ldots,T-1$ and the physical channel $\mathcal N$ in the final layer. For a set $L$ of output sites and $y\in\{0,1\}^L$, define
\[
 P_L(z;y)=\operatorname{Tr}\!\left[
     (|y\rangle\langle y|_L\otimes I_{\bar L})\,\omega_T(z)\right],
     \qquad \bar L=\{1,\ldots,n\}\setminus L.
\]
We suppress the dependence on $\mathcal{C}$. Each interpolated noise factor is affine in $z$, so the finite circuit gives a polynomial in $z$, with $P_L(1;y)=p_{{\mathcal C},L}(y)$; complex $z$ gives its polynomial continuation.

In the Bloch coordinates associated with the computational measurement basis, let $e_z=(0,0,1)^{\mathsf T}$, so $Z=e_z\cdot\sigma$ and $t_z=e_z^{\mathsf T}t$. Define
\begin{align}
     E_x=\mathcal N^\dagger(|x\rangle\langle x|),
     \qquad
     \nu_x&=\frac{1+(-1)^xt_z}{2},
     \qquad
     u_z=\|M^{\mathsf T}e_z\|_2^2,
     \qquad
     b_x=\|E_x\|_{\mathrm F}^2=\nu_x^2+\frac{u_z}{4}.
     \label{g60:terminal}
\end{align}
For $x\in\{0,1\}$, the projector is $|x\rangle\langle x|=[I+(-1)^xZ]/2$. Using $\mathcal N^\dagger(I)=I$ and $\mathcal N^\dagger(Z)=t_zI+(M^{\mathsf T}e_z)\cdot\sigma$ gives
\[
     E_x=\nu_xI+\frac{(-1)^x}{2}(M^{\mathsf T}e_z)\cdot\sigma.
\]
The identity and Pauli parts are orthogonal in the normalized Frobenius inner product, hence
\[
 b_x=\frac12\operatorname{Tr}(E_x^\dagger E_x)
     =\nu_x^2+\frac14\|M^{\mathsf T}e_z\|_2^2
     =\nu_x^2+\frac{u_z}{4}.
\]
Since $0\le E_x\le I$, we have $E_x^2\le E_x$ and hence $b_x\le\tfrac12\operatorname{Tr}E_x=\nu_x$.

To measure the conditional correlation between two endpoints $j<i$ given an intermediate configuration $b$ on $B=\{j+1,\ldots,i-1\}$ ($r=|B|$), note that the conditional distribution $p_{\mathcal C}(X_j,X_i\mid B=b)$ factorizes into a product if and only if its $2\times 2$ probability table has rank one---equivalently, vanishing determinant. We therefore extend this table to complex $z$ by defining
\[
 \mathsf P_b(z)=
 \begin{pmatrix}
     P_{jBi}(z;0b0)&P_{jBi}(z;0b1)\\
     P_{jBi}(z;1b0)&P_{jBi}(z;1b1)
 \end{pmatrix},
\]
where rows and columns label $X_j$ and $X_i$, respectively, and $jBi$ denotes $\{j\}\cup B\cup\{i\}$. Define its determinant by
\begin{equation}
 d_b(z)=\det\mathsf P_b(z)
       =P_{jBi}(z;0b0)P_{jBi}(z;1b1)
         -P_{jBi}(z;0b1)P_{jBi}(z;1b0).
 \label{g60:determinant}
\end{equation}
At the physical point $z=1$, let $p_b=p_{\mathcal C}(B=b)$. For $p_b>0$,
\[
 \frac{\mathsf P_b(1)}{p_b}
 =\bigl[p_{\mathcal C}(X_j=a,X_i=c\mid B=b)\bigr]_{a,c\in\{0,1\}}.
\]
This normalized table has determinant $d_b(1)/p_b^2$, providing the two-bit scalar form of the conditional-independence defect in Ref.~\cite{Zhang2025Markov}.

The next lemma supplies two ingredients: a fourth-moment bound on the marginal polynomial, averaged over circuits, and a lower bound on the powers of $z$ that can occur in the endpoint determinant for a fixed circuit. We use $\|f\|_{L^4(\mathcal{C})}=(\mathbb{E}_{\mathcal{C}}|f(\mathcal{C})|^4)^{1/4}$ for the scalar circuit average.

\begin{mklemma}[Boundary moment and spatial zero]
\label{g60:boundary-spatial}
Under Eq.~\eqref{g60:moment-criterion},
\begin{equation}
     \|P_L(z;y)\|_{L^4(\mathcal{C})}
     \le\prod_{v\in L}\sqrt{b_{y_v}},\qquad |z|=R.
     \label{g60:boundary}
\end{equation}
For every fixed gate list, the determinant defined above satisfies $d_b(z)=z^r\widetilde d_b(z)$ for a polynomial $\widetilde d_b$. Thus its coefficients of degrees below $r$ vanish; for $r\ge1$, $z=0$ is a zero of order at least $r$.
\end{mklemma}

\paragraph*{Proof.}
\emph{(i) Boundary fourth moment.}
To expose the local Haar rotations needed in Lemma~\ref{g60:local-moment}, write each gate layer in distribution as $U_t'V_t$, with $V_t=\bigotimes_v V_{v,t}$ a product of independent Haar $U(2)$ rotations and $U_t'$ an independent layer with the prescribed Haar gate law. On a matched pair, right multiplication of a Haar $U(4)$ gate by $V_{v,t}\otimes V_{v+1,t}$ preserves its Haar law; the same argument applies to an unmatched site's Haar $U(2)$ gate. Thus this representation preserves the original circuit ensemble.

Absorbing the final noise into the readout starts backward propagation at
\[
     O_T=\bigotimes_{v\in L}E_{y_v}\otimes I_{\bar L},
     \qquad \|O_T\|_{\mathrm F}^4=\prod_{v\in L}b_{y_v}^{\,2}.
\]
Here the normalized Frobenius norm is multiplicative on tensor products and $\|I\|_{\mathrm F}=1$. For $t=T,\ldots,2$, propagating through the gate layer and the preceding noise gives
\[
     O_{t-1}=(\mathcal N_z^*)^{\otimes n}
     \!\left(V_t^\dagger U_t'^\dagger O_tU_t'V_t\right).
\]
Condition on the later layers, which determine $O_t$, and on $U_t'$. Conjugation by $U_t'$ preserves the norm. Apply Lemma~\ref{g60:local-moment} to the independent rotations $V_{v,t}$ one site at a time, treating every other qubit as the auxiliary system. This yields
\[
     \mathbb E_{V_t}\!\left[\|O_{t-1}\|_{\mathrm F}^4
         \mid O_t,U_t'\right]
     \le\|U_t'^\dagger O_tU_t'\|_{\mathrm F}^4
     =\|O_t\|_{\mathrm F}^4.
\]
Successive conditional expectations therefore bound $\mathbb E\|O_1\|_{\mathrm F}^4$ by $\|O_T\|_{\mathrm F}^4$.

At the input, put $A=U_1'^\dagger O_1U_1'$ and write the known product state as $\rho_0=\bigotimes_v\rho_v$. The remaining scalar is
\[
     P_L(z;y)=\operatorname{Tr}[A V_1\rho_0V_1^\dagger].
\]
To estimate it using the same lemma, let $\mathcal R_{\rho_v}$ be the local reset that discards its input and prepares $\rho_v$. If $t_v$ is the Bloch vector of $\rho_v$, their parameters are $M=0$ and $\|t_v\|\le1$. The two moment conditions become $3\|t_v\|^2\le3$ and $\mu_4(t_vt_v^{\mathsf T})=\|t_v\|^4/5\le1$. Moreover,
\[
     \left(\bigotimes_v\mathcal R_{\rho_v}^*\right)
     (V_1^\dagger A V_1)
     =\operatorname{Tr}[A V_1\rho_0V_1^\dagger]I.
\]
Since the identity has normalized Frobenius norm one, applying Lemma~\ref{g60:local-moment} successively to these reset duals gives
\[
     \mathbb E_{V_1}|\operatorname{Tr}[A V_1\rho_0V_1^\dagger]|^4
     \le\|A\|_{\mathrm F}^4=\|O_1\|_{\mathrm F}^4.
\]
Combining the input estimate with the layer bounds gives $\mathbb{E}_{\mathcal{C}}|P_L(z;y)|^4\le\prod_{v\in L}b_{y_v}^{\,2}$; taking the fourth root proves Eq.~\eqref{g60:boundary}. For $T=1$, the input estimate applies directly to $O_T$.

\emph{(ii) Spatial zero.}
Use the earlier noise-location adjacency, restricted to internal locations. Fix the gate list and give each internal noise location $w=(v,t)$, $1\le t<T$, its own variable $z_w$. A terminal block comprises a last-layer gate with its physical final noise and readout or trace, on one or two neighboring sites. Write $d_b(\mathbf z)$ for the resulting multivariate determinant; setting all $z_w=z$ recovers $d_b(z)$. Each local factor is $\mathcal R_{\tau_0}+z_w\mathcal E$. Setting $z_w=0$ resets that site, and
\[
     (\mathcal R_{\tau_0}\otimes\mathrm{id})(A)
     =\tau_0\otimes\operatorname{Tr}_w A.
\]
The product form separates the output of that wire from its input and from the other sites, so this wire no longer carries correlations across the cut.

Let $W$ be an active set of internal locations, and let $\overline{W}$ denote its complement among all internal noise locations. Set $z_w=0$ for $w\in\overline{W}$. If no connected component reaches both endpoint blocks, the product input and reset cuts make the network factorize. After fixing the intervening outcomes $b$,
\[
     \mathsf P_b(\mathbf z_W,\mathbf{0}_{\overline{W}})
     =\kappa_b
     \begin{pmatrix}f^{(j)}_{0,b} \\ f^{(j)}_{1,b}\end{pmatrix}
     \begin{pmatrix}f^{(i)}_{0,b} & f^{(i)}_{1,b}\end{pmatrix},
     \qquad
     d_b(\mathbf z_W,\mathbf{0}_{\overline{W}})=0.
\]
Here $f^{(j)}_{a,b}$ and $f^{(i)}_{c,b}$ are the unnormalized scalar polynomials from the components containing $X_j=a$ and $X_i=c$, respectively. They are dependent on $\mathbf{z}_W$. The factor $\kappa_b$ collects the components containing neither endpoint. At $\mathbf z_W=\mathbf{1}_W$, the restricted network is a physical circuit; normalizing the two endpoint vectors gives its conditional marginals whenever the conditioning event $B=b$ has positive probability. The outer-product form has rank at most one for all active variables, so the determinant vanishes identically.

Fix a term $a_{\mathbf m^*}\prod_w z_w^{m_w^*}$ in the expansion of $d_b(\mathbf z)$, and define its support by $W^*=\{w:m_w^*>0\}$. Setting all variables outside $W^*$ to zero preserves this term and its coefficient, while deleting monomials involving outside variables. If $W^*$ has no path joining the endpoint blocks, the preceding factorization gives $d_b(\mathbf z_{W^*},\mathbf0_{\overline{W^*}})\equiv0$ as a polynomial in $\mathbf z_{W^*}$. All its coefficients, including $a_{\mathbf m^*}$, must therefore vanish. Hence a nonzero coefficient requires such a path. The total degree satisfies $m=\sum_wm_w^*\ge|W^*|$, even when a location occurs in both probability factors of the determinant.

Assume $r\ge1$, so the endpoints lie in distinct terminal blocks. A connecting path in $W^*$ with $\ell$ internal vertices starts at a site coordinate $x_1\le j+1$ and ends at $x_\ell\ge i-1$, because each terminal block contains at most two neighboring sites. Since consecutive vertices differ in site coordinate by at most one,
\[
     r-1=i-j-2\le x_\ell-x_1
     \le\sum_{a=1}^{\ell-1}|x_{a+1}-x_a|
     \le\ell-1.
\]
Thus $\ell\ge r$, and every surviving monomial has $m\ge|W^*|\ge\ell\ge r$. Setting all $z_w=z$ turns it into a power $z^m$ with $m\ge r$, proving the factor $z^r$. For $T=1$, there are no internal wires and distinct terminal blocks are independent, so $d_b\equiv0$ when $r\ge1$.
\hfill$\square$\par

\subsection{From determinant decay to average Markovianity}
\label{g60:born-section}
We now combine the two conclusions of the preceding lemma to control the endpoint determinant at the physical point $z=1$. The fourth-moment bound for the probability polynomials gives a second-moment bound for $d_b(z)$ on the circle $|z|=R$, with $R>1$. Since $d_b(z)=z^r\widetilde d_b(z)$, dividing out the spatial zero produces a factor $R^{-r}$ on this circle; the maximum-modulus principle then bounds $d_b(1)=\widetilde d_b(1)$. We next convert this estimate into conditional-dependence and CMI bounds, first averaging over $B=b$ with its physical probability $p_{\mathcal C}(B=b)$ and then over the draw of $\mathcal{C}$.

\begin{mklemma}[Averaged Markovianity from determinant decay]
\label{g60:averaged-am}
Under the hypotheses of Lemma~\ref{g60:boundary-spatial} with $R>1$, set
\begin{equation}
     a_\partial=\sqrt{2b_0b_1}\le\frac1{\sqrt2},\qquad
     S=\sqrt{b_0}+\sqrt{b_1},\qquad
     q=\frac{S}{\sqrt R},\qquad
     \Lambda=q^4=\frac{S^4}{R^2},
 \label{g60:rates}
\end{equation}
and assume $q<1$. For endpoints $j<i$, let $B=X_{j+1:i-1}$ and $r=i-j-1$. For each fixed circuit, write $p_b=p_{\mathcal C}(B=b)$. The endpoint dependence $\Delta_{j,i}$ defined in Lemma~\ref{hd:error-lemma} can be expressed as
\begin{equation}
     \delta_b=\operatorname{TV}(p_{X_jX_i|b},p_{X_j|b}p_{X_i|b})\quad(p_b>0),
     \qquad \Delta_{j,i}=\sum_{b:p_b>0}p_b\delta_b.
     \label{g60:delta}
\end{equation}
Then
\begin{equation}
 \mathbb{E}_{\mathcal{C}}\Delta_{j,i}\le a_\partial q^r,\qquad
 \mathbb{E}_{\mathcal{C}} I_{p_{\mathcal C}}(X_j:X_i\mid B)
 \le2\sqrt2a_\partial q^r\le2q^r.
 \label{g60:spatial-decay}
\end{equation}
For every integer $w\ge0$, let $B_i=X_{\max(1,i-w):i-1}$ be the retained window. The discarded history satisfies
\begin{equation}
 \mathbb{E}_{\mathcal{C}} I(X_i:X_{1:i-w-1}\mid B_i)
 \le\frac{2\sqrt2a_\partial q^w}{1-q},
 \label{g60:spatial-am}
\end{equation}
with a zero left-hand side when $i\le w+1$.
\end{mklemma}

\emph{Proof.} \emph{(i) Determinant estimate.}
We write $L^2(\mathcal{C})$ for the Hilbert space of complex functions $u(\mathcal{C})$ satisfying $\mathbb{E}_{\mathcal{C}}|u(\mathcal{C})|^2<\infty$. Its inner product and norm are
\[
     \langle u,v\rangle_{L^2(\mathcal{C})}
     =\mathbb{E}_{\mathcal{C}}[\overline{u(\mathcal{C})}v(\mathcal{C})],\qquad
     \|u\|_2=\bigl(\mathbb{E}_{\mathcal{C}}|u(\mathcal{C})|^2\bigr)^{1/2},
\]
where $\mathbb{E}_{\mathcal{C}}$ averages over the circuit ensemble and the overline denotes complex conjugation. For a polynomial $f$ valued in this space, $f(z)$ denotes the function $\mathcal{C}\mapsto f_{\mathcal{C}}(z)$ at each fixed $z$. Divisibility by $z^m$ then implies
\begin{equation}
     \|f(1)\|_2\le R^{-m}\sup_{|z|=R}\|f(z)\|_2.
     \label{g60:tail}
\end{equation}
To prove this, write $g(z)=f(z)/z^m$, which is a polynomial because $f$ is divisible by $z^m$. Fix $v\in L^2(\mathcal{C})$ with $\|v\|_2=1$ and set $h_v(z)=\langle v,g(z)\rangle_{L^2(\mathcal{C})}$. This is a scalar polynomial: $v$ is fixed, and the inner product is linear in $g(z)$. Since $R>1$, the maximum-modulus principle followed by Cauchy--Schwarz gives
\[
     |\langle v,f(1)\rangle_{L^2(\mathcal{C})}|
     =|h_v(1)|\le\sup_{|z|=R}|h_v(z)|
     \le\sup_{|z|=R}\|g(z)\|_2
     =R^{-m}\sup_{|z|=R}\|f(z)\|_2.
\]
Finally, $\sup_{\|v\|_2=1}|\langle v,f(1)\rangle_{L^2(\mathcal{C})}|=\|f(1)\|_2$: Cauchy--Schwarz gives the upper bound, attained by $v=f(1)/\|f(1)\|_2$ when $f(1)\ne0$. Taking this supremum proves Eq.~\eqref{g60:tail}.

Next, H\"older's inequality converts the fourth-moment bound in Eq.~\eqref{g60:boundary} into a second-moment bound for the determinant. For complex functions $U(\mathcal{C}),V(\mathcal{C})$ on the same circuit ensemble,
\[
     \|UV\|_2^2
     =\mathbb{E}_{\mathcal{C}}[|U|^2|V|^2]
     \le(\mathbb{E}_{\mathcal{C}}|U|^4)^{1/2}
           (\mathbb{E}_{\mathcal{C}}|V|^4)^{1/2}
     =\|U\|_4^2\|V\|_4^2.
\]
This is H\"older with exponents $2,2$, or equivalently Cauchy--Schwarz applied to $|U|^2$ and $|V|^2$. Taking square roots gives $\|UV\|_2\le\|U\|_4\|V\|_4$, including when the two functions are correlated.

For brevity, write $P_{ac}(z)=P_{jBi}(z;abc)$ for $a,c\in\{0,1\}$, with the circuit dependence implicit. Since $d_b=P_{00}P_{11}-P_{01}P_{10}$, the triangle inequality and this product bound yield
\[
     \|d_b(z)\|_2
     \le\|P_{00}P_{11}\|_2+\|P_{01}P_{10}\|_2
     \le\|P_{00}\|_4\|P_{11}\|_4
          +\|P_{01}\|_4\|P_{10}\|_4.
\]
Equation~\eqref{g60:boundary} gives, uniformly on $|z|=R$,
\[
     \|P_{ac}(z)\|_4
     \le\sqrt{b_a b_c}\prod_{\ell\in B}\sqrt{b_{b_\ell}}.
\]
The endpoint factors in the two products are respectively $b_0b_1$ and $(\sqrt{b_0b_1})^2$, while the conditioning-site factors multiply to $\prod_{\ell\in B}b_{b_\ell}$ in both. Adding the two bounds therefore gives
\begin{equation}
     \sup_{|z|=R}\|d_b(z)\|_2
     \le2b_0b_1\prod_{\ell\in B}b_{b_\ell}.
\end{equation}
For each fixed string $b$, Jensen's inequality for the concave function $t\mapsto t^{1/4}$ gives the fourth-root bound below. Combining Eq.~\eqref{g60:tail}, with $m=r$, and the preceding circle bound then yields
\[
     \mathbb{E}_{\mathcal{C}}\sqrt{|d_b(1)|}
     =\mathbb{E}_{\mathcal{C}}\bigl(|d_b(1)|^2\bigr)^{1/4}
     \le\bigl(\mathbb{E}_{\mathcal{C}}|d_b(1)|^2\bigr)^{1/4}
     =\|d_b(1)\|_2^{1/2}
     \le a_\partial R^{-r/2}
           \prod_{\ell\in B}\sqrt{b_{b_\ell}}.
\]
The terminal bounds $b_x\ge\nu_x^2$ and $b_x\le\nu_x$ imply $S\ge\nu_0+\nu_1=1$, while Cauchy--Schwarz gives $S^2\le2(b_0+b_1)\le2$. Write the conditioning string as $b=(x_1,\ldots,x_r)$. The sum factorizes because the bound is a product of single-site factors:
\[
     \sum_{b\in\{0,1\}^r}\prod_{\ell\in B}\sqrt{b_{b_\ell}}
     =\prod_{k=1}^r\left(\sum_{x_k=0}^1\sqrt{b_{x_k}}\right)
     =(\sqrt{b_0}+\sqrt{b_1})^r=S^r.
\]
Summing the preceding estimate therefore gives
\begin{equation}
     \sum_b\mathbb{E}_{\mathcal{C}}\sqrt{|d_b(1)|}
     \le a_\partial R^{-r/2}S^r=a_\partial q^r.
     \label{g60:born-sum}
\end{equation}
Here $R^{-r/2}$ comes from the spatial zero, while $S^r$ comes from summing the $r$ conditioning sites. The resulting rate $q=S/\sqrt R$ gives exponential decay when $q<1$.

\emph{(ii) Conditional dependence and CMI.}
Fix a circuit. All probabilities and determinants in this step are evaluated at $z=1$. For $p_b>0$, the four differences between these two normalized binary tables $p_{X_jX_i|b}$ and $p_{X_j|b}p_{X_i|b}$ are $(+d_b,-d_b;-d_b,+d_b)/p_b^2$. Consequently $\delta_b=2|d_b|/p_b^2$. Writing $p_{ac}=P_{jBi}(1;abc)$, the four entries satisfy $p_{ac}\ge0$ and $\sum_{a,c}p_{ac}=p_b$. Using $uv\le(u+v)^2/4$ for nonnegative $u,v$, we obtain
\[
     |d_b|=|p_{00}p_{11}-p_{01}p_{10}|
           \le\max\{p_{00}p_{11},p_{01}p_{10}\}
     \le\frac14\max\{(p_{00}+p_{11})^2,(p_{01}+p_{10})^2\}
           \le\frac{p_b^2}{4}.
\]
Hence $p_b\delta_b\le\sqrt{|d_b|}$. To bound information, define the binary entropy $h_2(x)=-x\log x-(1-x)\log(1-x)$ for $0\le x\le1$, using natural logarithms. Write $\pi_y=p_{\mathcal C}(X_i=y\mid B=b)$, $u_y=p_{\mathcal C}(X_j=1\mid X_i=y,B=b)$, and $u=p_{\mathcal C}(X_j=1\mid B=b)=\sum_y\pi_yu_y$, omitting terms with $\pi_y=0$. Expanding the binary TV distance gives
\[
     \delta_b=\frac12\sum_y\pi_y\bigl(|u_y-u|+|(1-u_y)-(1-u)|\bigr)
             =\sum_y\pi_y|u_y-u|.
\]
The binary-entropy continuity bound is $|h_2(u)-h_2(v)|\le h_2(|u-v|)$. To prove it, fix $d\in[0,1]$ and set $k(t):=h_2(t+d)-h_2(t)$. Concavity of $h_2$ implies that $k$ is nonincreasing on $0\le t\le1-d$, so $-h_2(d)=k(1-d)\le k(t)\le k(0)=h_2(d)$. Taking $d=|u-v|$ and $t=\min\{u,v\}$ gives the bound. Applying this bound and then Jensen's inequality for the concave function $h_2$, we obtain
\begin{equation}
     I(X_j:X_i\mid B=b)
     =h_2(u)-\sum_y\pi_y h_2(u_y)
     \le\sum_y\pi_y h_2(|u-u_y|)
     \le h_2\!\left(\sum_y\pi_y|u-u_y|\right)
      =h_2(\delta_b)\le2\sqrt{\delta_b}.
\end{equation}
The last inequality holds in nats: use $-t\log t\le(2/e)\sqrt t$ and $-(1-t)\log(1-t)\le t\le\sqrt t$. Multiplying by the physical outcome weight $p_b$ cancels the conditional normalization and gives $p_b I(X_j:X_i\mid B=b)\le2\sqrt2\sqrt{|d_b|}$. Zero-mass strings contribute zero. Summing over $b$ and taking the circuit average, Eq.~\eqref{g60:born-sum} gives Eq.~\eqref{g60:spatial-decay}.

\emph{(iii) Window AM.}
For $i>w+1$, inserting the discarded bits from right to left in the CMI chain rule gives
\[
     I(X_i:X_{1:i-w-1}\mid B_i)
     =\sum_{j=1}^{i-w-1}I(X_i:X_j\mid X_{j+1:i-1}).
\]
Apply Eq.~\eqref{g60:spatial-decay} to each term and use $\sum_{j=1}^{i-w-1}q^{i-j-1}\le q^w/(1-q)$ to obtain Eq.~\eqref{g60:spatial-am}. For $i\le w+1$, no bits are discarded and the CMI is zero. This proves the averaged spatial AM estimate needed for the window sampler.
\hfill$\square$\par

\subsection{Analytic verification for amplitude damping}
\label{g60:ad-section}
We now verify the moment criterion and the decay condition $q<1$ for amplitude damping, uniformly over the relaxation axis.

Let $0<\gamma<1$ and $s=1-\gamma$. Let $e_z$ denote the unit vector along the computational measurement axis, and let $\hat n$ denote the unit relaxation direction, so $c=e_z^{\mathsf T}\hat n=\cos\phi$, where $\phi$ is the angle between the two axes. In an orthonormal basis whose third axis is $\hat n$ (the principal frame), $M=\operatorname{diag}(\sqrt s,\sqrt s,s)$ and $t=\gamma\hat n$. The vector $e_z=(0,0,1)^{\mathsf T}$ in the measurement basis generally has different coordinates in this principal frame. To evaluate the response along $e_z$, use the orthogonal decomposition $e_z=e_\perp+c\hat n$, where $e_\perp\perp\hat n$ and $\|e_\perp\|_2^2=1-c^2$. The transverse and longitudinal components are multiplied by $\sqrt s$ and $s$, respectively:
\[
 M^{\mathsf T}e_z=\sqrt s\,e_\perp+sc\hat n.
\]
The two terms are orthogonal, so their squared norms add.
Writing $x=R^2$, the eigenvalues of $K_R$ are $xs,xs,\gamma^2+xs^2$, so
\[
     \operatorname{Tr}K_R+2\|t\|^2=x(2s+s^2)+3\gamma^2.
\]
We choose the largest radius allowed by the trace condition, setting this expression equal to $3$. The measurement coefficients and the resulting radius are
\begin{equation}
    \begin{aligned}
         t_z&=e_z^{\mathsf T}t=\gamma c,\\
         u_z&=\|M^{\mathsf T}e_z\|_2^2
              =s\|e_\perp\|_2^2+s^2c^2
              =s(1-c^2)+s^2c^2=s(1-\gamma c^2),\\
         R^2=x&=\frac{3(1-\gamma^2)}{s(2+s)}
               =\frac{3(1+\gamma)}{3-\gamma}.
    \end{aligned}
     \label{g60:R}
\end{equation}
In particular, $R^2-1=4\gamma/(3-\gamma)>0$. To verify the bound on $\mu_4(K_R)$, observe that
\[
     xs=\frac{3(1-\gamma^2)}{3-\gamma}\le1
     \quad\Longleftrightarrow\quad \gamma(3\gamma-1)\ge0.
\]
Thus $xs\le1$ for $\gamma\ge1/3$. Since $xs\le1\le1+\gamma$ in this range, the remaining eigenvalue satisfies
\[
     \gamma^2+xs^2=\gamma^2+s(xs)
     \le\gamma^2+s(1+\gamma)=1.
\]
Consequently $0\preceq K_R\preceq I$. Every unit vector $v$ then satisfies $0\le v^{\mathsf T}K_Rv\le1$, so the sphere-average representation gives $\mu_4(K_R)=\mathbb E_v(v^{\mathsf T}K_Rv)^2\le1$. This proves both conditions in Eq.~\eqref{g60:moment-criterion} for $1/3\le\gamma<1$.

It remains to bound the outcome-sum factor $S$ for every axis so that $S<\sqrt R$. Set $y=c^2$, $A=2-\gamma$, $B=\gamma(2\gamma-1)$, and $L=A+By$. Using $\nu_{0,1}=(1\pm\gamma c)/2$ in Eq.~\eqref{g60:terminal} gives
\begin{equation}
    \begin{aligned}
         4b_{0,1}&=(1\pm\gamma c)^2+s(1-\gamma c^2)
         =2-\gamma+\gamma(2\gamma-1)c^2\pm2\gamma c
         =L\pm2\gamma c,\\
         S^2&=b_0+b_1+2\sqrt{b_0b_1}
             =\frac{L+\sqrt{L^2-4\gamma^2y}}{2}.
    \end{aligned}
\end{equation}
Here $b_0+b_1=L/2$ and $b_0b_1=(L^2-4\gamma^2y)/16$. To bound the square root, note that $0\le y\le1$ implies
\[
     A-By\ge\min\{A,A-B\}
           =\min\{2-\gamma,2(1-\gamma^2)\}>0.
\]
Moreover,
\begin{equation}
    (A-By)^2-(L^2-4\gamma^2y)
    =-4ABy+4\gamma^2y
    =4y\bigl[\gamma^2-(2-\gamma)\gamma(2\gamma-1)\bigr]
    =8y\gamma(1-\gamma)^2\ge0.
\end{equation}
We can therefore take square roots and substitute into $S^2$:
\[
     \sqrt{L^2-4\gamma^2y}\le A-By,\qquad
     S^2\le\frac{(A+By)+(A-By)}2=A=2-\gamma.
\]
Equality holds for a perpendicular relaxation axis, where $c=y=0$.
Since $\Lambda=q^4=S^4/R^2$, this uniform bound yields
\begin{equation}
    \Lambda\le f(\gamma):=\frac{(2-\gamma)^2(3-\gamma)}{3(1+\gamma)},
    \qquad
    f(3/5)=\frac{(7/5)^2(12/5)}{3(8/5)}=\frac{49}{50}<1.
     \label{g60:threshold}
\end{equation}
The numerator is positive and decreasing, while the denominator is increasing, on $[0,1]$. Hence $f$ is decreasing and $q\le f(\gamma)^{1/4}\le(49/50)^{1/4}$ for $3/5\le\gamma<1$. Lemma~\ref{g60:averaged-am} then proves Eq.~\eqref{g60:cmi}.
The root of $f(\gamma)=1$ is approximately $0.5918107$; we use the simpler closed interval starting at $3/5$, where a uniform strict margin is explicit.

\subsection{Temporal truncation and the complete sampler}
\label{g60:sampler-section}
For $1\le h<T$, we approximate the original circuit's marginal $p_{{\mathcal C},W}$ by starting from the known product state $\tau_0^{\otimes n}$ immediately after noise layer $T-h$ and applying the same final $h$ gate/noise layers. Denote the resulting marginal by $\widetilde p_{W,h}$; for a sampling window $W=W_i$, this is $\widetilde p_{i,h}$ from Lemma~\ref{hd:error-lemma} and the main text. This construction replaces the state generated by the first $T-h$ layers, so computing the approximation does not require computing that earlier state. The next lemma shows that the resulting error decreases exponentially with $h$, on average over the circuit ensemble. For $h=T$, we use the true input and set $\widetilde p_{W,T}=p_{{\mathcal C},W}$.

\begin{mklemma}[Average temporal forgetting]
\label{g60:temporal}
Under Eq.~\eqref{g60:moment-criterion}, every fixed output set $W$ and
$1\le h<T$ satisfy
\begin{equation}
     \mathbb{E}_{\mathcal{C}}\operatorname{TV}(p_{{\mathcal C},W},\widetilde p_{W,h})
     \le R^{-h}S^{|W|}.
     \label{g60:temporal-bound}
\end{equation}
\end{mklemma}
\paragraph*{Proof.}
For each outcome $y$, let $F(\mathbf z;y)$ be the difference between the marginal polynomials of the original and truncated circuits. Keep the final noise layer physical, and give each earlier layer its own parameter $z_t$, shared by all its sites. Thus $F(\mathbf1;y)=p_{{\mathcal C},W}(y)-\widetilde p_{W,h}(y)$ is the error at the physical point $\mathbf{z=1}$.

Setting $z_{T-h}=0$ replaces the noise on every site of that layer by a reset, sending the original circuit to $\tau_0^{\otimes n}$, which is the truncated circuit's input. Setting $z_t=0$ at any later layer $T-h<t<T$ instead resets both circuits to $\tau_0^{\otimes n}$. In either case, the two circuits have the same state after that layer and the same remaining operations, so $F(\mathbf z;y)=0$. Trace preservation makes this conclusion valid for all values of the other parameters, including complex values. Since setting any one of the $h$ distinct variables $z_{T-h},\ldots,z_{T-1}$ to zero makes $F$ vanish identically, their product $\prod_{t=T-h}^{T-1}z_t$ divides $F(\mathbf z;y)$. On the diagonal $z_t=z$, write $F(z;y)$ for the resulting polynomial; then $z^h$ divides $F(z;y)$ for every gate list.

Both circuits have product inputs, so Eq.~\eqref{g60:boundary} applies to each marginal polynomial in the difference $F$. Since circuit averaging uses a probability measure, Cauchy--Schwarz gives $(\mathbb{E}_{\mathcal{C}}|F|^2)^2\le(\mathbb{E}_{\mathcal{C}}|F|^4)(\mathbb{E}_{\mathcal{C}}1)=\mathbb{E}_{\mathcal{C}}|F|^4$ for each fixed $z,y$. Combining this with the $L^4(\mathcal{C})$ triangle inequality yields
\begin{equation}
 \sup_{|z|=R}\|F(z;y)\|_{L^2(\mathcal{C})}
 \le\sup_{|z|=R}\|F(z;y)\|_{L^4(\mathcal{C})}
 \le2\prod_{v\in W}\sqrt{b_{y_v}}.
\end{equation}
Apply Eq.~\eqref{g60:tail} and sum $\tfrac12\mathbb{E}_{\mathcal{C}}|F(1;y)|$ over $y$ to obtain
Eq.~\eqref{g60:temporal-bound}.

\hfill$\square$\par

\paragraph*{Proof of the sampling statement in Theorem~\ref{g60:theorem}.}
Apply the chain specialization of Lemma~\ref{hd:error-lemma} with $r=w$ and $\widetilde p_i=\widetilde p_{i,h}$ from Lemma~\ref{g60:temporal}. Thus $B_i$ contains the up to $w$ immediately preceding sites, $|W_i|\le w+1$, and the sampler is $\widehat q_w=q_{{\mathcal C},w,h}$, abbreviated $q_{\mathcal C}$ in the theorem. For each fixed circuit, Lemma~\ref{hd:error-lemma} gives
\begin{equation}
     \operatorname{TV}(p_{\mathcal C},q_{{\mathcal C},w,h})
     \le\underbrace{\sum_i\sum_{1\le j<i-w}\Delta_{j,i}}_{\text{spatial truncation}}
       +\underbrace{2\sum_i\operatorname{TV}(p_{{\mathcal C},W_i},\widetilde p_{i,h})}_{\text{temporal truncation}}.
     \label{g60:fixed-error}
\end{equation}

Averaging Eq.~\eqref{g60:fixed-error} and applying the spatial and temporal bounds of Lemmas~\ref{g60:averaged-am} and~\ref{g60:temporal} gives
\begin{equation}
     \mathbb{E}_{\mathcal{C}}\operatorname{TV}(p_{\mathcal C},q_{{\mathcal C},w,h})
     \le\frac{na_\partial q^w}{1-q}+2nR^{-h}S^{w+1}.
     \label{g60:error-budget}
\end{equation}
Choose the window and suffix lengths so that each contribution is at most $\varepsilon\delta/2$. Retaining the full history ($w=n-1$) or full depth ($h=T$) eliminates the corresponding error. For $T\ge1$, set
\begin{align}
     w&=\min\!\left\{n-1,\max\!\left\{0,
     \left\lceil\frac{\log[2na_\partial/((1-q)\varepsilon\delta)]}
                        {\log(1/q)}\right\rceil\right\}\right\},\nonumber\\
     h&=\min\!\left\{T,\max\!\left\{1,
     \left\lceil\frac{\log[4nS^{w+1}/(\varepsilon\delta)]}
                        {\log R}\right\rceil\right\}\right\}.
     \label{g60:parameters}
\end{align}
For $\gamma<1$, $b_x$ and $a_\partial$ are positive. Each contribution to Eq.~\eqref{g60:error-budget} is at most $\varepsilon\delta/2$ or is exactly zero by its cap, so the mean TV error is at most $\varepsilon\delta$. Markov's inequality then bounds the probability, over circuits, of a TV error exceeding $\varepsilon$ by $\delta$, proving Eq.~\eqref{g60:sampling}.

To compute each marginal, restrict the retained circuit to its backward cone. In one dimension this cone contains at most $V=\min\{n,w+1+2h\}$ qubits. A product input permits exact initialization on the containing interval. Propagate the reduced density matrix through the causal cone by local one- and two-qubit updates, omitting gates outside that cone and tracing out sites when no longer needed. Computing all window tables and drawing one sample take time
\begin{equation}
     O\!\left(nT+n(h+1)V4^V+n2^{w+1}+n(w+1)\right)
     \label{g60:cost}
\end{equation}

in the stated unit-cost model. The four terms account for reading the gate list, propagating the $n$ local density matrices, tabulating the window probabilities, and drawing one sample, respectively. Subsequent samples can reuse the precomputed probabilities.

To make the noise dependence explicit, use $a_\partial\le1/\sqrt2$ and $\log R=2[\log S+\log(1/q)]$ in Eq.~\eqref{g60:parameters}. These give
\begin{equation}
     w,h,V=O\!\left(1+
     \frac{\log[4n/((1-q)\varepsilon\delta)]}{\log(1/q)}\right).
     \label{g60:cutoff-scaling}
\end{equation}

For a fixed channel with $q<1$, these cutoffs are logarithmic in $n/(\varepsilon\delta)$, so $4^V$ and $2^{w+1}$ contribute only polynomial cost. To obtain the theorem's explicit noise dependence, use the bound from Eq.~\eqref{g60:threshold}: for $0.60\le\gamma<1$, $q=S/\sqrt R\le q_\gamma=f(\gamma)^{1/4}$ and $3^{-1/4}<q_\gamma\le(49/50)^{1/4}<1$. Here $q_\gamma$ is a bound uniform over the relaxation axis; $q$ retains its channel-dependent definition in Eq.~\eqref{g60:rates}. Thus $(1-q)^{-1}$ is uniformly bounded, while $\log(1/q)\ge\log(1/q_\gamma)$. Substituting into Eq.~\eqref{g60:cost} and absorbing the input-reading and polynomial prefactors proves Eq.~\eqref{g60:runtime}, with a constant uniform over this damping interval and all fixed relaxation axes.
\hfill$\square$\par

\end{document}